\documentclass[fleqn,usenatbib]{mnras}

\usepackage[T1]{fontenc}
\usepackage{times}
\usepackage{graphicx}
\usepackage{amsmath}
\usepackage{booktabs}
\providecommand{\rev}[1]{#1}

\newcommand{\nBFfog}{3.8}

\newcommand{\nBLbase}{+0.63^{+5.36}_{-5.35}}
\newcommand{\nBLbaseP}{0.55}
\newcommand{\nBLbasemed}{+0.63}
\newcommand{\nBLbb}{+1.18^{+5.42}_{-5.26}}
\newcommand{\nBLbgsfr}{+1.99^{+6.09}_{-7.49}}
\newcommand{\nBLbgsfw}{+3.46^{+5.10}_{-7.28}}
\newcommand{\nBLbgsmedr}{-2.23}
\newcommand{\nBLbgsmedw}{+0.25}
\newcommand{\nBLbgsr}{-2.23^{+5.80}_{-5.68}}

\newcommand{\nBLdesi}{+1.69^{+5.23}_{-5.45}}
\newcommand{\nBLdesish}{+2.04^{+5.04}_{-5.30}}
\newcommand{\nBLdiff}{+1.97\pm1.34}

\newcommand{\nBLdiffsig}{1.5}
\newcommand{\nBLdiffsigtot}{\rev{1.1}}
\newcommand{\nBLfull}{-0.38^{+5.44}_{-4.84}}
\newcommand{\nBLfullshift}{1.0}
\newcommand{\nBLfullshiftsig}{0.2}
\newcommand{\nBLmodhi}{+3.49}
\newcommand{\nBLmodlo}{-0.38}
\newcommand{\nBLmodsys}{3.9}

\newcommand{\nBLmono}{+2.37^{+4.76}_{-5.20}}
\newcommand{\nBLmonohi}{+3.3}
\newcommand{\nBLmonolo}{+1.2}

\newcommand{\nBLnoamc}{+0.96^{+5.52}_{-5.27}}

\newcommand{\nBLrangehi}{+0.6}
\newcommand{\nBLrangelo}{-1.0}
\newcommand{\nBLratio}{-2.65^{+4.93}_{-4.62}}
\newcommand{\nBLsepf}{+1.56^{+5.33}_{-5.37}}

\newcommand{\nBLsmax}{-3.82^{+5.78}_{-4.11}}

\newcommand{\nBLsmin}{+1.14^{+5.16}_{-4.92}}

\newcommand{\nBLsys}{\rev{2.87}}

\newcommand{\nBnt}{2.13\pm0.06}

\newcommand{\nDsumdiff}{+2.01\pm1.32}
\newcommand{\nPbgsr}{0.34}
\newcommand{\nPbgsw}{0.52}
\newcommand{\nPmax}{0.55}
\newcommand{\nPmin}{0.41}
\newcommand{\nPmonohi}{0.76}
\newcommand{\nPmonolo}{0.62}
\newcommand{\nSsumdiff}{-0.26\pm5.35}

\newcommand{\nbandalphaq}{1.41^{+0.10}_{-0.08}}
\newcommand{\nbandbtratio}{1.28}
\newcommand{\nbandchimin}{58.4}
\newcommand{\nbandchione}{88.5}
\newcommand{\nbandchioneraw}{92.0}
\newcommand{\nbandchiq}{51.6}
\newcommand{\nbandchiqone}{82.6}
\newcommand{\nbanddof}{31}
\newcommand{\nbanddofq}{39}
\newcommand{\nbandpmono}{0.002}
\newcommand{\nbandpq}{0.09}
\newcommand{\nbasewideshift}{0.06}
\newcommand{\nbbdiffwiden}{31}

\newcommand{\nbgsfogfrac}{1}
\newcommand{\nbgsfoglnz}{0.02}
\newcommand{\nbgsfogshift}{0.07}
\newcommand{\nbgsfwidehi}{1.3}
\newcommand{\nbgsfwidelo}{1.2}
\newcommand{\nblratio}{-0.38^{+0.70}_{-0.66}}
\newcommand{\nblunder}{0.37}
\newcommand{\nbndshift}{-2.0}
\newcommand{\nbothdiffmax}{0.5}
\newcommand{\nbothdiffsig}{0.4}

\newcommand{\ncalcovhp}{0.65}
\newcommand{\ncalcovraw}{0.53}
\newcommand{\ncaldatachijk}{100.4}
\newcommand{\ncaldatachimock}{150.0}
\newcommand{\ncaldatavardxitwo}{1.74}
\newcommand{\ncaldatavardxizero}{1.84}
\newcommand{\ncaldatavarn}{1.14}
\newcommand{\ncaldof}{93}
\newcommand{\ncalh}{1.455}
\newcommand{\ncalhartBL}{1.25}
\newcommand{\ncalhartdiff}{1.20}
\newcommand{\ncalherr}{0.004}
\newcommand{\ncalhpBL}{1.11}
\newcommand{\ncalhpdiff}{1.07}
\newcommand{\ncalhw}{1.357}
\newcommand{\ncaljkvardxi}{0.98}
\newcommand{\ncaljkvarn}{0.91}
\newcommand{\ncalmarkwvar}{10}
\newcommand{\ncalneffdata}{0.66}
\newcommand{\ncalneffmock}{0.80}
\newcommand{\ncalnjkmock}{25}
\newcommand{\ncalnmock}{1000}
\newcommand{\ncalnu}{336}
\newcommand{\ncalr}{1.247}
\newcommand{\ncalrawBL}{1.45}
\newcommand{\ncalrawdiff}{1.40}
\newcommand{\ncalres}{10.9}
\newcommand{\ncalshotpred}{1.6}
\newcommand{\ncalsplitchi}{1.000}
\newcommand{\ncalsplitpar}{0.998}
\newcommand{\nchidxiw}{140}

\newcommand{\nchidxiz}{196}

\newcommand{\ncipAcoef}{560}
\newcommand{\ncipAcond}{215}

\newcommand{\ncipBLhi}{+3.3}
\newcommand{\ncipBLlo}{+0.1}

\newcommand{\nciplnBhi}{-0.5}
\newcommand{\nciplnBlo}{-4.3}
\newcommand{\nciplnBsign}{varies by a factor of $\sim40$ in the evidence ratio without changing sign}

\newcommand{\ncorrSD}{+0.4}
\newcommand{\ncorrdeg}{+0.97}
\newcommand{\ncorrg}{+0.86, +0.76, +0.65, +0.47}
\newcommand{\ncorrjk}{+0.78, +0.67, +0.57, +0.39}
\newcommand{\ndSperpdesi}{+0.2\pm0.5}

\newcommand{\ndatadBt}{+0.11}
\newcommand{\ndatadxirat}{0.081}
\newcommand{\ndetrendrmswone}{0.5--0.9}
\newcommand{\ndetrendrmsz}{1.1--1.5}
\newcommand{\ndetrendshiftwone}{0.33}
\newcommand{\ndetrendshiftz}{0.69}
\newcommand{\ndiffbb}{+2.33\pm1.75}
\newcommand{\ndiffbbquad}{\rev{1.13}}
\newcommand{\ndiffdesi}{+2.31\pm1.57}
\newcommand{\ndiffdesish}{+2.08\pm1.29}
\newcommand{\ndifffull}{+1.80\pm1.25}
\newcommand{\ndifffullgain}{6}

\newcommand{\ndiffmodsys}{0.9}
\newcommand{\ndiffnoamc}{+2.04\pm1.33}

\newcommand{\ndiffsepf}{+3.06\pm1.69}
\newcommand{\ndiffsys}{\rev{1.13}}
\newcommand{\ndiffsysshift}{\rev{1.09}}
\newcommand{\ndkstarsepf}{+0.6\pm0.5}
\newcommand{\nessmax}{13.1}
\newcommand{\nessmin}{3.2}

\newcommand{\nfccorrP}{0.96}
\newcommand{\nfccorrPB}{0.95}
\newcommand{\nfcgain}{1.41}
\newcommand{\nfckmax}{0.20}
\newcommand{\nfitchibase}{101.2}

\newcommand{\nfogshiftsig}{0.5}

\newcommand{\nfshot}{77}
\newcommand{\nfshotw}{77}
\newcommand{\nfshotz}{57}

\newcommand{\ngainBLfid}{1.3}
\newcommand{\ngainD}{4.3}
\newcommand{\ngainDfid}{6.1}
\newcommand{\ngainS}{3.2}
\newcommand{\ngainSfid}{1.0}
\newcommand{\ngdpc}{29}

\newcommand{\ngratin}{2}
\newcommand{\ngratout}{13}
\newcommand{\nhartfull}{\rev{0.677}}
\newcommand{\nhartmono}{0.745}
\newcommand{\nhartmp}{0.737}
\newcommand{\nhodBLmean}{-0.85^{+2.97}_{-2.88}}
\newcommand{\nhodDmean}{-0.07\pm0.60}
\newcommand{\nhoddBt}{+0.10}
\newcommand{\nhoddsat}{0.2}
\newcommand{\nhoddxirat}{0.081}
\newcommand{\nhodfsat}{0.13}
\newcommand{\nhodgamma}{0.245}
\newcommand{\nhodleakBL}{-0.12\pm0.11}
\newcommand{\nhodleakBLfrac}{0.07}

\newcommand{\nhodleakD}{-0.08\pm0.07}
\newcommand{\nhodleakDfrac}{0.17}
\newcommand{\nhodmarkvar}{0.173}
\newcommand{\nhodnbar}{8.3}
\newcommand{\nhodnbox}{5}
\newcommand{\nhodngal}{6.6}
\newcommand{\nhodsigl}{0.15}
\newcommand{\ninjA}{10}
\newcommand{\ninjamps}{3, 5, 10, 20}
\newcommand{\ninjbothexpdiff}{0.05}
\newcommand{\ninjedgemass}{47}

\newcommand{\ninjerrdiff}{0.26}
\newcommand{\ninjerrratio}{19}
\newcommand{\ninjlinrec}{85}
\newcommand{\ninjlinrecdiff}{82}
\newcommand{\ninjprepall}{99.9\pm0.2}
\newcommand{\ninjprepmaxsig}{0.13}
\newcommand{\ninjreal}{0.043}
\newcommand{\ninjshortsig}{7}

\newcommand{\nkaiserchilinz}{28.6}

\newcommand{\nkaiserchinullw}{13.6}

\newcommand{\nkaiserchinullz}{10.7}

\newcommand{\nkaiserchiw}{16.3}
\newcommand{\nkaiserchiwp}{0.43}
\newcommand{\nkaiserchiz}{26.9}
\newcommand{\nkaiserchizp}{0.04}
\newcommand{\nkaiserndof}{16}

\newcommand{\nleakSNH}{1.6}

\newcommand{\nleakmeanH}{0.25}
\newcommand{\nleakmeanQ}{0.26}

\newcommand{\nleaknln}{50}

\newcommand{\nleakscatH}{0.72}
\newcommand{\nleakscatQ}{0.75}

\newcommand{\nlnBdetect}{-0.59\pm0.34}
\newcommand{\nlnBdetectH}{-0.77\pm0.36}

\newcommand{\nlnBfog}{+1.35\pm0.34}
\newcommand{\nlnBfogH}{+2.32\pm0.36}

\newcommand{\nmarkcorr}{0.87}

\newcommand{\nmodshiftBL}{0.3}
\newcommand{\nmodshiftdiff}{0.8}
\newcommand{\nnbareff}{1.8\times10^{-4}}

\newcommand{\nnbinfull}{128}

\newcommand{\nnbinmp}{104}
\newcommand{\nnbmono}{64}
\newcommand{\nnbmp}{104}
\newcommand{\nndxibin}{32}
\newcommand{\nnjkdhi}{-0.0}
\newcommand{\nnjkdlo}{+2.8}
\newcommand{\nnjkmono}{256}
\newcommand{\nnjkmp}{400}
\newcommand{\nnjkxhi}{-0.6}
\newcommand{\nnjkxlo}{+3.8}

\newcommand{\nnparmp}{11}

\newcommand{\nnrealmono}{256}
\newcommand{\nnrealmp}{400}

\newcommand{\npcbgs}{14.0}
\newcommand{\npcmono}{11.2}
\newcommand{\npcmp}{12.5}

\newcommand{\npredlrgdiff}{0.04}
\newcommand{\npredshift}{1.8}
\newcommand{\npredsig}{0.4}
\newcommand{\npredsuppfac}{32}
\newcommand{\npriorSfid}{4.1}
\newcommand{\nprodcippos}{0.010}
\newcommand{\nprodprod}{0.013}
\newcommand{\nratiosigBL}{1.1}
\newcommand{\nratiosigzero}{0.5}
\newcommand{\nratiowideshift}{0.1}
\newcommand{\nrecbothnarrow}{47}
\newcommand{\nrecbothnarrowten}{56}
\newcommand{\nrecbothratiohi}{76}
\newcommand{\nrecbothratiolo}{71}
\newcommand{\nrecbothwide}{56}
\newcommand{\nrecbothwideten}{64}
\newcommand{\nrecdiff}{78}
\newcommand{\nrecdiffhi}{80}
\newcommand{\nrecdifflo}{77}
\newcommand{\nrecdiffmono}{71}
\newcommand{\nrecmarg}{58}
\newcommand{\nrecmarghi}{72}
\newcommand{\nrecmarglo}{52}
\newcommand{\nrectennarrow}{50}
\newcommand{\nsdlnBhi}{-1.08}
\newcommand{\nsdlnBlo}{+0.30}
\newcommand{\nsdlnBmid}{-0.39}
\newcommand{\nselratio}{1.017}
\newcommand{\nshiftdiffcommon}{0.1}
\newcommand{\nshiftdiffdesi}{0.3}

\newcommand{\nshiftdiffsepf}{0.8}

\newcommand{\nshufcorr}{0.38, 0.29, 0.21, 0.13}
\newcommand{\nshufcorrjk}{0.48, 0.37, 0.30, 0.20}

\newcommand{\nshufmeanBLw}{+0.06\pm0.08}
\newcommand{\nshufmeanBLz}{+0.06\pm0.09}
\newcommand{\nshufmeanDw}{-0.02\pm0.05}
\newcommand{\nshufmeanDz}{-0.07\pm0.05}
\newcommand{\nshufmeanmaxw}{0.12}
\newcommand{\nshufmeanmaxz}{0.17}
\newcommand{\nshufmpN}{400}
\newcommand{\nshufmpchiw}{43.7}
\newcommand{\nshufmpchiz}{74.6}
\newcommand{\nshufmpnbin}{32}
\newcommand{\nshufmpratw}{0.88}
\newcommand{\nshufmpratwhi}{0.98}
\newcommand{\nshufmpratwlo}{0.78}
\newcommand{\nshufmpratwq}{0.92}
\newcommand{\nshufmpratwtf}{0.90}
\newcommand{\nshufmpratz}{0.75}

\newcommand{\nshufmpratzq}{0.90}
\newcommand{\nshufmpratztf}{0.75}

\newcommand{\nshufsubfull}{1.24}

\newcommand{\nsigBLD}{5.1}
\newcommand{\nsigSwide}{5.4}
\newcommand{\nsigcol}{0.211}
\newcommand{\nsigcolmag}{0.23}
\newcommand{\nsigdiff}{1.3}

\newcommand{\nsigkz}{0.242}
\newcommand{\nsigmarkw}{0.354}
\newcommand{\nsigmarkz}{0.429}
\newcommand{\nsigratio}{4.8}

\newcommand{\nsigvhi}{6.44}
\newcommand{\nsigvkms}{536}
\newcommand{\nsigvlo}{5.89}
\newcommand{\nsigvspread}{9}

\newcommand{\nxllchi}{25.5}
\newcommand{\nxllchinoc}{174.3}
\newcommand{\nxlldof}{31}
\newcommand{\nxllfrac}{8}
\newcommand{\nxllnbin}{32}
\newcommand{\nxnlgain}{5}
\newcommand{\nxnlshot}{1.17}
\newcommand{\nxnlvol}{1.10}
\newcommand{\nyfgainhi}{2.0}
\newcommand{\nyfgainlo}{1.6}
\newcommand{\nyfsigcm}{3.1}
\newcommand{\nyfsigcmnew}{0.6}

\newcommand{\nyfsignow}{0.4}
\newcommand{\nyfvolfac}{2.4}
\newcommand{\nyfvolthree}{60}
\newcommand{\nyfyfivefac}{25}
\newcommand{\nzamp}{0.132\pm0.012}
\newcommand{\nzampchi}{138.2}
\newcommand{\nzampdof}{153}
\newcommand{\nzcapn}{0.133\pm0.014}
\newcommand{\nzcaps}{0.130\pm0.020}
\newcommand{\nzcapsig}{0.13}
\newcommand{\nzdetchi}{269.3}
\newcommand{\nzdetp}{2.6\times10^{-8}}

\newcommand{\nzndet}{154}
\newcommand{\nznjk}{400}
\newcommand{\nznjks}{211}
\newcommand{\nzntri}{77}
\newcommand{\nzoff}{2.2}
\newcommand{\nzpred}{0.158}
\newcommand{\nzratio}{1.0423\pm0.0035}
\newcommand{\nztwopt}{1.0526}
\newcommand{\nzvarcanc}{0.22}

\newcommand{\xin}{\xi_{\rm n}}
\newcommand{\xiL}{\xi_{\rm L}}
\newcommand{\dxi}{\Delta\xi}
\newcommand{\dzeta}{\Delta\zeta}
\newcommand{\BLDelta}{B_{{\rm L},\Delta}}
\newcommand{\bnd}{B_{{\rm n},\Delta}}
\newcommand{\bcip}{B_{\rm CIP}}
\newcommand{\hMpc}{\,h^{-1}\,{\rm Mpc}}
\newcommand{\hMpci}{\,h\,{\rm Mpc}^{-1}}
\newcommand{\sigv}{\sigma_{\rm v}}
\newcommand{\desi}{DESI}

\usepackage{xcolor}
\newif\ifhighlight \highlightfalse
\DeclareRobustCommand{\rev}[1]{\ifhighlight\textcolor{blue}{#1}\else#1\fi}

\title[Mass versus light in DESI DR1]{Large-scale distribution of mass versus
light in DESI DR1: a luminosity-weighted clustering search for the relative
distribution of baryons and dark matter}

\author[Sabiu, Yoo \& Paudel]{
Cristiano G. Sabiu,$^{1}$
Jaewon Yoo,$^{2}$\thanks{E-mail: jwyoo@kasi.re.kr}
and Sanjaya Paudel$^{3}$
\\
$^{1}$Natural Science Research Institute, University of Seoul, 163 Seoulsiripdae-ro, Dongdaemun-gu, Seoul 02504, Republic of Korea\\
$^{2}$Korea Astronomy and Space Science Institute (KASI), 776 Daedeok-daero, Yuseong-gu, Daejeon 34055, Republic of Korea\\
$^{3}$Department of Astronomy, Yonsei University, 50 Yonsei-ro, Seodaemun-gu, Seoul, Republic of Korea
}

\date{}
\pubyear{2026}

\begin{document}
\label{firstpage}
\pagerange{\pageref{firstpage}--\pageref{lastpage}}
\maketitle

\begin{abstract}
Baryons and cold dark matter coupled differently to radiation before
recombination, leaving a relic modulation of their relative abundance at the
acoustic scale. Because galaxy luminosity responds to the local baryon
fraction, the difference between luminosity- and number-weighted correlation
functions probes this relative clustering and compensated isocurvature
perturbations (CIPs). We measure $\dxi=\xiL-\xin$ for $2.1$
million DESI DR1 luminous red galaxies over $0.4<z<1.1$ and two Bright
Galaxy Survey samples, using $z$-band, WISE W1 and stellar-mass marks, and
extend the formalism to redshift space by fitting the monopole and
quadrupole jointly. $\dxi$ is detected at high significance but reflects the
luminosity dependence of bias. The scale-dependent amplitude is
$\BLDelta=\nBLbase\rev{\,({\rm stat})\pm\nBLsys\,({\rm sys})}$,
\rev{consistent with zero and} with the BOSS DR12 null, and the product
$\BLDelta^{2}\bcip$ is below $\nprodprod$ (95 per cent), but no
finite limit on the CIP amplitude follows without assuming a value of
$\BLDelta$. The data constrain the difference
$\BLDelta-\bnd=\nBLdiff\rev{\,({\rm stat})\pm\ndiffsys\,({\rm sys})}$ far
better than the common mode, where the selection places a physical signal\rev{;
the systematic errors are from the modelling choices}.
Imposing the selection-predicted ratio gives $\BLDelta=\nBLratio$, and
injections show that a signal of the predicted size would appear at only
$\npredsig\sigma$: DR1 is not yet sensitive to it. The quadrupole
gives a null test, since the CIP term has none. The marked three-point
function is consistent with a pure bias offset, and the bispectrum
would not break the degeneracy. A sample built to maximise the
intrinsic response performs worse than the LRGs, whose error budget is
$\nfshot$ per cent mark shot noise: the measurement is volume-limited.
\end{abstract}


\section{Introduction}\label{sec:intro}

Prior to recombination, baryons were tightly coupled to photons and
participated in the acoustic oscillations of the primordial plasma, while
the cold dark matter (CDM) did not. The sound waves that froze out at
decoupling imprinted the well-known baryon acoustic oscillation (BAO)
feature in the clustering of matter, but they also left a subtler relic:
a modulation of the \emph{relative} abundance of baryons and CDM on the
acoustic scale. This relative-density perturbation is the longer-lived
sibling of the baryon--CDM relative velocity
\citep{TseliakhovichHirata2010}, whose imprint on galaxy clustering has
been modelled and searched for extensively
\citep{Dalal2010,YooDalalSeljak2011,Schmidt2016,Beutler2017rv}.
Because galaxies form from gas, any galaxy property that
responds to the local baryon fraction -- most directly the luminosity --
inherits this modulation. \citet{BarkanaLoeb2011} (hereafter BL11) proposed
that comparing the clustering of the galaxy \emph{luminosity} density field
with that of the galaxy \emph{number} density field isolates this signature,
providing a direct probe of the large-scale relative distribution of mass
and light.

A first search was carried out in the SDSS-III BOSS DR10 CMASS sample by
\citet{Soumagnac2016}, hereafter S16, who reported evidence at the
$3.2\sigma$ level for
the relative clustering signature when compensated isocurvature
perturbations (CIPs) were included in the model. The subsequent analysis of
the final BOSS DR12 sample \citep[hereafter S19]{Soumagnac2019} did not
confirm this
hint: the result was consistent both with a null signal and with the BL11
prediction, limited by the sample size and by the
photometric quality of the SDSS imaging on which the luminosity weights
were based.

The same measurement constrains CIPs -- primordial perturbations in the
baryon density compensated by opposite CDM perturbations such that the
total matter density is unchanged \citep{GrinDore2011}. CIPs arise
naturally in curvaton scenarios \citep{HeGrinScott2015} and are only
weakly constrained by the
cosmic microwave background, which they affect only at second order:
the strongest early bounds came from cluster gas fractions and
light-element abundances \citep{Holder2010}, with CMB analyses of
WMAP and Planck following
\citep{Grin2014,Munoz2016,Smith2017,Valiviita2017,Planck2018X}.
Large-scale-structure constraints have recently become competitive:
scale-dependent-bias analyses of the BOSS DR12 power spectrum
\citep{Barreira2020,BOSSCIP2023} now exceed the CMB bounds. The
luminosity-weighted correlation function provides an independent route
with different systematics, sensitive to the CIP field through the
response of galaxy formation to the local baryon fraction.

The Dark Energy Spectroscopic Instrument Data Release~1
\citep[DESI DR1;][]{DESI_DR1} transforms the prospects for this
measurement. The DR1 luminous red galaxy (LRG) sample contains
$2.1\times10^{6}$ spectroscopic redshifts over $0.4<z<1.1$ -- more than
twice the CMASS sample over three times the redshift baseline -- and its
targeting photometry, from the DESI Legacy Imaging Surveys DR9
\citep{Dey2019}, is roughly two magnitudes deeper than SDSS with
substantially better calibration. In this paper we measure the
number-weighted and luminosity-weighted two-point correlation functions of
the DR1 LRG sample and two Bright Galaxy Survey samples, using marks
constructed from the
$z$-band and WISE W1 fluxes and from calibrated stellar masses; the
luminosity-weighted estimator is a marked correlation function in the
sense of \citet{Skibba2006}, a statistic since applied well beyond bias
studies \citep[e.g.][]{White2016}. We extend
the BL11 formalism to redshift space, fitting the monopole and quadrupole
jointly, which both sharpens the constraints and enables a novel
anisotropy-based null test: a genuine bias-type signal carries a fixed
Kaiser ratio between multipoles, whereas angular imaging systematics do
not.

The paper is organised as follows. Section~\ref{sec:theory} summarises the
theoretical framework and its redshift-space extension.
Section~\ref{sec:data} describes the DESI DR1 samples and the construction
of the luminosity and stellar-mass marks. Section~\ref{sec:measure}
presents the estimators, covariance estimation and fitting procedure.
Section~\ref{sec:results} presents the measurements and parameter
constraints, and Section~\ref{sec:sys} the tests of their robustness, with
the details in the appendices. We conclude in Section~\ref{sec:conclusions}. Throughout we
adopt the DESI fiducial cosmology
($\Omega_{\rm m}=0.3153$, $h=0.6736$, $\omega_{\rm b}=0.02237$,
$n_{\rm s}=0.9649$) and quote comoving separations in $\hMpc$.

\section{Theory}\label{sec:theory}

\subsection{Relative clustering of baryons and dark matter}\label{sec:theory:br}

We define the fractional deviation of the baryon distribution from the
total matter distribution through
\begin{equation}
r(k,z) \equiv \frac{\delta_{\rm b}(k,z)}{\delta_{\rm tot}(k,z)} - 1,
\end{equation}
which we evaluate from the linear transfer functions of \textsc{camb}
\citep{CAMB} at the effective redshift of each sample. At low redshift
$r(k)$ retains a per-cent-level, BAO-phase-modulated structure around the
acoustic scale ($r(k\!=\!0.1\,h\,{\rm Mpc}^{-1})=-3.8\times
10^{-3}$ at $z_{\rm eff}=0.758$), the surviving imprint of the pre-recombination
baryon--photon coupling. Following BL11 and S19, we
denote by $r_{\rm lss}$ the large-scale asymptote of $r(k)$, and the
observable combination is $r(k)-r_{\rm lss}$: a scale-\emph{dependent}
difference between the clustering of baryons and total matter,
concentrated at the BAO scale.

In the language of the separate-universe and effective-field-theory bias
expansions, the amplitudes $B_{X,\Delta}$ play the role of the response of a
tracer to a long-wavelength perturbation in the baryon--CDM relative density,
usually written $b_{\delta_{bc}}$ or $b_\sigma$, with
$\delta_g \supset b_{\delta_{bc}}\delta_{bc}$
\citep{Schmidt2016,Barreira2020,BOSSCIP2023}; the corresponding response
has been measured directly in hydrodynamical simulations
\citep{Barreira2020TNG}. The formalism used here differs in
attaching that response to the luminosity-weighted field, so that it can be
isolated by differencing against the number-weighted field rather than by
measuring a scale-dependent bias in the power spectrum; the two approaches
constrain the same underlying physics through different observables and with
largely independent systematics.

Galaxy luminosity responds to the baryon fraction of the ambient gas from
which the galaxy formed, so the luminosity-density field carries a larger
share of this relative perturbation than the number-density field. For a
flux-limited sample deep in the exponential tail of the luminosity
function, BL11 predict the effective response coefficient of the
luminosity-weighted field to be $\BLDelta\approx2.6$, with
$\BLDelta/\bnd\approx1$ (see Section~\ref{sec:theory:model} for the
definition of these amplitudes). Samples with a lower luminosity threshold have a correspondingly smaller
response (the coefficients depend on where the threshold sits relative to
$L_\ast$, not on whether the selection is by flux or by absolute magnitude),
and they are evaluated for each sample in Appendix~\ref{app:marks}.

\subsection{Compensated isocurvature perturbations}\label{sec:theory:cip}

CIPs are perturbations $\delta_{\rm b}^{\rm CIP}$ in the baryon density
compensated by CDM perturbations
$\delta_{\rm c}^{\rm CIP}=-(\Omega_{\rm b}/\Omega_{\rm c})
\delta_{\rm b}^{\rm CIP}$, leaving the total matter density -- and hence
the gravitational potential -- unchanged at linear order
\citep{GrinDore2011}. They are therefore invisible to probes of the total
density, but they modulate the baryon fraction and thus galaxy
luminosities, entering the observables through the same response
coefficients as the adiabatic relative perturbation. Following
S19 we adopt a scale-invariant CIP power spectrum
$P_{\rm CIP}(k)=A_{\rm CIP}k^{-3}$ and define the template
\begin{equation}
\hat\xi_{\rm CIP}(s) = \frac{1}{2\pi^2}\int_{k_{\rm min}}
\frac{j_0(ks)}{k}\,{\rm d}k ,
\end{equation}
with $k_{\rm min}=10^{-4}\,h\,{\rm Mpc}^{-1}$; the fitted amplitude
$\bcip$ is proportional to $A_{\rm CIP}$. Because the CIP field is
uncorrelated with the adiabatic density field, it contributes to the
correlation functions quadratically in the response coefficients.

\subsection{Model for the correlation functions}\label{sec:theory:model}

In configuration space the model of S19 for the
number-weighted and luminosity-weighted correlation functions reads
\begin{align}
\xin(s) &= B_{{\rm n},t}^2\,\xi_{\rm tot}(s)
 + 2B_{{\rm n},t}\bnd\,\xi_{\rm add}(s)\nonumber\\
&\quad + \bnd^2\bcip\,\hat\xi_{\rm CIP}(s)
 + B_{{\rm sys,n}},\label{eq:xin}\\
\xiL(s) &= B_{{\rm L},t}^2\,\xi_{\rm tot}(s)
 + 2B_{{\rm L},t}\BLDelta\,\xi_{\rm add}(s)\nonumber\\
&\quad + \BLDelta^2\bcip\,\hat\xi_{\rm CIP}(s)
 + B_{{\rm sys,L}},\label{eq:xiL}
\end{align}
where $\xi_{\rm tot}$ is the (nonlinearity-corrected) matter correlation
function, $\xi_{\rm add}$ is the transform of $[r(k)-r_{\rm lss}]P(k)$,
and the $B$ amplitudes absorb galaxy bias and the selection responses.
Nonlinear evolution is modelled as in S19: the BAO
feature is damped by a Gaussian factor $\exp[-(k_\ast k)^2]$ applied in
Fourier space, and out-of-phase oscillations from mode coupling are
included via the term $A_{\rm MC}\,\xi'(s)\,\xi^{(1)}(s)$ with
$\xi^{(1)}(s)=(2\pi^2)^{-1}\int k\,P(k)\,j_1(ks)\,{\rm d}k$
\citep{CrocceScoccimarro2008}. Constant offsets $B_{\rm sys}$ allow for
residual additive observational systematics (S19). All
oscillatory transforms are evaluated by direct quadrature of the damped
\textsc{camb} spectrum on a logarithmic $k$ grid.

\subsection{Redshift-space anisotropy}\label{sec:theory:rsd}

The marks defined in Section~\ref{sec:data:marks} weight galaxies but do
not alter their velocities, so at linear order both weighted fields obey
the Kaiser mapping \citep{Kaiser1987} with a common velocity term,
\begin{equation}
\delta^s_X(\mathbf{k}) = \left[b_X(k) + f\mu^2\right]\delta(\mathbf{k}),
\qquad X\in\{{\rm n,L}\},
\end{equation}
where $b_X(k)=B_{X,t}+\Delta b_X(k)$ contains the scale-dependent response
$\Delta b_X = B_{X,\Delta}[r(k)-r_{\rm lss}]$. Expanding to first order in
$\Delta b_X$, the multipoles of model~(\ref{eq:xin})--(\ref{eq:xiL})
become
\begin{align}
\xi_{0,X} &= \left(B_{X,t}^2 + \tfrac{2}{3}fB_{X,t}
+ \tfrac{f^2}{5}\right)\xi^{(0)}_{\rm tot}\nonumber\\
&\quad + \left(2B_{X,t}+\tfrac{2f}{3}\right)B_{X,\Delta}\,
\xi^{(0)}_{\rm add}\nonumber\\
&\quad + B_{X,\Delta}^2\bcip\,\hat\xi_{\rm CIP} + B_{{\rm sys}0,X},
\label{eq:xi0X}\\
\xi_{2,X} &= \left(\tfrac{4}{3}fB_{X,t} + \tfrac{4}{7}f^2\right)
\xi^{(2)}_{\rm tot}\nonumber\\
&\quad + \tfrac{4f}{3}B_{X,\Delta}\,\xi^{(2)}_{\rm add}
+ B_{{\rm sys}2,X},
\label{eq:xi2X}
\end{align}
with $\xi^{(\ell)}$ the $j_\ell$ transforms of the corresponding damped
spectra and $f=\Omega_{\rm m}(z)^{0.55}$ held fixed at its fiducial value.
This extension has two consequences. First, because CIPs are
compensated they source no peculiar velocities, and being uncorrelated
with the density field they contribute \emph{only to the monopole}: a
detected quadrupole counterpart would immediately implicate a bias-type
(adiabatic) origin rather than CIPs. Second, for any bias-type signal the
ratio of the quadrupole to monopole contributions of $\Delta b_X$ is
fixed by $f$ and $B_{X,t}$ with no free parameters, whereas purely
angular (imaging) contamination adds transverse power with a different
multipole signature. The comparison of $\dxi_2$ with the prediction
scaled from $\dxi_0$ therefore constitutes a stringent null test
(Section~\ref{sec:sys:kaiser}).

Equations~(\ref{eq:xi0X})--(\ref{eq:xi2X}) assume linear Kaiser
coefficients that are independent of $k$. Random small-scale velocities
damp the quadrupole below that prediction, and over the separations fitted
here the damping is not negligible for the DR1 LRG sample: against the same
data vector the evidence mildly prefers the damped model introduced below,
by a factor of $\nBFfog$ (Section~\ref{sec:results:bld}).

The redshift-space spectrum is therefore multiplied by a Lorentzian
fingers-of-god factor
\begin{equation}
D(k,\mu;\sigv) = \left[1 + \tfrac{1}{2}(k\mu\sigv)^2\right]^{-1},
\label{eq:fog}
\end{equation}
with $\sigv$ a free pairwise velocity dispersion. Because $D$ depends on
$\mu$ it does not factor out of the multipole integrals: the coefficients
$B_{X,t}^2$, $2fB_{X,t}$ and $f^2$ cease to be constants. Defining
\begin{equation}
I_\ell^{(n)}(k;\sigv) = \frac{2\ell+1}{2}\int_{-1}^{1}\!{\rm d}\mu\,
L_\ell(\mu)\,\mu^{2n} D(k,\mu;\sigv),
\end{equation}
the multipoles become, exactly,
\begin{align}
P_{\ell,X} &= P(k)\left[B_{X,t}^2 I_\ell^{(0)} + 2B_{X,t}f I_\ell^{(1)}
+ f^2 I_\ell^{(2)}\right]\nonumber\\
&\quad + 2B_{X,\Delta}P_{\rm add}(k)\left[B_{X,t} I_\ell^{(0)}
+ f I_\ell^{(1)}\right],
\label{eq:fogmult}
\end{align}
so that ten templates are required per $(k_*,\sigv)$ pair. For
$\sigv\to0$ one has $I_0^{(n)}=(1,\tfrac13,\tfrac15)$ and
$I_2^{(n)}=(0,\tfrac23,\tfrac47)$, recovering
equations~(\ref{eq:xi0X})--(\ref{eq:xi2X}) identically (verified
numerically to a fractional precision of $10^{-6}$), so that $\sigv=0$
reproduces the linear-Kaiser model exactly. The CIP term is left undamped,
since it is subdominant throughout and its damping is degenerate with the
overall amplitude that $B_{X,\Delta}^2\bcip$ already carries; this makes
the CIP limit marginally tighter than a fully damped treatment would.

\section{Data}\label{sec:data}

\subsection{DESI Data Release 1}\label{sec:data:desi}

We use the large-scale-structure (LSS) catalogues of DESI Data
Release 1 (v1.5pip for the LRGs and v1.5 for the BGS samples;
\citealt{DESI_DR1,DESI2024_LSScat}), which provide galaxy and
random catalogues with completeness corrections, redshift-failure
weights, imaging-systematic weights and FKP weights
\citep{FKP1994}. In v1.5pip the completeness weights are the
individual inverse probabilities of fibre assignment. Each object enters the estimators with total weight
$w={\rm WEIGHT}\times{\rm WEIGHT\_FKP}$; the random catalogues carry the
corresponding weights and radial distribution by construction. Fibre
assignment and completeness, corrected by these standard weights, cannot
bias $\dxi$. The mark is photometric and attached identically to every
observed galaxy in both weightings, so the two fields share the same
objects, weights and angular selection, and any residual assignment
systematic is common to both and cancels in the difference;
fibre-collision scales in any case lie far below the $s>40\hMpc$ fitting
range. Angular
positions and redshifts are converted to comoving Cartesian coordinates
in the DESI fiducial cosmology.

\subsection{The LRG sample}\label{sec:data:lrg}

\begin{figure*}
\includegraphics[width=\textwidth]{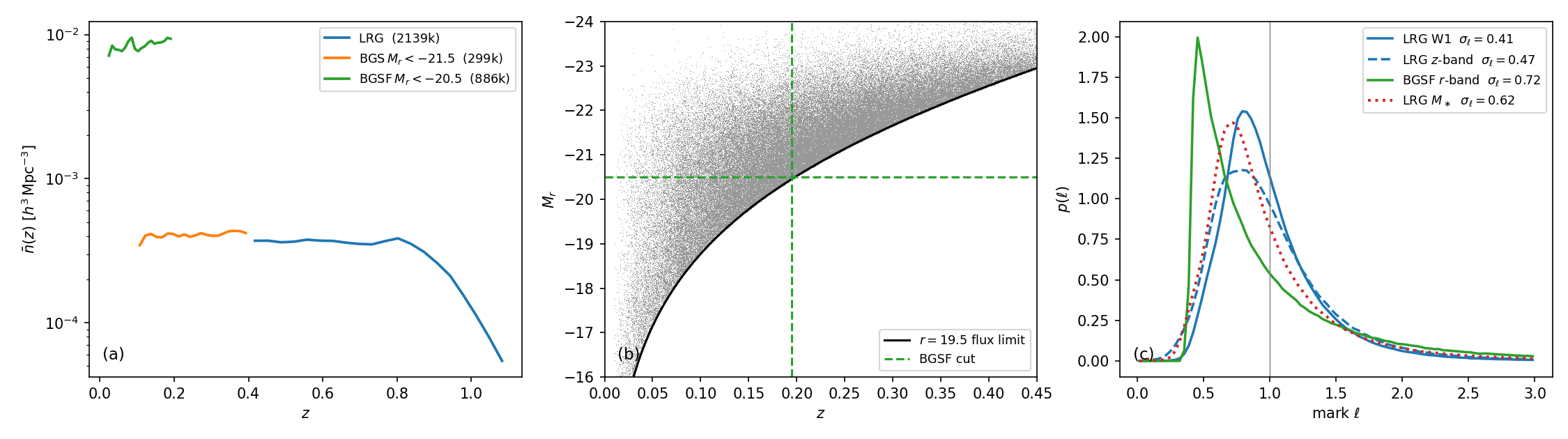}
\caption{The three samples. (a) Comoving number density; the BGSF sample is
roughly thirty times denser than the LRGs but spans a far smaller volume, the
trade-off examined in Section~\ref{sec:results:bgsf}. Its density is flat with
redshift, as a volume-limited selection requires. (b) The $M_r$--$z$ plane for
BGS\_BRIGHT, with the $r<19.5$ flux limit (solid) and the BGSF cuts (dashed).
The two intersect at $(z,M_r)=(0.195,-20.5)$, which is what makes the sample
volume-limited. (c) Mark distributions, all normalised to unit mean by
construction. The near-infrared LRG mark is the narrowest and the
stellar-mass mark is broad largely because of mass-estimation noise
(Section~\ref{sec:data:marks}).}
\label{fig:data}
\end{figure*}

The DR1 LRG clustering sample contains 2,138,575 galaxies with
$0.4<z<1.1$ (1,476,090 in the north Galactic cap and 662,485 in the
south), selected as described in \citet{Zhou2023_LRG}. LRGs are ideal for
the present measurement: they are luminous, strongly biased
($b\simeq2$), have exquisitely uniform photometry in the near-infrared,
and their rest-frame near-infrared light is an excellent stellar-mass
proxy. The pair-weighted effective redshift,
$z_{\rm eff}=\sum_i w_i^2\bar n_i z_i/\sum_i w_i^2\bar n_i$, is
$z_{\rm eff}=0.758$; its redshift distribution is shown in
Fig.~\ref{fig:data}(a).

\subsection{The BGS sample}\label{sec:data:bgs}

As an independent low-redshift check we use the BGS\_BRIGHT-21.5
clustering sample, comprising 217,614 galaxies in the north Galactic cap
and 82,429 in the south over $0.1<z<0.4$, of which 299,230 (99.7 per
cent) pass the flux and weight cuts. Its pair-weighted effective
redshift is $z_{\rm eff}=0.289$, the value at which its templates were
computed.

The statistical weight of this sample is modest, but it is selected on
\emph{absolute} magnitude ($M_r<-21.5$) rather than apparent flux, and is
therefore approximately volume-limited. This does \emph{not} remove the
BL11 selection response:
a perturbation to galaxy luminosities still moves objects across an
absolute-magnitude threshold, so the coefficients $C_{\rm min}$ and
$D_{\rm min}$ of Appendix~\ref{app:marks} remain of order unity and are
in fact comparable to those of the flux-limited samples. What it removes
is the dependence of the selection boundary on \emph{observing
conditions}: an intrinsic threshold does not move with imaging depth,
which is the mechanism behind the depth-dependent mark trends of
Section~\ref{sec:sys:imaging}. The threshold is also constant in
redshift rather than rising with distance, so the response is uniform
across the sample. A signal seen consistently in BGS and in the
flux-limited LRG sample is therefore difficult to attribute to
depth-related selection effects, which act very differently in the two.

The absolute-magnitude cut has two further consequences.
First, truncating the luminosity function from below narrows the range
of the mark: we find $\sigma_\ell=0.33$ ($r$-band) and $0.39$ (W1),
against $0.47$ and $0.41$ for the LRGs, so BGS carries less constraining
power on $\BLDelta$ per galaxy. Second, the theoretical response coefficient
differs from the flux-limited case and must be rederived
(Appendix~\ref{app:marks}). Unlike the LRG catalogues, the BGS
clustering files carry dereddened fluxes internally
(\texttt{flux\_\{g,r,z,w1,w2\}\_dered}), so no photometric cross-match
is required; marks are built from the $r$-band and W1 fluxes using
equation~(\ref{eq:mark}) exactly as for the LRGs.

Because BGS spans a much smaller comoving volume, at fixed solid angle
its jackknife regions subtend far fewer $\hMpc$ than the LRG ones. We
therefore use $N_{\rm JK}=128$ regions for BGS and restrict its fits to
$s<150\hMpc$; even so the Hartlap factor is $0.65$, and the BGS
covariance is appreciably noisier than the LRG one.

\subsection{A faint volume-limited BGS sample}\label{sec:data:bgsf}

Appendix~\ref{app:marks} shows that the amplitude of the relative-clustering
term in $\dxi$ is controlled by the selection factor
$S\equiv1+D_{\rm min}-C_{\rm min}$, which falls to $0.115$ for the LRGs
because a bright threshold makes the number- and luminosity-weighted fields
respond almost identically to a perturbation in the baryon fraction. This
motivates a sample selected near $L_\ast$, where $S$ is several times larger.
We therefore construct a third sample, denoted BGSF, from the flux-limited
BGS\_BRIGHT catalogue by imposing $M_r<-20.5$ and $z<0.195$. The
$r<19.5$ flux limit reaches exactly $M_r=-20.5$ at $z=0.195$, so the sample
is volume-limited by construction. It contains 885,892 galaxies (648,619
north, 237,273 south) with $z_{\rm eff}=0.158$. Absolute magnitudes for this
sample are computed with $h=0.6736$ rather than in the $M-5\log h$ convention
used for the BGS\_BRIGHT-21.5 threshold, so that its cut corresponds to
$M_r-5\log h<-19.64$; with $M_{\ast r}-5\log h=-20.44$ this gives
$L_{\rm min}/L_\ast=0.48$ and $S=0.41$, a factor $3.6$ larger than the LRG
value. (The BGS\_BRIGHT-21.5 threshold, quoted in the $M-5\log h$ convention
throughout, corresponds to $L_{\rm min}/L_\ast=2.65$.) Its mark distribution is correspondingly broader,
$\sigma_\ell=0.72$ ($r$-band) and $0.79$ (W1), against $0.41$ for the LRG W1
mark. Absolute magnitudes are computed directly from the dereddened $r$-band
fluxes with the mean BGS k-correction, a procedure that reproduces the
official BGS\_BRIGHT-21.5 selection exactly.

The catalogue randoms carry the $n(z)$ of the
parent \emph{flux-limited} sample, which is not the radial selection of a
volume-limited subsample. The random redshifts are therefore redrawn from
the weighted data $n(z)$; retaining the catalogue redshifts would imprint a
spurious radial gradient directly on $\dxi$.

\subsection{Photometry and marks}\label{sec:data:marks}

Because the LSS clustering catalogues carry no photometry, we
cross-match them by \texttt{TARGETID} to the Legacy Surveys DR9
photometric catalogue \citep{Dey2019}, retrieved through the NOIRLab
Astro Data Lab; 99.998 per cent of the LRG sample is matched. Fluxes are
corrected for Milky Way extinction using the tabulated filter-specific
transmissions.

We weight each galaxy by a dimensionless \emph{mark}
\begin{equation}
\ell_i = \frac{F_i}{\langle F\rangle(z_i)},
\label{eq:mark}
\end{equation}
the ratio of its extinction-corrected flux to the mean flux of the
sample at its redshift, computed in a sliding window of half-width
$\Delta z=0.02$. At fixed redshift the flux ratio equals the luminosity
ratio, so equation~(\ref{eq:mark}) is equivalent to a luminosity weight
in which the \emph{mean} k-correction, the distance modulus and the mean
luminosity evolution cancel identically -- a substantial simplification
relative to the absolute-luminosity weighting of S19, and one that
enforces $\langle\ell\rangle(z)=1$ at every redshift, so that the
weighted and unweighted samples share the same radial selection
function.

The normalisation does \emph{not} remove the object-to-object scatter in
k-correction at fixed redshift, which depends on each galaxy's spectral
energy distribution. The two bands bound it directly, because they share
the same luminosity and their marks differ at fixed $z$ only through
colour: $\sigma(\ln\ell_z-\ln\ell_{\rm W1})=\nsigcol$, or $\nsigcolmag$~mag,
with the two marks correlated object by object at $r=\nmarkcorr$. The individual scatters
are $\sigma(\ln\ell_z)=\nsigmarkz$ and
$\sigma(\ln\ell_{\rm W1})=\nsigmarkw$, so if the W1 mark were pure
luminosity the implied $z$-band excess would be $\nsigkz$, consistent
with the differential measurement. This is the expected ordering: at
$z_{\rm eff}$ the W1 channel samples the rest-frame near-infrared near
$2\,\mu$m, where k-corrections are small and weakly dependent on SED,
whereas the $z$ band samples $\simeq0.5\,\mu$m, close to the $4000$\,\AA{}
break where they are neither. The W1 mark is therefore consistent with
a pure luminosity weight while the $z$-band mark is not.

Marks are clipped to $\ell\in[0.1,10]$ to bound the shot-noise contribution
of outliers; the clipped fraction is $\la1.2\times10^{-4}$
(Appendix~\ref{app:marks:norm}). Marks are constructed from the $z$-band
flux ($\sigma_\ell\simeq0.47$) and from the WISE W1 flux
($\sigma_\ell\simeq0.41$). W1 was adopted as the baseline before any
correlation function was fitted, on the grounds set out in
Section~\ref{sec:sys:imaging}: WISE imaging is independent of the Legacy
Surveys tiling that defines the optical depth pattern, near-infrared
extinction is small, and $z$-band flux enters the LRG target selection
directly and so couples the mark to the selection boundary. At LRG redshifts
W1 also samples rest-frame $\sim0.9$--$1.6\,\mu$m, tracking stellar mass more
closely than the rest-optical.

A third, stellar-mass mark is constructed from the \textsc{FastSpecFit} DR1
value-added catalogue \citep{fastspecfit}, which supplies \texttt{LOGMSTAR}
for every galaxy in the LRG sample. Against the independent CIGALE fits of
\citet{Siudek2024} on the 130,588 objects in common, these masses show a
median offset of $-0.10$\,dex and a scatter of $0.34$\,dex. The resulting
mark has $\sigma_\ell=0.62$.

This mark is the noisiest of the three, because of mass-estimation
errors, and is quoted throughout as a check rather than as the baseline
(Appendix~\ref{app:marks:mstar}).

\section{Measurement}\label{sec:measure}

\subsection{Estimator}\label{sec:measure:est}

For each weighting we estimate the correlation function with the
Landy--Szalay estimator \citep{LandySzalay1993},
$\xi=({\rm DD}-2{\rm DR}+{\rm RR})/{\rm RR}$, where the data weights are
$w_i$ for $\xin$ and $w_i\ell_i$ for $\xiL$, and the random catalogue --
identical for all weightings -- carries the standard LSS weights.
Because the marks satisfy $\langle\ell\rangle(z)=1$ by construction, the
same randoms are unbiased for both fields; this replaces the
data-shuffled $(z,L)$ random weighting used by S19.
Using identical randoms also cancels the random-count noise in the
difference $\dxi=\xiL-\xin$. Pair counts are computed with
\textsc{GRAMSCI} \citep{gramsci,gramscitwo,gramscicode} in 32 linear bins of $5\hMpc$ over
$40<s<200\hMpc$, and in 201 $\mu$-bins over $-1<\mu<1$ for the
multipole analysis, from which $\ell=0,2$ are projected. The two
Galactic caps are counted jointly (no pair spans the gap at these
scales), yielding combined-cap estimates directly.

\subsection{Covariance}\label{sec:measure:cov}

We estimate the joint covariance of $(\xin,\xiL)$ -- and of their
multipoles -- by delete-one jackknife over $N_{\rm JK}$ contiguous
angular regions defined by a K-means partition of the random catalogue
on the sphere ($N_{\rm JK}=256$ for the monopole analysis, 400 for the
multipole analysis). The strong correlation between $\xin$ and $\xiL$
makes the joint matrix essential (S19); errors on
$\dxi$ are computed from per-realisation differences, so the shared
cosmic variance cancels exactly as it does in the data. Inverse
covariances are debiased with the Hartlap factor \citep{Hartlap2007}
($\nhartmono$ and $\nhartmp$ for the $\nnbmono$- and $\nnbmp$-element
monopole and multipole data vectors, from $\nnjkmono$ and $\nnjkmp$ jackknife
regions respectively). Appendix~\ref{app:jk} validates the jackknife errors
against the mark-shuffle ensemble of Section~\ref{sec:sys:shuffle}, an
analytic Gaussian covariance and the DR1 \textsc{EZmock} suite, and uses
jackknives repeated on individual mocks to calibrate the Hartlap and
\citet{Percival2014} corrections, which a jackknife covariance does not
satisfy exactly: intervals from the multipole fits are inflated by the
measured factor $\ncalr$ and their Bayes factors are computed with the
likelihood rescaled to match.

\subsection{Model fitting}\label{sec:measure:fit}

We sample the posterior of
\begin{equation}
\theta = \{B_{{\rm n},t},B_{{\rm L},t},\bnd,\BLDelta,\bcip,
B_{\rm sys,n},B_{\rm sys,L},A_{\rm MC},k_\ast\},
\end{equation}
augmented in the multipole fits by the two quadrupole offsets
$B_{{\rm sys}2,\rm n}$, $B_{{\rm sys}2,\rm L}$ and by $\sigv$, using
nested sampling with \textsc{dynesty} \citep{dynesty}, with $n_{\rm live}=500$
live points and multi-ellipsoid bounds. Fits with $\bcip=0$ use static
sampling, with random-walk proposals (uniform sampling within the bounds for
fewer than ten parameters) and a termination criterion
${\rm d}\ln Z<0.1$; fits with $\bcip$ free, and the single-field injection
fits with $A=3$, 5 and 30 (Appendix~\ref{app:robust:inject}), use dynamic
sampling with slice proposals.
The priors are uniform, follow S19 with one change described below, and are
listed in Table~\ref{tab:priors}. Nested sampling also returns the Bayesian
evidence, and model selection between $\BLDelta\neq0$ and $\BLDelta=0$ uses
evidence ratios as in S19 (Section~\ref{sec:results:bld}). Effective sample
sizes are $\nessmin\times10^{3}$--$\nessmax\times10^{3}$ per run.

The two multipoles are fitted over different ranges. $\xi_0$ is fitted over
$40<s<200\hMpc$ and $\xi_2$ over $40<s<140\hMpc$\rev{. The quadrupole is
cut because its bins beyond $140\hMpc$ add almost nothing to the constraint
while lengthening a data vector whose covariance comes from $\nnjkmp$
jackknife regions: extending $\xi_2$ to $200\hMpc$ reduces the error on
$\BLDelta-\bnd$ by $\ndifffullgain$ per cent and moves $\BLDelta$ by
$\nBLfullshiftsig$ times its statistical error
(Appendix~\ref{app:robust:model}), but lowers the Hartlap factor from
$\nhartmp$ to $\nhartfull$, and the covariance calibration of
Appendix~\ref{app:jk} is made for the shorter vector. The quadrupole serves
here mainly as a diagnostic, in the Kaiser test of
Section~\ref{sec:sys:kaiser}, which uses $s<140\hMpc$}. Cutting only $\xi_2$ retains the $12$ monopole bins that
a symmetric cut would discard, at no cost in precision on the constrained
parameter combination. The joint data vector has $\nnbinmp$ elements.

The fingers-of-god dispersion $\sigv$ of equation~(\ref{eq:fog}) is
marginalised over in the multipole fits. It is not introduced in the
monopole-only fits, where a $\mu$-dependent damping is not separable from the
isotropic $k_\ast$ and from $B_{X,t}$, both of which are
free (Appendix~\ref{app:robust:model}).

Because $\bcip$ enters equations~(\ref{eq:xin})--(\ref{eq:xiL}) only through
the products $B_{X,\Delta}^2\bcip$, its posterior has the geometry of a
funnel. It is sampled with dynamic nested sampling and, as the reference for
the CIP limit, with the reparametrisation $v\equiv\bcip(\bnd^2+\BLDelta^2)$,
in which the likelihood is linear. The marginal
$\bcip$ and $\BLDelta$ depend on the treatment while their product does not,
so $\BLDelta$ is quoted from the $\bcip=0$ model and the CIP constraint as
the product. Two models are therefore reported: the baseline $\bcip=0$, and
the CIP-marginalised case with $\bcip\ge0$, the one change to the priors of
S19, since a power-spectrum amplitude cannot be negative.

\begin{table}
\caption{Uniform priors on the model parameters, following S19 except for
$\bcip$, which is restricted to non-negative values
(Section~\ref{sec:measure:fit}): in the reference CIP-marginalised fit it is
sampled through $v\equiv\bcip(\bnd^2+\BLDelta^2)$, and in the direct
dynamic-slice treatment (Section~\ref{sec:results:cip}) the S19 range is retained
with the negative half removed. The two additional quadrupole offsets
$B_{{\rm sys}2,X}$ appear only in the multipole fits. The injection fits of
Appendix~\ref{app:robust:inject} with $A\ge10$ widen the $\bnd$, $\BLDelta$
prior to $\mathcal{U}[-30,30]$.}
\label{tab:priors}
\begin{tabular}{ll}
\toprule
Parameter & Prior \\
\midrule
$B_{{\rm n},t}$, $B_{{\rm L},t}$ & $\mathcal{U}[0,5]$ \\
$\bnd$, $\BLDelta$ & $\mathcal{U}[-10,10]$ \\
$\bcip$ & $0$ (baseline); $v\sim\mathcal{U}[0,0.05]$ or $\mathcal{U}[0,0.3]$ \\
$B_{\rm sys,n}$, $B_{{\rm sys}2,\rm n}$ & $\mathcal{U}[-1.5,1.5]\times10^{-3}$ \\
$B_{\rm sys,L}$, $B_{{\rm sys}2,\rm L}$ & $\mathcal{U}[-1,1]\times10^{-2}$ \\
$A_{\rm MC}$ & $\mathcal{U}[0,6]$ \\
$k_\ast$ & $\mathcal{U}[0,10]\hMpc$ \\
$\sigv$ & $\mathcal{U}[0,12]\hMpc$ \\
\bottomrule
\end{tabular}
\end{table}

\section{Results}\label{sec:results}

\subsection{The luminosity-weighted correlation function}\label{sec:results:dxi}

\begin{figure*}
\includegraphics[width=\textwidth]{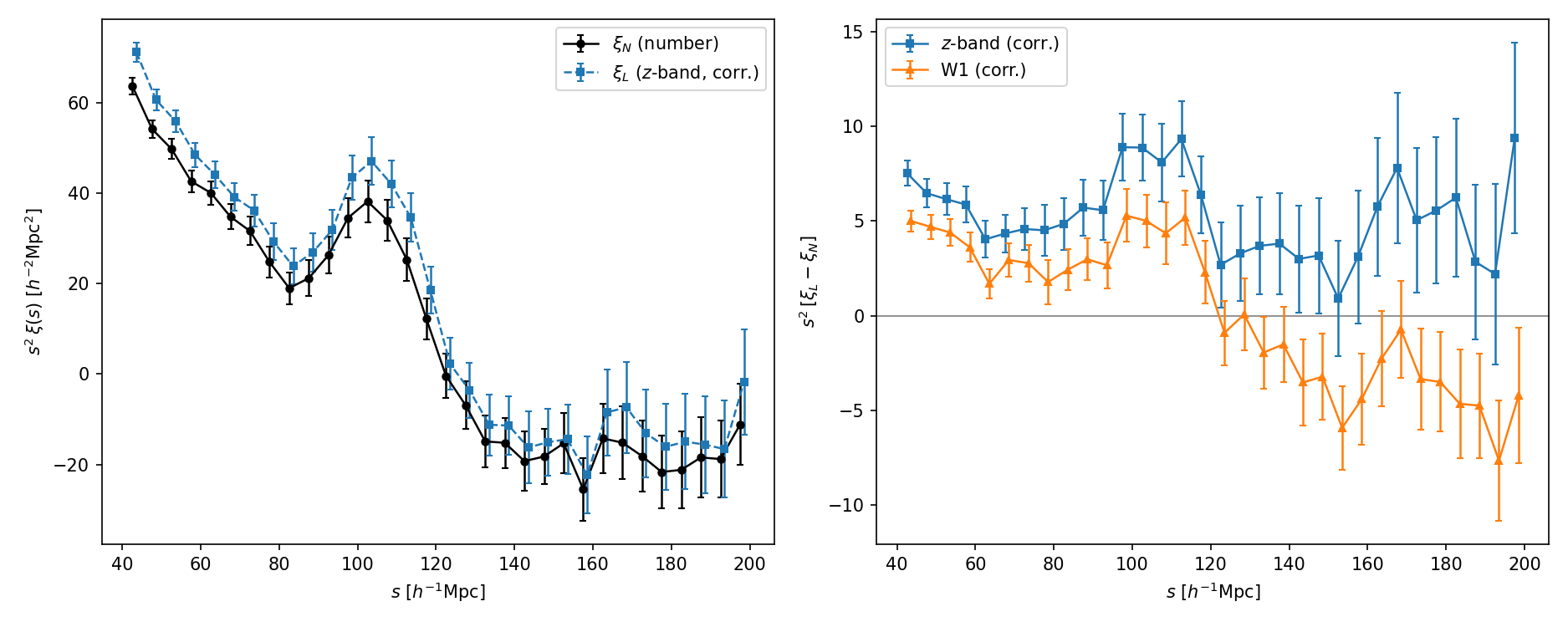}
\caption{Monopole correlation functions of the DESI DR1 LRG sample
($2.1\times10^6$ galaxies, NGC+SGC, $0.4<z<1.1$), with 256-region jackknife
errors. Left: the number-weighted $\xin$ and the $z$-band luminosity-weighted
$\xiL$. Right: their difference $\dxi$ for the $z$-band and W1 marks, with
errors formed from per-realisation differences so that the cosmic variance
shared by the two fields cancels.}
\label{fig:dxi}
\end{figure*}

\begin{figure*}
\includegraphics[width=\textwidth]{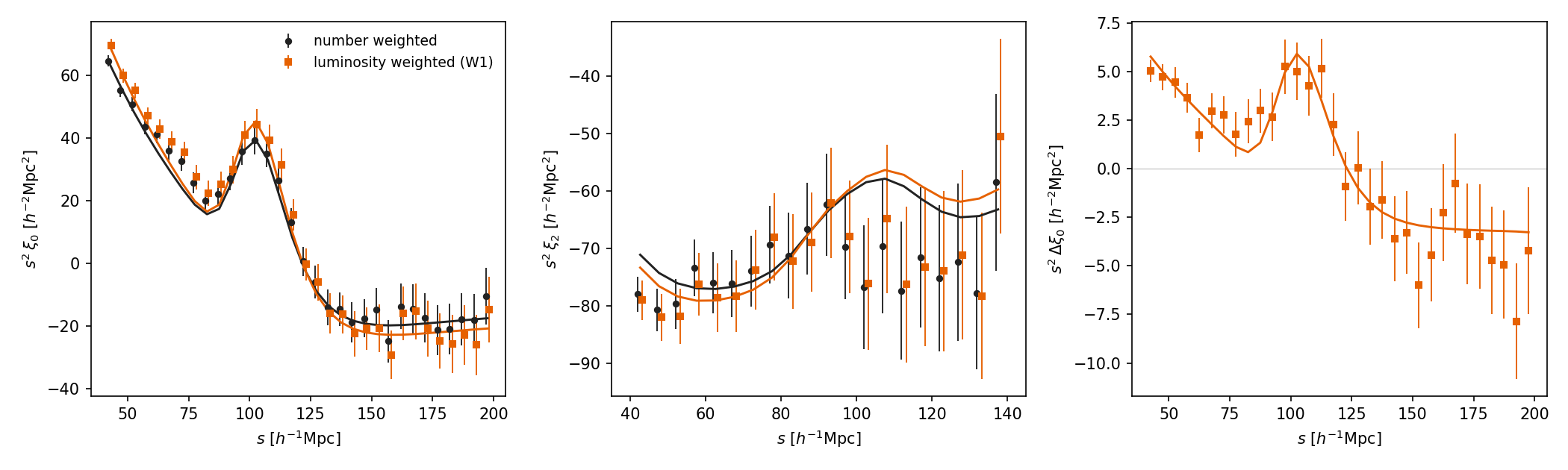}
\caption{Baseline fit to the DESI DR1 LRG multipoles with the
de-trended W1 mark: the monopole (left) and quadrupole (centre) of the
number-weighted (black) and luminosity-weighted (orange) fields, and the
monopole difference $\dxi$ (right), with 400-region jackknife errors. Lines
are the best-fitting fiducial model ($\bcip=0$, fingers-of-god damping;
$\chi^2_{\rm min}=\nfitchibase$ for 104 points) over the fitted ranges,
$40<s<200\hMpc$ for $\xi_0$ and $40<s<140\hMpc$ for $\xi_2$. The BAO-scale
feature in $\dxi$ and its zero-crossing at $s\simeq120\hMpc$ are captured by
the scale-dependent bias model.}
\label{fig:fit}
\end{figure*}

Figure~\ref{fig:dxi} shows the number-weighted and luminosity-weighted
monopoles and their difference. Both correlation functions display the
BAO peak at $s\simeq100\hMpc$ at high signal-to-noise. The difference
$\dxi=\xiL-\xin$ is positive at essentially all separations -- the
expected consequence of the luminosity dependence of LRG bias -- and is
detected at overwhelming significance: for the de-trended marks
$\chi^2=\nchidxiz$ ($z$-band) and $\nchidxiw$ (W1) for \nndxibin{} degrees of
freedom against the null hypothesis $\dxi=0$. $\dxi$ itself exhibits a BAO-scale feature at
$s\simeq95$--$115\hMpc$ in both bands, and this is the signature through which
the scale-dependent amplitudes $\BLDelta$ and $\bcip$ are constrained.
Fig.~\ref{fig:fit} shows the baseline fit.

\subsection{Constraints on relative clustering}\label{sec:results:bld}

The main results are these. The baseline fit gives
$\BLDelta=\nBLbase\rev{\,({\rm stat})\pm\nBLsys\,({\rm sys})}$,
consistent with zero and with the BL11 prediction. The data constrain the
difference $\BLDelta-\bnd=\nBLdiff\rev{\,({\rm stat})\pm\ndiffsys\,({\rm sys})}$
far better than the common mode of the
two amplitudes, along which the selection places a physical signal. With the
selection-predicted ratio imposed, $\BLDelta=\nBLratio$, $\nratiosigBL\sigma$
below the prediction, but a signal of the predicted size would move this fit
by only $\npredsig\sigma$ (Section~\ref{sec:sys:inject}), so DR1 is not
sensitive to the predicted amplitude. The CIP constraint is
$\BLDelta^2\bcip<\nprodprod$ (Section~\ref{sec:results:cip}).
Section~\ref{sec:sys} tests these results against systematics and modelling
choices (Table~\ref{tab:robust}); of the two amplitudes,
$\BLDelta-\bnd$ is the more stable. \rev{The systematic errors are the
largest effects of the modelling choices of Section~\ref{sec:sys:cuts}.}

Table~\ref{tab:fits} summarises the marginalised constraints across all
analysis variants. The baseline analysis (de-trended W1 mark, joint
$\xi_0+\xi_2$ with the scale cuts and fingers-of-god term of
Section~\ref{sec:measure:fit}, $\bcip=0$) gives
\begin{equation}
\BLDelta = \nBLbase\rev{\,({\rm stat})\pm\nBLsys\,({\rm sys})},
\end{equation}
\rev{with} $P(\BLDelta>0)=\nBLbaseP$, consistent with zero and with the BL11 prediction of $\approx2.6$. \rev{The
systematic error is the largest shift of the posterior median among the
modelling variants of Section~\ref{sec:sys:cuts}.} Bayesian model comparison gives
$\ln(E_{\BLDelta\neq0}/E_{\BLDelta=0})=\nlnBdetect$, mildly favouring the
absence of a scale-dependent term but inconclusive on the Jeffreys scale.
The evidence ratio depends on the prior range: with a near-Gaussian
posterior the Savage--Dickey ratio is analytic, giving $\ln B=\nsdlnBlo$,
$\nsdlnBmid$ and $\nsdlnBhi$ for priors $\mathcal{U}[-5,5]$,
$\mathcal{U}[-10,10]$ and $\mathcal{U}[-20,20]$ respectively, so the sign
flips for a prior half as wide as the default, which is itself some four
times any theoretical expectation.

The combination that the data constrain (Section~\ref{sec:sys:inject}) is
\begin{equation}
\BLDelta-\bnd = \nBLdiff\rev{\,({\rm stat})\pm\ndiffsys\,({\rm sys})},
\end{equation}
which is $\nBLdiffsig\sigma$ from zero \rev{on the statistical error alone,
and $\nBLdiffsigtot\sigma$ with the systematic error added in quadrature.
The systematic error covers the two largest effects among the same
variants: the difference moves by $\ndiffsysshift$ when the damping is fitted
separately for each field, and its interval widens by $\nbbdiffwiden$ per
cent, or $\ndiffbbquad$ in quadrature, when a broadband polynomial is added.
Part of the constraint on the difference therefore comes from the smooth
shape of the correlation functions rather than from the BAO-scale feature
(Appendix~\ref{app:robust:model}).} It responds stably to signals
injected into $\xiL$ and is far more stable against
the scale cut and velocity model than $\BLDelta$ (Sections~\ref{sec:sys:cuts}
and~\ref{sec:sys:inject}). It is also the harder quantity to interpret
physically, because the selection response of
Appendix~\ref{app:marks:response} predicts $\BLDelta\simeq1.02\,\bnd$ for
this sample, so a large difference is not expected. It is therefore reported
as the robust measurement, while the physical comparison with BL11 is based
on the fit with that ratio imposed.

A physical signal moves both amplitudes in this ratio, along their common
mode, which the data constrain poorly. Under the fiducial priors the ratio
of prior to posterior width is $\ngainSfid$ for the common mode
$S=(\BLDelta+\bnd)/2$, $\ngainBLfid$ for $\BLDelta$ and $\ngainDfid$ for
the difference $D=\BLDelta-\bnd$.\footnote{Ratios of prior to posterior
standard deviation. Under the fiducial priors these use the mock-calibrated
likelihood (Appendix~\ref{app:jk}), whose width is set by the likelihood
rather than by a post hoc factor.} Sampling $S$ and
$D$ directly, with priors $\mathcal{U}[-30,30]$ and $\mathcal{U}[-10,10]$
wide enough not to shape the posterior, gives $S=\nSsumdiff$ and
$D=\nDsumdiff$, narrower than their priors by factors of $\ngainS$ and
$\ngainD$. The data alone thus constrain the common mode to
$\pm\nsigSwide$, more loosely than the fiducial prior, which implies a
standard deviation of $\npriorSfid$ for it, so the marginalised $\BLDelta$ above is shaped by the prior
as well as by the data. Imposing the selection ratio,
$\BLDelta=\nselratio\,\bnd$, gives the one-parameter fit
\begin{equation}
\BLDelta=\nBLratio,
\end{equation}
which moves by only $\nratiowideshift$ when the prior is widened to
$\mathcal{U}[-30,30]$. For the common response,
$\BLDelta=(1+D_{\rm min})\,b_{{\rm L},\Delta}$
(Table~\ref{tab:response}), this is $b_{{\rm L},\Delta}=\nblratio$,
against the $\nblunder$ that reproduces the BL11 prediction. The value lies below the marginalised
$\BLDelta$ because the data prefer a positive difference, which the
constraint removes, and $S$ and $D$ are correlated at $\ncorrSD$. Zero lies
$\nratiosigzero\sigma$ and the BL11 prediction $\nratiosigBL\sigma$ above
it, but a signal of the predicted size would move it by only
$\npredsig\sigma$ (Section~\ref{sec:sys:inject}), so the fit does not
discriminate between the two.

Across the five LRG multipole variants with $\bcip=0$ the posterior medians span
$\nBLrangelo$ to $\nBLrangehi$ and $P(\BLDelta>0)$ runs from $\nPmin$ to
$\nPmax$: every mark is consistent with zero and none prefers a
positive value at even the $1\sigma$ level. The BGS\_BRIGHT-21.5 $r$-band
mark returns $\BLDelta=\nBLbgsr$; that sample is the least constraining of
the three, with the smallest effective volume and a 128-region jackknife
giving a Hartlap factor of $0.65$, so its sign carries no significance.
All the samples are mutually consistent given the widths of the posteriors,
and they straddle zero rather than concentrating near the BL11 value.

Two internal checks support the fit. The linear bias of the
number-weighted field, $B_{{\rm n},t}=\nBnt$, agrees with independent DESI
LRG determinations. The fingers-of-god dispersion is consistent across all
five marks, $\sigv=\nsigvlo$--$\nsigvhi\hMpc$ (equivalently
$\simeq\nsigvkms\,{\rm km\,s^{-1}}$), a spread of $\nsigvspread$ per cent;
since these are the same galaxies weighted differently, $\sigv$ must agree
between them, and its agreement indicates that the term captures the
velocity field rather than absorbing noise. Its inclusion is mildly
preferred: against the same $\nnbinmp$-element data vector,
$\ln B=\nlnBfog$ in favour of the fingers-of-god model over linear Kaiser
coefficients.

The joint $\xi_0+\xi_2$ fits give $\BLDelta=\nBLbase$ against $\nBLmono$ for
the monopole alone. At DR1 precision the quadrupole adds little statistical
precision (Appendix~\ref{app:robust:model}). Its value is diagnostic, through
the Kaiser-consistency test of Section~\ref{sec:sys:kaiser}, and it
constrains the velocity dispersion. Extracting genuine statistical gain from
the anisotropy will require a model of the redshift-space quadrupole valid to
smaller scales together with a window-convolved estimator, both deferred to
future work.

\begin{table*}
\caption{Marginalised constraints on the scale-dependent luminosity bias
$\BLDelta$ and the CIP amplitude $\bcip$ across analysis variants, all from
nested sampling. $^{\dagger}$Baseline. Errors are 68 per cent credible
intervals. In the $\bcip\ge0$ rows only the product $\BLDelta^2\bcip$ is
quoted, as a 95 per cent upper limit: under CIP marginalisation the
marginal $\BLDelta$ and $\bcip$ are prior- and sampler-dependent
(Sections~\ref{sec:measure:fit} and~\ref{sec:results:cip}) and are not quoted.
These rows use the dynamic-slice treatment; the reparametrised treatment
gives the slightly weaker $<\nprodprod$ adopted as the headline limit. LRG multipole fits use $40<s<200\hMpc$ for
$\xi_0$ and $40<s<140\hMpc$ for $\xi_2$ (Section~\ref{sec:measure:fit}) and
marginalise over $\sigv$; LRG monopole fits and BGS and BGSF use
$40<s<200$ and $40<s<150\hMpc$ respectively with no $\sigv$, since a
$\mu$-dependent damping is not separable from $k_\ast$ in a monopole-only
fit. Values of $\ln Z$ are comparable only between rows sharing a data
vector, and are from the Hartlap-corrected likelihood; the baseline
Bayes factors quoted in the text use the mock-calibrated likelihood
(Appendix~\ref{app:jk}). $N_{\rm d}$ is the number of data points,
$N_{\rm p}$ the number of free parameters and $\chi^2_{\rm min}$ the
best-fitting $\chi^2$ of the same likelihood, so the goodness of fit
follows from $\chi^2_{\rm min}$ for about $N_{\rm d}-N_{\rm p}$ degrees of
freedom. The monopole-only $\bcip\ge0$ fits are absent because they
failed to converge.}
\label{tab:fits}
\begin{tabular}{llllcccrrrr}
\toprule
Statistic & Sample & Mark & Model & $\BLDelta$ & $P(\BLDelta>0)$ &
$\BLDelta^2\bcip$ (95\%) & $N_{\rm d}$ & $N_{\rm p}$ &
$\chi^2_{\rm min}$ & $\ln Z$ \\
\midrule
$\xi_0+\xi_2$ & LRG & W1 (corr.)$^{\dagger}$ & $\bcip=0$ & $+0.63^{+5.36}_{-5.35}$ & 0.55 & -- & 104 & 11 & $101.2$ & $-78.2$ \\
$\xi_0$ & LRG & W1 (corr.) & $\bcip=0$ & $+2.37^{+4.76}_{-5.20}$ & 0.69 & -- & 64 & 8 & $63.4$ & $-53.1$ \\
$\xi_0+\xi_2$ & LRG & $z$ (corr.) & $\bcip=0$ & $+0.08^{+5.65}_{-4.84}$ & 0.51 & -- & 104 & 11 & $108.5$ & $-81.1$ \\
$\xi_0$ & LRG & $z$ (corr.) & $\bcip=0$ & $+3.31^{+4.60}_{-5.19}$ & 0.76 & -- & 64 & 8 & $61.9$ & $-51.5$ \\
$\xi_0+\xi_2$ & LRG & $M_\ast$ & $\bcip=0$ & $-0.99^{+5.27}_{-5.01}$ & 0.41 & -- & 104 & 11 & $102.6$ & $-77.1$ \\
$\xi_0$ & LRG & $M_\ast$ & $\bcip=0$ & $+1.20^{+4.78}_{-4.20}$ & 0.62 & -- & 64 & 8 & $63.4$ & $-52.0$ \\
$\xi_0+\xi_2$ & LRG & W1 (raw) & $\bcip=0$ & $+0.42^{+5.69}_{-5.07}$ & 0.54 & -- & 104 & 11 & $101.6$ & $-78.4$ \\
$\xi_0+\xi_2$ & LRG & $z$ (raw) & $\bcip=0$ & $+0.41^{+5.58}_{-4.87}$ & 0.54 & -- & 104 & 11 & $107.5$ & $-80.5$ \\
$\xi_0$ & BGS & $r$ & $\bcip=0$ & $-2.23^{+5.80}_{-5.68}$ & 0.34 & -- & 44 & 8 & $40.6$ & $-36.3$ \\
$\xi_0$ & BGS & W1 & $\bcip=0$ & $+0.25^{+6.54}_{-6.90}$ & 0.52 & -- & 44 & 8 & $24.5$ & $-27.3$ \\
$\xi_0+\xi_2$ & LRG & W1 (corr.) & $\bcip\ge0$ & -- & -- & $<0.0099$ & 104 & 12 & $100.7$ & $-82.5$ \\
$\xi_0+\xi_2$ & LRG & $z$ (corr.) & $\bcip\ge0$ & -- & -- & $<0.0095$ & 104 & 12 & $107.9$ & $-85.4$ \\
$\xi_0+\xi_2$ & LRG & $M_\ast$ & $\bcip\ge0$ & -- & -- & $<0.0099$ & 104 & 12 & $101.5$ & $-81.3$ \\
$\xi_0$ & BGSF & $r$ & $\bcip=0$ & $+1.99^{+6.09}_{-7.49}$ & 0.62 & -- & 44 & 8 & $42.6$ & $-35.7$ \\
$\xi_0$ & BGSF & W1 & $\bcip=0$ & $+3.46^{+5.10}_{-7.28}$ & 0.72 & -- & 44 & 8 & $37.4$ & $-33.1$ \\
\bottomrule
\end{tabular}
\end{table*}

\subsection{Constraints on CIPs}\label{sec:results:cip}

$\bcip$ enters the observable only through $B_{X,\Delta}^2\bcip$
(Section~\ref{sec:measure:fit}), so the marginal constraints depend on
how this degeneracy is sampled. Across the dynamic-slice and reparametrised
treatments, the
marginal $\BLDelta$ ranges from $\ncipBLlo$
to $\ncipBLhi$ and $\ln B$ against $\bcip=0$ \nciplnBsign{}, spanning
$\nciplnBlo$ to $\nciplnBhi$, while the 95 per cent limit on the product
$\BLDelta^2\bcip$ changes only from $\nprodcippos$ (dynamic slice) to
$\nprodprod$ (reparametrised). The constraint is
therefore quoted on the product,
\begin{equation}
\BLDelta^2\,\bcip < \nprodprod \quad (95\ {\rm per\ cent}),
\end{equation}
from the reparametrised fit. No Bayes factor for the presence of CIPs is quoted:
its value depends on the sampling treatment and on the prior adopted for
$\bcip$, which is to say that the data do not
determine whether a CIP component is required once the degeneracy with
$B_{X,\Delta}$ is marginalised.

Comparison with the literature requires a conversion of conventions. The
template here assumes $P_{\rm CIP}(k)=\bcip\,k^{-3}$, whereas CMB and
power-spectrum analyses parametrise the CIP field $\sigma$ relative to the
primordial curvature spectrum, $P_{\sigma\sigma}=A^2P_{\mathcal{RR}}$ with
$P_{\mathcal{RR}}(k)=2\pi^2A_{\rm s}k^{-3}(k/k_0)^{n_{\rm s}-1}$
\citep{Barreira2020,BOSSCIP2023}. For a scale-invariant CIP spectrum the two
agree with $\bcip=2\pi^2A_{\rm s}A^2$, so that
\begin{equation}
A = \left(2\pi^2A_{\rm s}\right)^{-1/2}\bcip^{1/2}
  \simeq 4.9\times10^{3}\,\bcip^{1/2},
\end{equation}
taking $A_{\rm s}=2.1\times10^{-9}$. The constraint on the product then reads
\begin{equation}
A < \frac{\ncipAcoef}{|\BLDelta|} \quad (95\ {\rm per\ cent}).
\end{equation}

The degeneracy is decisive here. Conditioned on the BL11 prediction
$\BLDelta\approx2.6$, $A<\ncipAcond$, formally tighter than the CMB bound
$|A|\la360$ \citep[][as quoted by \citealt{BOSSCIP2023}; for subsequent
Planck-based analyses see
\citealt{Munoz2016,Smith2017,Valiviita2017}]{Grin2014} and than the BOSS DR12
power-spectrum constraint, $\sigma_{|A|}=197$ at $1\sigma$ and hence
$|A|\la390$ at 95 per cent \citep{BOSSCIP2023}. This is not a competitive
limit. The posterior for $\BLDelta$ places $7.6$ per cent of its mass at
$|\BLDelta|<0.5$, and since $A\propto|\BLDelta|^{-1}$ the marginalised
constraint on $A$ is unbounded: no finite limit on the CIP amplitude follows
from this measurement without assuming a value for $\BLDelta$ that has not
been measured.

Conversely, the luminosity-weighted correlation function would deliver a
CIP constraint competitive with the CMB if $\BLDelta$ were determined to
even modest precision. The limitation is not sensitivity to CIPs but the
degeneracy with the relative-clustering amplitude, which is in turn limited
by survey volume (Section~\ref{sec:results:bgsf}).

\subsection{A first look at the marked three-point function}\label{sec:results:3pcf}

The two-point analysis is limited by a degeneracy rather than by statistics,
so the question is what the three-point function adds. It is answered in two
ways: a Fisher forecast of the marked bispectrum, and a measurement.

The forecast propagates the same two fields to tree level, with
$b_X(k)=b_X+B_{X,\Delta}[r(k)-r_{\rm lss}]$ in both the power spectrum and the
bispectrum, and retains the cross-covariance between the two
weightings, since they are measured from the same modes. Adding the bispectrum
improves $\sigma(\BLDelta)$ by a factor $\nfcgain$ at
$k_{\rm max}=\nfckmax\hMpci$ and moves the $\bnd$--$\BLDelta$ correlation only
from $\nfccorrP$ to $\nfccorrPB$. The three-point function does not break the
degeneracy. The forecast reproduces the $\ncorrdeg$ correlation of the real
chains from the power spectrum alone.

The marked three-point function is measured regardless, as an independent
check on the null and as the first demonstration at three points of the
differencing that makes $\dxi$ usable. In each Galactic cap,
with randoms at twice the galaxy density, we count triplets with legs in
$20<r<120\hMpc$ in seven bins ($\nzntri$ valid triangle configurations per
cap), once with unit weights and once with the mark $\ell_i$, giving
$\zeta_{nnn}$ and $\zeta_{LLL}$. Triplet counts are computed with the
graph-based code \textsc{GRAMSCI}
\citep{gramsci,gramscitwo,gramscicode}. Errors come from a delete-one jackknife
computed internally in a single pass, so that a triplet is subtracted once per
distinct region it touches, validated against explicit region deletion. The caps carry separate region sets, $\nznjk$ for the NGC and
$\nznjks$ for the SGC, sized to the same region volume, and are fitted
together with a block-diagonal covariance, which is exact here since the caps
are disjoint on the sky and share no modes.

\begin{figure*}
\includegraphics[width=\textwidth]{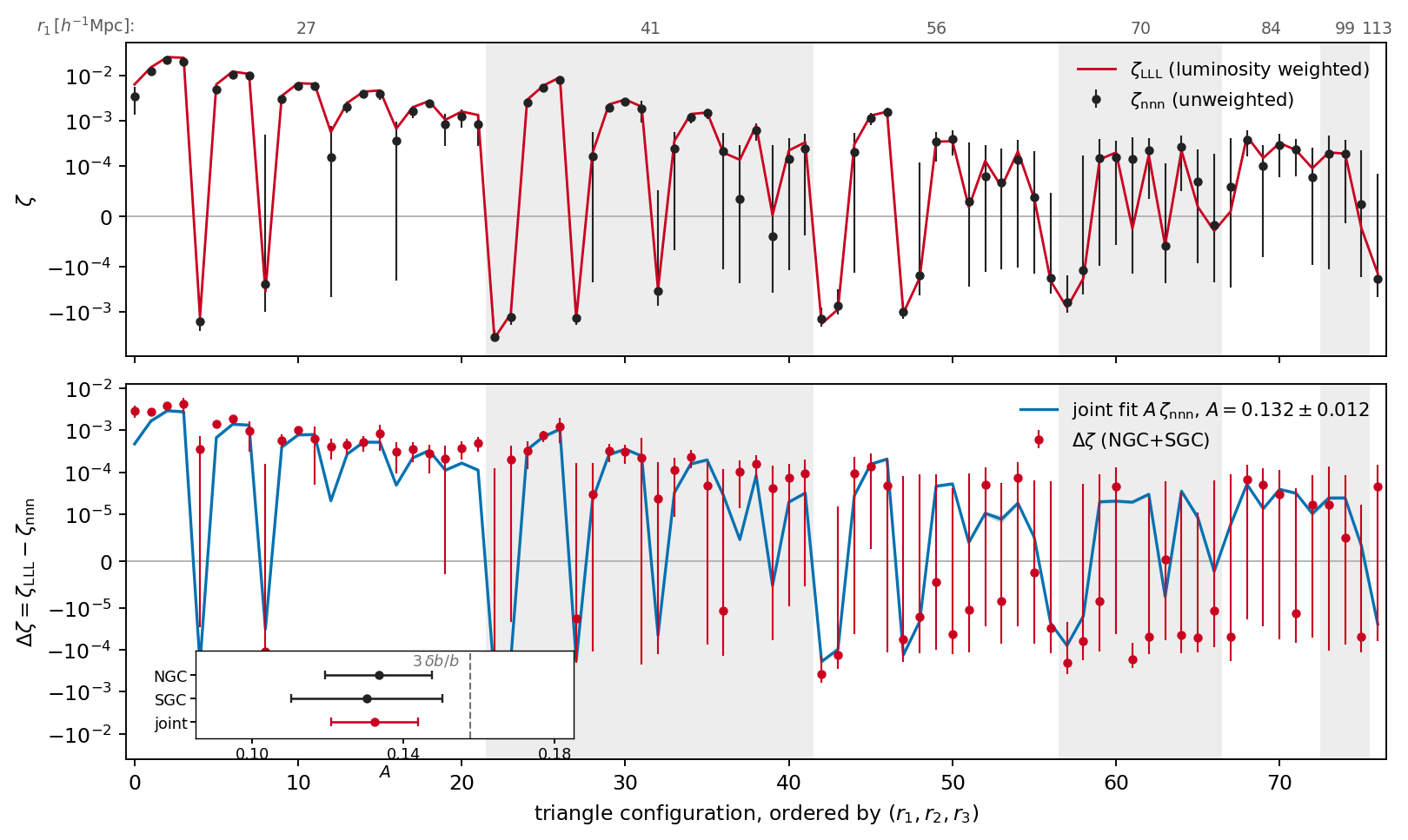}
\caption{The marked three-point function of the DR1 LRG sample, over the
$\nzntri$ valid triangle configurations with legs in $20<r<120\hMpc$, ordered
by $(r_1,r_2,r_3)$; alternating shading separates the $r_1$ bins, labelled
along the top. Both Galactic caps are shown combined, weighting each by the
inverse variance of its own $\zeta_{nnn}$; this is for display only, and a
single weight per cap is used for all three curves so that
$\zeta_{LLL}-\zeta_{nnn}$ remains exactly $\dzeta$ after combining. The fit is
performed on the two caps jointly with a block-diagonal covariance and does
not use these combined curves. \emph{Upper:} the unweighted $\zeta_{nnn}$ with
delete-one jackknife errors ($\nznjk$ regions for the NGC, $\nznjks$ for the
SGC) and the luminosity-weighted $\zeta_{LLL}$ (line). The two are
indistinguishable at this scale (the weighting changes $\zeta$ by under
$20$ per cent against a signal spanning four decades), and the measurement
becomes noise-dominated beyond $r_1\simeq56\hMpc$. \emph{Lower:} the
difference $\dzeta$, in which the shared sample variance cancels, leaving
errors a fraction $\nzvarcanc$ of those expected for independent measurements.
The band is the jointly fitted single-amplitude form $\dzeta=A\,\zeta_{nnn}$
with $A=\nzamp$ ($\chi^2=\nzampchi$ for $\nzampdof$). A relative-clustering
signal would appear as a scale-dependent departure from this constant form,
and none is present. \emph{Inset:} that amplitude fitted to each cap
separately and jointly, a comparison the combined curves necessarily hide; the
caps differ by $\nzcapsig\sigma$. The dashed line marks the linear-order
expectation $3\,\delta b/b=\nzpred$, which the fit sits $\nzoff\sigma$ below
(Section~\ref{sec:results:3pcf}).}
\label{fig:zeta3pcf}
\end{figure*}

Three results follow. First, the variance cancellation transfers to three
points: differencing the two weightings realisation by realisation gives an
error on $\zeta_{LLL}-\zeta_{nnn}$ that is a fraction $\nzvarcanc$ of the
value expected were the two independent, a gain of more than a factor four.
Without it the lower panel of Fig.~\ref{fig:zeta3pcf} would not be a
measurement; the upper panel shows $\zeta_{LLL}$ to be visually
indistinguishable from $\zeta_{nnn}$.

Second, $\dzeta \equiv \zeta_{LLL}-\zeta_{nnn}$ is detected decisively,
$\chi^2=\nzdetchi$ for the $\nzndet$ configurations of the two caps
($p=\nzdetp$), but shows no scale dependence. Fitting a single amplitude,
$\dzeta = A\,\zeta_{nnn}$, gives
\begin{equation}
A = \nzamp,
\end{equation}
with $\chi^2=\nzampchi$ for $\nzampdof$ degrees of freedom. A
relative-clustering signal would appear as a scale-\emph{dependent} departure
from the constant form, and the residuals of Fig.~\ref{fig:zeta3pcf} leave
no room for one.

Third, the caps agree: $A=\nzcapn$ for the NGC against $\nzcaps$ for the SGC,
a difference of $\nzcapsig\sigma$. Since the two caps differ in imaging
depth and photometric calibration, and the marks are built from that
photometry, this is a systematics test that the two-point analysis cannot
perform on a combined data vector.

The amplitude sits $\nzoff\sigma$ below
$3\,\delta b/b=\nzpred$, the value expected at linear order from the fitted
biases (three powers of the bias in $\zeta$ against two in $\xi$); equivalently
the implied ratio is $b_{\rm L}/b_{\rm n}=\nzratio$ against $\nztwopt$ from the
two-point fit. This offset is not treated as significant, and the amplitude
is not used as a test: at tree level the galaxy bispectrum carries
$b_1^3B_{\rm m}+b_1^2b_2(P_1P_2+{\rm cyc})$, so $\zeta_{LLL}/\zeta_{nnn}$
equals $(b_{\rm L}/b_{\rm n})^3$ only if the two weightings share a quadratic
bias, which there is no reason to expect and which we have not modelled. The
offset is not driven by the smallest triangles (restricting to legs above
$40\hMpc$ leaves it unchanged), and the three-point jackknife covariance,
unlike its two-point counterpart (Appendix~\ref{app:jk}), has not been
validated against mocks, so a modest underestimate of the errors would
account for it entirely.

The three-point measurement is therefore a consistency check rather than a
constraint. The marked bispectrum is not modelled here (that requires the
tree-level relative-clustering terms in redshift space and is deferred), so
no independent $\BLDelta$ follows from it, and the measurement uses a single
binning. It establishes that the three-point statistics of this sample are
consistent with the two-point conclusion, by a route with quite different
systematics.

\subsection{Does optimising the sample help?}\label{sec:results:bgsf}

The BGSF sample of Section~\ref{sec:data:bgsf} was constructed to maximise
the selection factor $S$, and on that measure it succeeds: its fractional
signal is the largest of any sample analysed here, with
$\dxi/\xin\simeq20$ per cent ($r$-band) and $23$ per cent (W1) at
$s=100\hMpc$, against $14$ per cent for the LRGs and $5$--$9$ per cent for
BGS\_BRIGHT-21.5. Yet it yields a \emph{weaker} constraint. The evidence
for $\dxi\neq0$ is far weaker: $\chi^2=30.3$ and $30.4$ for 22 bins
in the two bands ($p\simeq0.11$), against $\chi^2=\nchidxiz$ and
$\nchidxiw$ for \nndxibin{} bins for the LRGs ($p<10^{-13}$), and the
posterior on the parameter of interest is broader:
$\BLDelta=\nBLbgsfr$ ($r$-band) and $\nBLbgsfw$
(W1), compared with $\nBLbase$ for the baseline LRG analysis --
a 68 per cent interval wider by a factor $\nbgsfwidelo$--$\nbgsfwidehi$.

Because $\xin$ and $\xiL$ are built from the same galaxies in the same
volume and are differenced realisation by realisation, the sample variance of
the underlying density field cancels in $\dxi$. The error is not, however,
set by pair count, which would favour a dense low-redshift sample: the
quantity measured is the \emph{mark--density cross-correlation}, which
carries a sample variance of its own scaling as $V^{-1}$ that does not
cancel. BGSF spans $0.10\,(h^{-1}{\rm Gpc})^3$ against $7.9$ for the LRGs,
and the resulting $\sqrt{79}\simeq9$ penalty overwhelms the factor $3.6$
gained in $S$. The fractional signal $\dxi/\xin$ is moreover dominated by
the ordinary, scale-independent luminosity dependence of bias rather than by
the relative-clustering term, so it is a poor figure of merit.

Two conclusions follow. First, the luminous, large-volume samples of previous
analyses of this signal (S16; S19) were the right choice, notwithstanding the
suppression of $S$ that such a selection entails: within DR1 no re-selection
of the data improves on the LRGs. Second, the measurement is volume-limited
rather than sample-limited, so progress requires additional volume rather
than a different sample definition (Section~\ref{sec:conclusions}).

The sample-to-sample scatter is consistent with this. The LRG determinations
lie at $\BLDelta=\nBLmonolo$ to $\nBLmonohi$ with
$P(\BLDelta>0)=\nPmonolo$--$\nPmonohi$ in the monopole-only fits, though the fiducial multipole fits give smaller values
(the baseline is $\nBLbasemed$); the BGSF values are similar, while
BGS\_BRIGHT-21.5 returns $\nBLbgsmedr$ ($r$-band) and $\nBLbgsmedw$ (W1), with
$P(\BLDelta>0)=\nPbgsr$ and $\nPbgsw$. All are mutually consistent given the width
of the posteriors. Any apparent clustering of a subset of these measurements
around $+2.6$ is the expected behaviour of several wide, overlapping
posteriors, not corroborating evidence.

\section{Robustness}\label{sec:sys}

The results of Section~\ref{sec:results} rest on the difference between two
weightings of the same galaxies. The tests below ask whether that difference
is free of spurious signal, whether the model describes it, and how the fit
responds to a signal that is present. Table~\ref{tab:robust} summarises
them, and the details are given in the appendices.

\begin{table*}
\caption{Summary of the robustness tests. Errors $\sigma$ are those of the
DR1 measurement in the quantity concerned.}
\label{tab:robust}
\begin{tabular}{p{3.4cm}p{4.3cm}p{6.6cm}l}
\toprule
Test & Probes & Result & Details \\
\midrule
Mark shuffle & estimator under the null; shot-noise covariance &
mean $\le\nshufmeanmaxw\sigma$ per bin (W1); scatter $\nshufmpratw$ of the
jackknife error & \S\ref{sec:sys:shuffle}, App.~\ref{app:jk} \\
HOD mocks & non-linear luminosity-dependent bias, with $\bnd=\BLDelta=0$ &
$\BLDelta$ moves by $\nhodleakBL$, $\BLDelta-\bnd$ by $\nhodleakD$ &
\S\ref{sec:sys:shuffle}, App.~\ref{app:jk} \\
Imaging de-trending & imaging modulation of the marks & $\dxi$ moves by
$\le\ndetrendshiftwone\sigma$ (W1), $\ndetrendshiftz\sigma$ ($z$-band) & \S\ref{sec:sys:imaging},
App.~\ref{app:robust:imaging} \\
Band comparison & band-dependent systematics & $\dxi_z=\alpha\,\dxi_{\rm
W1}$ for $s<140\hMpc$ ($\chi^2=\nbandchiq$ for $\nbanddofq$); additive
$z$-band term beyond & App.~\ref{sec:sys:bands} \\
Scale cut and velocity model & modelling choices & $\BLDelta$ spans
$\nBLmodsys$, $\BLDelta-\bnd$ moves by $\ndiffmodsys$ & \S\ref{sec:sys:cuts},
App.~\ref{app:robust:model} \\
Damping model & $A_{\rm MC}$, DESI-like template, per-field damping &
$\BLDelta$ within $\nmodshiftBL\sigma$; $\BLDelta-\bnd$ within
$\nshiftdiffcommon\sigma$ (common damping), $\nmodshiftdiff\sigma$ (per
field) & \S\ref{sec:sys:cuts},
App.~\ref{app:robust:model} \\
Broadband polynomial & shape against amplitude & $\BLDelta=\nBLbb$;
$\BLDelta-\bnd=\ndiffbb$ & \S\ref{sec:sys:cuts},
App.~\ref{app:robust:model} \\
Kaiser consistency & angular systematics & W1 $\chi^2=\nkaiserchiw$,
$z$-band $\nkaiserchiz$, for $\nkaiserndof$ & \S\ref{sec:sys:kaiser} \\
Window and estimator & spurious $\xi_2$, $\xi_4$ & mean
$\le\nleakmeanQ\sigma$ ($\xi_2$), $\nleakmeanH\sigma$ ($\xi_4$) &
App.~\ref{app:leak} \\
Two-field injection & response to a physical signal & predicted-size signal
at $\npredsig\sigma$ & \S\ref{sec:sys:inject}, App.~\ref{app:robust:inject} \\
Cross-correlation & model structure & $\xi_{\ell\ell}$: $\chi^2=\nxllchi$
for $\nxlldof$ & App.~\ref{sec:sys:cross} \\
\bottomrule
\end{tabular}
\end{table*}

\subsection{Null tests}\label{sec:sys:shuffle}

Randomly permuting the marks among galaxies within thin redshift slices
($\Delta z=0.05$) destroys any luminosity--environment correlation while
preserving the mark distribution and the radial selection exactly.
The shuffled catalogues are measured exactly as the fitted data vector,
with the same multipoles, estimator and random catalogue, for
$\nshufmpN$ permutations of each mark. The resulting $\dxi$ must vanish.
With this many permutations the error on the ensemble mean is small enough
to resolve an offset in the $z$-band ($\chi^2=\nshufmpchiz$ for the
$\nshufmpnbin$ monopole bins, against $\nshufmpchiw$ for W1), but the mean
nowhere exceeds $\nshufmeanmaxw$ (W1) and $\nshufmeanmaxz$ ($z$-band)
times the jackknife error in any bin, and
fitted with the model linearised about the baseline posterior it gives
$\BLDelta=\nshufmeanBLw$ and $\BLDelta-\bnd=\nshufmeanDw$ for W1
($\nshufmeanBLz$ and $\nshufmeanDz$ for the $z$-band), so the estimator is
unbiased under the null. The scatter of the shuffled realisations is the
mark shot noise of the fitted vector. Its median ratio to the jackknife
error is $\nshufmpratw$ (W1) and $\nshufmpratz$ ($z$-band) in the monopole
and $\nshufmpratwq$ and $\nshufmpratzq$ in the quadrupole, and is
already $\nshufmpratwtf$ and $\nshufmpratztf$ after 25 permutations. Mark
shot noise thus accounts for $\nfshotw$ (W1) and $\nfshotz$ ($z$-band) per
cent of the jackknife variance. The remainder is variance that the shuffle
removes by construction, from the luminosity dependence of the bias and from
any residual correlation of the marks with the imaging, which
Section~\ref{sec:sys:imaging} tests directly. It is larger for the $z$-band
mark, the more sensitive of the two to the imaging. Appendix~\ref{app:jk}
compares the covariance structure.

The shuffle removes the luminosity dependence of the bias along with its
noise. Halo-occupation mocks in which the luminosity depends on halo mass,
with $\bnd=\BLDelta=0$ by construction (Appendix~\ref{app:jk}), test the case
it cannot: a realistic, non-linear luminosity-dependent bias moves $\BLDelta$
by $\nhodleakBL$ and $\BLDelta-\bnd$ by $\nhodleakD$, less than
$\nhodleakBLfrac$ and $\nhodleakDfrac$ of their DR1 errors.

\subsection{Imaging systematics and mark de-trending}\label{sec:sys:imaging}

Because the marks are constructed from observed fluxes, spatially
coherent variations in imaging quality can modulate them. We correlate
the marks against the per-object $5\sigma$ PSF depths in
$g,r,z$, the $z$-band galaxy depth, Galactic $E(B-V)$, and the number of $z$-band exposures. All
show statistically significant but small trends: the mean mark varies
by 1.6--7.5 per cent ($z$-band) and 0.6--3.1 per cent (W1) across the
central 98 per cent of each systematic's range, with deeper imaging
associating with brighter mean marks, as expected from selection
effects at the faint edge of the LRG cuts. The W1 mark is less sensitive than the $z$-band mark for every map, by
factors of $1.5$--$2.7$,
reflecting the independence of the WISE depth pattern from the optical
tiling, the negligible near-infrared extinction, and the direct role of
$z$-band flux in the LRG selection. Table~\ref{tab:sys} lists the
fitted slopes (Appendix~\ref{app:robust:imaging}).

Against WISE-specific quantities, such as the ecliptic latitude that
sets the unWISE depth, the W1 mark is again the less sensitive
(Appendix~\ref{app:robust:imaging}), and this is the basis for adopting it
as the baseline.

\begin{figure*}
\includegraphics[width=\textwidth]{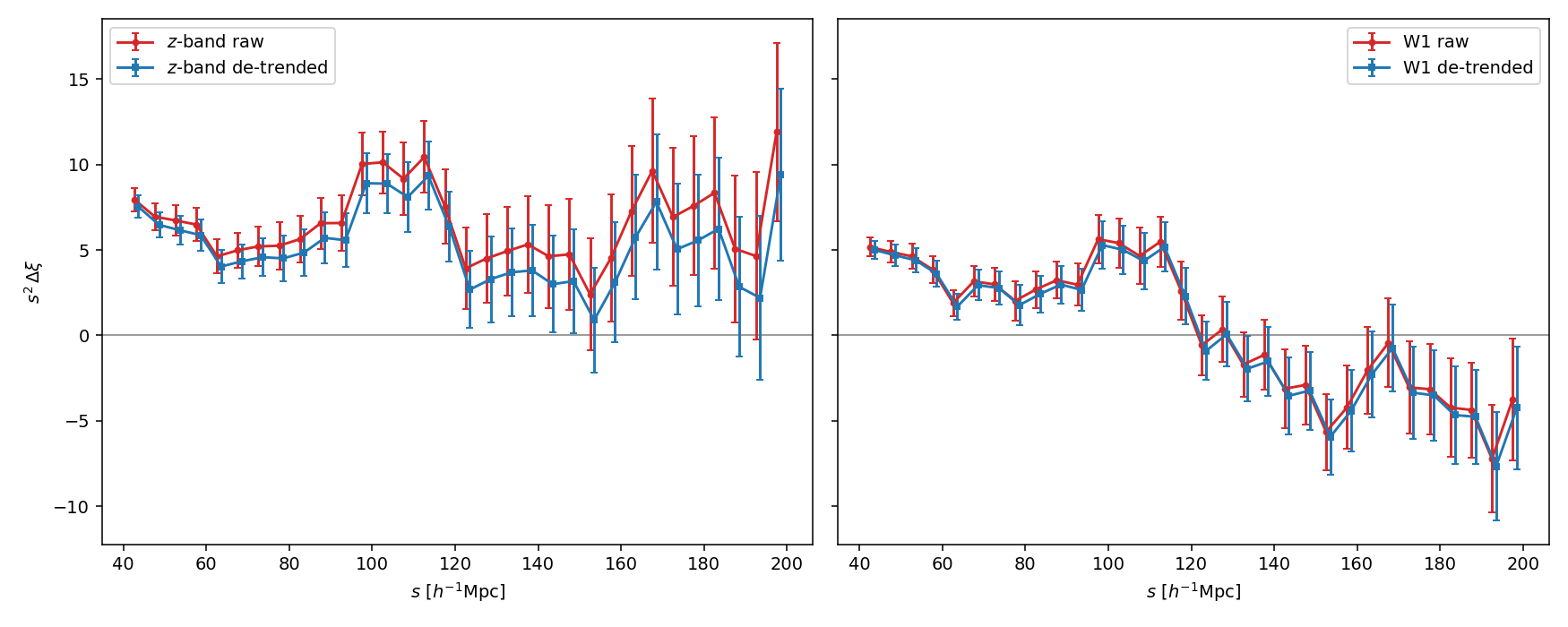}
\caption{Effect of the imaging-systematics de-trending on $\dxi$, for the
$z$-band mark (left) and the W1 mark (right), comparing raw marks (red) with
de-trended marks (blue). The correction shifts $\dxi$ by at most $\ndetrendshiftz\sigma$
($z$-band) and $\ndetrendshiftwone\sigma$ (W1) in any bin; the BAO-scale feature is stable
in both bands, while the $z$-band large-separation excess softens towards the
W1 behaviour.}
\label{fig:detrend}
\end{figure*}

These trends are removed by dividing each mark by a multilinear model in
the three PSF depths, $E(B-V)$, the number of $z$-band exposures and
$|b_{\rm ecl}|$ (Appendix~\ref{app:robust:imaging}), fitted separately per photometric region
(BASS/MzLS vs.\ DECaLS) and per cap, then restoring the
$\langle\ell\rangle(z)=1$ normalisation (Fig.~\ref{fig:detrend}). The correction has an rms of
$\ndetrendrmsz$ per cent ($z$-band) and $\ndetrendrmswone$ per cent (W1) and shifts
$\dxi$ by at most $\ndetrendshiftz\sigma$ ($z$-band) and $\ndetrendshiftwone\sigma$ (W1) in any
bin; the BAO-scale feature in $\dxi$ is stable in both bands. All
headline results use de-trended marks, with the raw-mark results
retained as a robustness check.

\subsection{Scale cuts and modelling choices}\label{sec:sys:cuts}

The choices of scale cut and of redshift-space model move the central
value. Across the five combinations of scale cut and velocity model
(the symmetric $40<s<200\hMpc$ range with and without the fingers-of-god
term, the quadrupole cut at $140\hMpc$ with and without it, and a
symmetric cut of both multipoles at $140\hMpc$), the posterior median of
$\BLDelta$ spans $\nBLmodlo$ to $\nBLmodhi$, a range of $\nBLmodsys$,
comparable to the statistical uncertainty. \rev{The largest shift from the
baseline, $\nBLsys$, is quoted as a systematic error} alongside the
statistical error.

The constrained combination behaves differently. Over the same five
variants $\BLDelta-\bnd$ moves by only $\ndiffmodsys$, against a
statistical error of $\nsigdiff$, because the model changes move the
posterior almost entirely along the poorly constrained direction
$\BLDelta+\bnd$ (Section~\ref{sec:sys:inject}), leaving the difference
nearly untouched. $\BLDelta-\bnd$ is therefore treated as the primary
measurement and $\BLDelta$ as a derived, model-sensitive quantity.

Four further fits test the damping model: $A_{\rm MC}$ fixed at zero, a
template following the DESI DR1 BAO fits, and damping fitted separately for
each field (Appendix~\ref{app:robust:model}). $\BLDelta$ moves by at most
$\nmodshiftBL$ times its statistical error. The difference moves by at most
$\nshiftdiffcommon$ times its error with a damping common to both fields, and
by up to $\nmodshiftdiff$ times with a damping fitted per field, which is not
adopted because the damping arises from large-scale displacements common to
both weightings. Raising $s_{\rm min}$ to $60\hMpc$, extending $\xi_2$ to
$200\hMpc$ and adding a broadband polynomial move $\BLDelta$ well inside its
posterior width; restricting the fit to $s<120\hMpc$ removes much of the
$\xi_{\rm add}$ lever arm and moves it to $\nBLsmax$. The broadband
polynomial widens the interval on the difference by $\nbbdiffwiden$ per
cent\rev{, which corresponds to an added width of $\ndiffbbquad$ in
quadrature. The systematic error on the difference is the larger of this
and its largest shift, $\ndiffsysshift$ with the per-field damping, and is
$\ndiffsys$. It holds for the stated prior on the polynomial coefficients
(Appendix~\ref{app:robust:model}). The fit restricted to $s<120\hMpc$
removes part of the signal rather than changing the model, and is not
included in either systematic error}.

\subsection{Kaiser consistency of the anisotropic signal}\label{sec:sys:kaiser}

\begin{figure*}
\includegraphics[width=\textwidth]{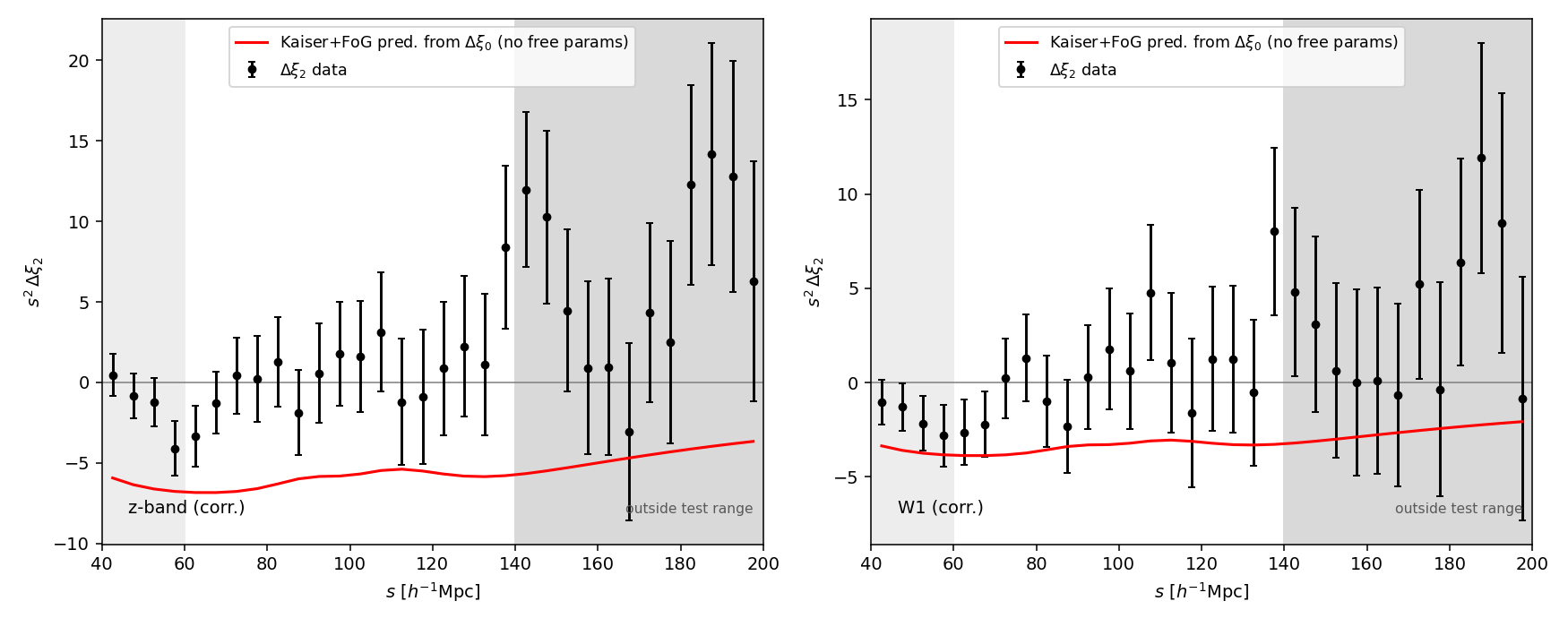}
\caption{Kaiser-consistency test of the marked-clustering anisotropy. Points
show the measured quadrupole difference $\dxi_2$; the red curve is the
prediction obtained by fitting a single amplitude to the measured monopole
$\dxi_0$ over $60<s<140\hMpc$ and propagating it through the
redshift-space model of Section~\ref{sec:theory:rsd} \emph{including the
fingers-of-god dispersion}, with $\sigv$, $k_\ast$ and $B_{{\rm n},t}$
fixed at the fiducial posterior medians, leaving no free parameters
(Section~\ref{sec:sys:kaiser}). Panels show the
de-trended $z$-band mark (left) and W1 mark (right); the band is labelled in
each panel. The $z$-band measurement is in mild tension with the prediction
($\chi^2=\nkaiserchiz$ for \nkaiserndof{} bins, $p=\nkaiserchizp$)
while W1 is consistent ($\chi^2=\nkaiserchiw$, $p=\nkaiserchiwp$).
The shaded bands mark the separations outside the $60<s<140\hMpc$
range of the test.}
\label{fig:kaiser}
\end{figure*}

A bias-type $\dxi_0$ implies a quadrupole counterpart
$\dxi_2$ locked by the Kaiser factors of
Section~\ref{sec:theory:rsd}; angular contamination instead adds
transverse power with an opposite-signed multipole pattern. Fitting a
single amplitude to the measured $\dxi_0$ over $60<s<140\hMpc$ and
predicting $\dxi_2$ with no remaining freedom (Fig.~\ref{fig:kaiser}), the $z$-band
measurement is in mild tension with the prediction ($\chi^2=\nkaiserchiz$ for
\nkaiserndof{} bins, $p=\nkaiserchizp$) while being consistent with
$\dxi_2=0$ ($\chi^2=\nkaiserchinullz/\nkaiserndof$). The tension is
mild: over the same separations the $z$-band $\dxi$ is consistent with a
rescaled copy of the W1 one (Appendix~\ref{sec:sys:bands}), and the clear
departure from a bias modulation is the additive $z$-band term at larger
separations, consistent with residual angular systematics. The W1 measurement is consistent with
the prediction ($\chi^2=\nkaiserchiw/\nkaiserndof$,
$p=\nkaiserchiwp$), though current errors cannot yet distinguish it from a
null quadrupole ($\chi^2=\nkaiserchinullw/\nkaiserndof$). By the same
token, consistency with the prediction does not exclude an angular
contaminant in W1 below the current precision; the de-trending of
Section~\ref{sec:sys:imaging} bounds such terms rather than eliminating
them.

The prediction uses the fingers-of-god velocity model of
Section~\ref{sec:theory:rsd} with $\sigv$, $k_\ast$ and $B_{{\rm n},t}$
taken from the fiducial chain (Appendix~\ref{app:robust:kaiser}).

\subsection{Recovery of an injected signal}\label{sec:sys:inject}

A known $\BLDelta$ is imprinted on the data themselves by multiplying
each mark by $1+A\,\delta_r(\mathbf{x}_i)$, where $\delta_r$ is the matter
field filtered by $r(k)-r_{\rm lss}$, which adds $A$ to $\BLDelta$ by
construction (Appendix~\ref{app:robust:inject}). Injected into $\xiL$ alone,
the signal is recovered at $\nrecdifflo$--$\nrecdiffhi$ per cent in
$\BLDelta-\bnd$ across $A=\ninjamps$, but at only $\nrecmarglo$--$\nrecmarghi$
per cent in the marginalised $\BLDelta$, which is correlated with $\bnd$ at
$\ncorrdeg$.

An injection into $\xiL$ alone lies largely along the difference, whereas a
physical signal raises both amplitudes in the ratio
$\BLDelta/\bnd=\nselratio$ of Appendix~\ref{app:marks:response}, almost
entirely along their common mode. The injection is therefore repeated with
the weights of the number-weighted field also multiplied by
$1+(A/\nselratio)\,\delta_r(\mathbf{x}_i)$, with the same $\delta_r$, so
that at $A=3$ the difference is expected to rise by only $\ninjbothexpdiff$.
The common mode $(\BLDelta+\bnd)/2$ then recovers $\nrecbothnarrow$ per cent
of the injection at $A=3$ under the fiducial prior and $\nrecbothwide$ per
cent under $\mathcal{U}[-30,30]$, and $\nrecbothwideten$ per cent at $A=10$
under the wider prior.\footnote{Under the fiducial prior the $A=10$ truth
lies outside the prior range, and the recovery of $\nrecbothnarrowten$ per
cent is truncated.} With the selection ratio imposed in the fit
(Section~\ref{sec:results:bld}) it rises to $\nrecbothratiolo$ and
$\nrecbothratiohi$ per cent at $A=3$ and $10$. In none of these fits does
the difference move by more than $\nbothdiffmax$ ($\nbothdiffsig\sigma$)
from its expected shift, so a physical signal does not produce a spurious
difference. The loss of recovery is therefore a degeneracy and prior
effect. The fiducial prior implies a width of $\npriorSfid$ for the common
mode, narrower than the $\nsigSwide$ to which the data alone constrain it
(Section~\ref{sec:results:bld}), and the free ratio lets the posterior move
along the degeneracy; widening the prior and imposing the ratio each raise
the recovery. With the ratio imposed it approaches the
$\nrecdifflo$--$\nrecdiffhi$ per cent of the constrained combination under
injection into $\xiL$ alone, and the remaining shortfall has the same
origins (Appendix~\ref{app:robust:inject}), including the $k_\ast$--amplitude trade, the fitted $k_\ast$ again
falling as the injected amplitude rises.

A marginalised $\BLDelta$ consistent with zero is therefore weaker evidence
against a signal than its error bar suggests. A signal of the predicted
size, $\BLDelta\simeq2.6$, would shift the one-parameter fit by
$\npredshift$, or $\npredsig\sigma$, so DR1 is not sensitive to the
predicted amplitude.
$\BLDelta-\bnd$ is quoted alongside $\BLDelta$ as the better-behaved
quantity; it is also markedly more stable against the scale cuts and
velocity models of Section~\ref{sec:sys:cuts}, but a physical signal
barely moves it.

\section{Discussion and conclusions}\label{sec:conclusions}

This paper measures the relative clustering of mass and light in DESI DR1,
extending the programme of S16 and S19 with a $2.6$ times larger primary
sample, deeper photometry, redshift-normalised marks in two bands and in
stellar mass, three independently selected galaxy samples, and a joint
monopole--quadrupole analysis. The conclusions are as follows.

\emph{There is no evidence for the signal, and DR1 is not yet sensitive to
it.} $\dxi\neq0$ is detected at $\chi^2=\nchidxiw$ for \nndxibin{} degrees of
freedom, but that signal is the ordinary luminosity dependence of bias. The
scale-dependent amplitude is
$\BLDelta=\nBLbase\rev{\,({\rm stat})\pm\nBLsys\,({\rm sys})}$, with
$\ln B=\nlnBdetect$ between $\BLDelta$ free and $\BLDelta=0$, and the
combination the data constrain best,
$\BLDelta-\bnd=\nBLdiff\rev{\,({\rm stat})\pm\ndiffsys\,({\rm sys})}$, is
consistent with zero\rev{; the systematic errors are the largest effects of
the modelling choices (Section~\ref{sec:sys:cuts})}. With the
selection-predicted ratio imposed, $\BLDelta=\nBLratio$; a signal of the
BL11 size would move that fit by only $\npredsig\sigma$. For CIPs,
$\BLDelta^2\bcip<\nprodprod$ at 95 per cent confidence, and no finite limit
on the CIP amplitude follows without a measured $\BLDelta$.

\emph{The method is intrinsically weak for luminous samples.} The
relative-clustering term in $\dxi$ is suppressed by
$S=1+D_{\rm min}-C_{\rm min}$ (Appendix~\ref{app:marks}), which falls from
$\sim0.4$ at a threshold of $0.5L_\ast$ to $0.12$ for DESI LRGs: a bright selection threshold
makes the number- and luminosity-weighted fields respond almost identically,
so the differencing that defines the observable also cancels much of the
signal. This accounts in part for the absence of a confirmed detection in
three successive searches.

\emph{Re-engineering the sample does not help.} A faint volume-limited sample
with $S$ larger by a factor $3.6$ performs worse
(Section~\ref{sec:results:bgsf}). The cosmic variance of the density field
cancels in $\dxi$, but the mark--density cross-correlation retains a sample
variance scaling as $V^{-1}$, and the volume penalty dominates. The
measurement is volume-limited, and the luminous wide samples used previously
were the right choice.

\emph{Progress requires volume.} At fixed methodology, counting only what
more volume buys, the full five-year DESI sample tightens the constraint by a
factor $\nyfgainlo$--$\nyfgainhi$. The range reflects which channel carries
the weight: the differenced statistic, dominated by mark shot noise and so
improving with density as well as volume, or the per-field channel, which is
sample-variance limited and improves only as $\sqrt{V}$. A physical
signal lies along the common mode, which rests on the per-field channel, so
$\sigma(\BLDelta)$ in the one-parameter fit falls only from $\nsigratio$ to
$\nyfsigcm$. With the $\nrecbothratiolo$ per cent recovery of
Section~\ref{sec:sys:inject} folded in, a signal of the BL11 size moves
from $\nyfsignow\sigma$ to $\nyfsigcmnew\sigma$: closer, but
not a measurement. A $3\sigma$ determination with this methodology needs
some $\nyfvolthree$ times the DR1 volume, against the $\nyfvolfac$ that DESI
Y5 supplies, or some $\nyfyfivefac$ times the full survey. Photometric surveys would supply volume at a heavy price for this
observable in particular: the mark is the flux from which the photometric
redshift is derived, coupling mark and redshift errors, and the loss of
line-of-sight information removes the quadrupole test below.

\emph{The marginalised $\BLDelta$ is a poor estimator.} It is degenerate with
$\bnd$ at $\ncorrdeg$, and their common mode, along which the selection
places a physical signal, gains no information over the fiducial prior: a
signal injected into both fields in the predicted ratio is recovered in the
common mode at $\nrecbothnarrow$--$\nrecbothratiolo$ per cent, depending on
the prior and on whether the ratio is imposed
(Section~\ref{sec:sys:inject}). It also moves by $\nBLmodsys$ across the
scale-cut and velocity-model variants, against $\ndiffmodsys$ for
$\BLDelta-\bnd$. The difference is therefore quoted as the best-measured
combination, and the one-parameter fit as the comparison with theory.

\emph{Higher-order statistics of the same two fields do not break the
degeneracy.} A Fisher forecast of the marked bispectrum
(Section~\ref{sec:results:3pcf}) improves $\sigma(\BLDelta)$ by a factor
$\nfcgain$ at $k_{\rm max}=\nfckmax\hMpci$ and leaves the correlation at
$\nfccorrPB$, against $\nfccorrP$ for the power spectrum alone. Both fields
are built from the same modes in the same volume, so the common mode is
limited by cosmic variance on the absolute amplitude, which no higher-order
statistic of those two fields can circumvent. Breaking the degeneracy
requires either far more volume or a tracer pair with genuinely different
$b_{\rm L}/b_{\rm n}$.

\emph{Methodological lessons.} A fingers-of-god dispersion is mildly
preferred over linear Kaiser coefficients, by $\ln B=\nlnBfog$, and moves
$\BLDelta$ by about $\nfogshiftsig$ of its statistical error.
The CIP amplitude should be quoted only through $B_{X,\Delta}^2\bcip$: the
posterior in the $(B_{X,\Delta},\bcip)$ plane is funnel-shaped and curved,
its marginals and the Bayes factor for a CIP component remain prior- and
sampler-dependent even when it is sampled correctly
(Section~\ref{sec:results:cip}), and the prior on $\bcip$ should exclude
negative power (Section~\ref{sec:measure:fit}). Finally, because CIPs source no peculiar velocities and
contribute only to the monopole, whereas a bias-type modulation carries a
quadrupole-to-monopole ratio fixed by $f$ and the linear bias, comparing
$\dxi_2$ with the prediction scaled from $\dxi_0$ is a parameter-free test
that separates the two mechanisms and diagnoses angular systematics. Applied
here it finds the W1 measurement consistent and the $z$-band in mild
tension. It requires spectroscopic redshifts, gains power with volume, and
should be the more informative channel in DR2.

\section*{Acknowledgements}
CGS acknowledges support from the Basic Science Research Program
(2018\-R1A6A1A06024977) through Korea's NRF funded by the Ministry of
Education.
JY acknowledges support from the Korea Astronomy and Space Science Institute under the R\&D program (Project No. 2026-1-831-03) supervised by the Korea AeroSpace Administration. SP acknowledges support from the Mid-career Researcher Program (RS-2023-00208957) through Korea's National Research Foundation (NRF). 
This work was also supported by the UBAI computing resources at the University of Seoul.

This research used data obtained with the Dark Energy Spectroscopic
Instrument (DESI). DESI construction and operations is managed by the
Lawrence Berkeley National Laboratory. This material is based upon work
supported by the U.S. Department of Energy (DOE), Office of Science, Office
of High-Energy Physics, under Contract No.\ DE--AC02--05CH11231, and by the
National Energy Research Scientific Computing Center, a DOE Office of Science
User Facility under the same contract. Additional support for DESI was
provided by the U.S. National Science Foundation (NSF), Division of
Astronomical Sciences under Contract No.\ AST-0950945 to the NSF's National
Optical-Infrared Astronomy Research Laboratory; the Science and Technology
Facilities Council of the United Kingdom; the Gordon and Betty Moore
Foundation; the Heising-Simons Foundation; the French Alternative Energies
and Atomic Energy Commission (CEA); the National Council of Humanities,
Science and Technology of Mexico (CONAHCYT); the Ministry of Science and
Innovation of Spain (MICINN), and by the DESI Member Institutions. Any
opinions, findings, and conclusions or recommendations expressed in this
material are those of the author(s) and do not necessarily reflect the views
of the U.S. National Science Foundation, the U.S. Department of Energy, or
any of the listed funding agencies. The authors are honored to be permitted
to conduct scientific research on I'oligam Du'ag (Kitt Peak), a mountain with
particular significance to the Tohono O'odham Nation.

This research uses services and data provided by the Astro Data Lab, which is
part of the Community Science and Data Center (CSDC) Program of NSF NOIRLab.
Software: \textsc{gramsci}
\citep{gramscicode}, \textsc{CAMB}, \textsc{dynesty},
\textsc{astropy}, \textsc{numpy}.

This manuscript was written with the aid of AI, specifically Claude Opus 4.8 and Fable. 
Generated text was approved by all co-authors, who take full responsibility for the contents of this work.

\section*{Data Availability}
DESI DR1 LSS catalogues and Legacy Surveys DR9 photometry are publicly
available at \url{https://data.desi.lbl.gov} and via the NOIRLab Astro Data
Lab.

A reproducibility package is available at
\url{https://github.com/csabiu/cip}; an archived release with a Zenodo DOI
will be provided on acceptance. It contains the measured correlation
functions with their jackknife realisations, the model templates, the
posterior chains of the fits reported here and the inputs of the robustness
tests, with scripts that rerun the LRG multipole fits (the baseline and its
reparametrised, CIP and injection variants), the covariance calibration and
the marked three-point fit from the measured correlation functions, and
regenerate the figures other than Figs~\ref{fig:w1sys} and~\ref{fig:marksys},
which need the per-galaxy photometry. The other fits and robustness tests are
provided as chains and results. Catalogue construction and pair counting
require the DESI catalogues and are not part of the package. The README also
describes the construction of the injection tests of
Appendix~\ref{app:robust:inject}.


\appendix

\section{Mark construction and the selection response}\label{app:marks}

\subsection{Normalisation and clipping}\label{app:marks:norm}

The mark of equation~(\ref{eq:mark}) divides each galaxy's dereddened
flux by the mean flux of the sample in a sliding redshift window of
half-width $\Delta z=0.02$, chosen to be narrow enough that the
luminosity distance and mean luminosity vary negligibly across it, yet
wide enough that the mean is well determined (the narrowest windows
contain $\sim10^{4}$ LRGs). Because the normalisation is applied at
fixed redshift, the mean k-correction, the distance modulus and the mean
luminosity evolution of the population all cancel identically, and
$\langle\ell\rangle(z)=1$ holds by construction at every redshift. The
residual is the SED-dependent scatter of the k-correction about that mean,
bounded in Section~\ref{sec:data:marks} at $\nsigcolmag$~mag from the
difference between the two bands and consistent with zero for W1. The
latter property is what allows the same random catalogue to be used for
both the weighted and unweighted fields.

Marks are clipped to $\ell\in[0.1,10]$ to prevent a small number of
catastrophic photometric outliers from dominating the pair weights. The
clipped fraction is $1.2\times10^{-4}$ ($z$-band) and
$3\times10^{-5}$ (W1) for the LRGs, and $\sim2\times10^{-3}$ for the
BGS W1 mark, where WISE is shallower relative to the bluer, lower-mass
galaxies of that sample.

The results are insensitive to this choice. Repeating the full
measurement for the baseline mark with the clip relaxed to $[0.05,20]$ and
tightened to $[0.2,5]$, holding every other step of the construction fixed
and reusing the same random pair counts so that the comparison is free of
random shot noise, gives the following. Relaxing the clip removes it
entirely -- no galaxy in the sample lies outside $[0.05,20]$ -- and $\dxi$
changes by $0.001\sigma$ at most, so the baseline bounds are already
inactive for the W1 mark. Tightening to
$[0.2,5]$ clips $3.5\times10^{-4}$ of the sample and shifts $\dxi$ by
at most $0.31\sigma$ in any bin, and by $0.24\sigma$ across the BAO
range $90<s<115\hMpc$. Outlier clipping is therefore not a limiting
systematic.

\subsection{The selection response}\label{app:marks:response}

Following BL11, the amplitudes appearing in
equations~(\ref{eq:xin})--(\ref{eq:xiL}) are
\begin{align}
B_{{\rm n},t} &= b_{\rm n} + C_{\rm min}b_{{\rm L},t}, &
\bnd &= C_{\rm min}b_{{\rm L},\Delta}, \\
B_{{\rm L},t} &= b_{\rm n} + (1+D_{\rm min})b_{{\rm L},t}, &
\BLDelta &= (1+D_{\rm min})b_{{\rm L},\Delta},
\end{align}
so that the ratio of the two scale-dependent amplitudes,
\begin{equation}
\frac{\BLDelta}{\bnd} = \frac{1+D_{\rm min}}{C_{\rm min}},
\label{eq:ratio}
\end{equation}
is fixed by the selection alone. Here
\begin{equation}
C_{\rm min} = \frac{L_{\rm min}\phi(L_{\rm min})}{F(L_{\rm min})},
\qquad
D_{\rm min} = \frac{L_{\rm min}}{\langle L\rangle}\,C_{\rm min},
\end{equation}
with $F(L)=\int_L^\infty\phi(L'){\rm d}L'$ the cumulative luminosity
function above the threshold and $\langle L\rangle$ the mean luminosity
of the selected sample. Physically, $C_{\rm min}$ is the logarithmic
derivative of the number counts at the threshold: it measures how many
galaxies cross the selection boundary when every luminosity is
rescaled, and $D_{\rm min}$ is the corresponding response of the
luminosity density.

Evaluating these for a Schechter function
$\phi(L)\propto(L/L_\ast)^\alpha e^{-L/L_\ast}$ gives the values in
Table~\ref{tab:response}. Equation~(\ref{eq:ratio}) approaches unity from
above for any threshold
well up the exponential tail, and does so rapidly: the ratio is $1.12$
at $L_{\rm min}=1.5L_\ast$, $1.06$ at $2.7L_\ast$ and $1.03$ at
$4.2L_\ast$, and varies by less than $0.02$ over the plausible range
$-1.4<\alpha<-0.8$. Both the BGS and the LRG samples lie in this regime:
the BGS threshold $M_r<-21.5$ corresponds to
$L_{\rm min}\simeq2.7L_\ast$ for $M_{\ast r}-5\log h=-20.44$
\citep{Blanton2003}, while DESI LRGs are selected by a
colour--magnitude box that isolates galaxies several times more
luminous than $L_\ast$ \citep{Zhou2023_LRG}. The selection model
therefore \emph{predicts} $\BLDelta\simeq\bnd$ for both samples, as it
did for CMASS in S19. Both amplitudes are free in the baseline fit;
Section~\ref{sec:results:bld} reports the fit with this ratio imposed. It fixes the benchmark against which the
measured difference is read: with the common underlying response anchored
to BL11 (Table~\ref{tab:response}), the predicted $\BLDelta-\bnd$ is
$\npredlrgdiff$ for the LRGs, a factor $\npredsuppfac$ below the measured
error of $\nsigdiff$. The selection thus renders both statistics
insensitive to the predicted amplitude.

The effective threshold of the DESI LRG sample is not sharply defined,
since its selection is a colour--magnitude box rather than a luminosity
cut. Varying $L_{\rm min}/L_\ast$ by a factor of two either side of the
nominal $6$ moves the ratio of equation~(\ref{eq:ratio}) only between
$1.047$ and $1.005$, and varying the faint-end slope over $-1.3<\alpha<-0.8$
changes it by $0.003$. The expectation is thus insensitive to both, and so are
the parameter constraints themselves, which are fits to $\BLDelta$ and do
not use $C_{\rm min}$ or $D_{\rm min}$ at all; nor does the translation to
$A$ in Section~\ref{sec:results:cip}, which depends only on $\BLDelta$.
The suppression factor $S$ is far less robust, being a difference of two
large and nearly equal quantities, and ranges from $0.18$ to $0.07$ over
the same interval; but $S$ enters only the qualitative discussion of why
this method is weak for luminous samples (Section~\ref{sec:conclusions}),
not any quoted number, and its order of magnitude is what matters there.

\begin{table*}
\caption{Selection response coefficients for a Schechter luminosity
function with $\alpha=-1.05$ and $M_{\ast r}-5\log h=-20.44$. The three samples of this paper are BGSF,
BGS $M_r<-21.5$ and the DESI LRGs; the remaining rows are reference points.
The ratio $\BLDelta/\bnd$ of equation~(\ref{eq:ratio}) tends to unity for
thresholds well above $L_\ast$. The final column is the suppression factor
$S=1+D_{\rm min}-C_{\rm min}$, which converts a measured
$\BLDelta-\bnd$ into the underlying response $b_{{\rm L},\Delta}$ common to
all samples. $S$ is a difference of two large and nearly equal
numbers and is correspondingly fragile: it varies by 28 per cent for BGSF
over $-1.3<\alpha<-0.8$ (10 per cent for the LRGs), and for the LRGs it
spans $0.182$--$0.067$ as $L_{\rm min}/L_\ast$ runs from 3 to 12. It is
tabulated for orientation and is not used in any quoted constraint.
The final two columns convert the coefficients into predicted amplitudes,
$\BLDelta^{\rm pred}=(1+D_{\rm min})\,b_{{\rm L},\Delta}$ and
$(\BLDelta-\bnd)^{\rm pred}=S\,b_{{\rm L},\Delta}$, using the common
underlying response $b_{{\rm L},\Delta}=\nblunder$, anchored so that the
LRG row reproduces the BL11 prediction of $2.6$ for an LRG-like
selection; the benchmark for each sample is its own row, not $2.6$.
The BGSF threshold is stated here in the $M-5\log h$ convention; its
catalogue cut is $M_r<-20.5$ with $h=0.6736$.}
\label{tab:response}
\begin{tabular}{lrrrrrrr}
\toprule
Sample & $L_{\rm min}/L_\ast$ & $C_{\rm min}$ & $D_{\rm min}$ & $\BLDelta/\bnd$ & $S$ &
$\BLDelta^{\rm pred}$ & $(\BLDelta-\bnd)^{\rm pred}$ \\
\midrule
(generic, $L_\ast$) & 1.50 & 2.27 & 1.53 & 1.116 & 0.264 & 0.94 & 0.10 \\
BGSF, $M_r-5\log h<-19.64$ & 0.48 & 1.09 & 0.50 & 1.375 & 0.410 & 0.55 & 0.15 \\
BGS $M_r<-21.5$ & 2.65 & 3.50 & 2.69 & 1.056 & 0.195 & 1.36 & 0.07 \\
BOSS CMASS & 4.20 & 5.09 & 4.24 & 1.029 & 0.147 & 1.93 & 0.05 \\
DESI LRG (approx.) & 6.00 & 6.93 & 6.04 & 1.017 & 0.115 & 2.60 & 0.04 \\
(deep tail) & 20.00 & 21.00 & 20.05 & 1.002 & 0.044 & 7.77 & 0.02 \\
\bottomrule
\end{tabular}
\end{table*}

\subsection{Why the response cannot be read off the marks}
\label{app:marks:empirical}

$C_{\rm min}$ cannot be measured directly from the data as the logarithmic
slope of the cumulative mark distribution at the selection boundary,
because the per-redshift normalisation that makes the estimator clean also
removes the information required. A flux
limit is a sharp cut in \emph{apparent} flux, so the corresponding
threshold in mark units, $\ell_{\rm min}=F_{\rm min}/\langle F\rangle(z)$,
drifts with redshift; pooling over the sample smears the boundary into a
smooth tail from which no threshold can be recovered. The measurement
attempted regardless returns apparent ratios between 1.8 and 19,
inconsistent between bands, so the recovered ``threshold'' is an artefact
of the smearing rather than a selection edge. A redshift-resolved
treatment would be required, and for the DESI LRGs even that would be
ill-posed, since their selection is a colour--magnitude box rather than a
pure luminosity threshold. The analytic estimate above is therefore used;
its insensitivity to both $L_{\rm min}$ and $\alpha$ makes this a minor
limitation.

\subsection{The stellar-mass mark}\label{app:marks:mstar}

The stellar-mass mark, although the most physically interpretable of the
three, is not the baseline. Its $\dxi$ is the largest measured in fractional terms, $23$
per cent at $s=100\hMpc$ against $14$ per cent for W1, yet it yields the
weakest detection, $\chi^2=69$ for 32 degrees of freedom against $140$ for
W1, because of measurement noise. The $0.34$\,dex disagreement between two
independent spectral-fitting codes implies of order $0.24$\,dex of error per
object, a factor $1.7$ in linear mass and thus a large fraction of the
observed $\sigma_\ell$. Such noise is uncorrelated with the density field, so
it inflates the shot-noise term in the error budget on $\dxi$ while
contributing nothing to the signal. For a marked statistic the optimal mark
is therefore not the most meaningful physical quantity but the one
maximising the ratio of environmentally correlated variance to measurement
variance, which favours directly measured photometry over derived
quantities.\footnote{A deliberately smoothed mass proxy, a deterministic
function of $L_{\rm W1}$ and colour calibrated on the CIGALE masses,
correlates with the \textsc{FastSpecFit} mark at only $r=0.58$ and is
manifestly the poorer estimate of $M_\ast$, yet its lower scatter
($\sigma_\ell=0.33$) yields a substantially stronger detection
($\chi^2=192$).} The \textsc{FastSpecFit} mark is quoted throughout; its
lower significance reflects mass-estimation noise rather than a weaker
underlying signal.

\section{Covariance validation}\label{app:jk}

The mark-shuffle ensemble of Section~\ref{sec:sys:shuffle} isolates the
shot-noise contribution to the $\dxi$ covariance: permuting marks within
redshift slices preserves the mark distribution and the galaxy positions
while destroying all mark--environment correlations. Against the
jackknife covariance of the fit, the shuffle scatter of the $\dxi$ monopole
is $\nshufmpratw$ times the jackknife error for W1 (median over bins; range
$\nshufmpratwlo$--$\nshufmpratwhi$) and $\nshufmpratz$ for the $z$-band
(Section~\ref{sec:sys:shuffle}). It lies below the jackknife error in every
bin, as a shot-noise floor should. The shuffles must use the full random
catalogue of the measurement: with a 1:1 subsample the randoms' own shot
noise raises the shuffle scatter by a factor of $\nshufsubfull$. The
shuffle covariance is also less correlated between bins, with W1
correlation coefficients of $\nshufcorr$ at offsets of $5$, $10$, $15$ and
$25\hMpc$ against $\nshufcorrjk$ for the jackknife, as expected of shot
noise against an estimate that also carries sample variance.

The jackknife is stable against the region count. Repeating the measurement
with $N_{\rm JK}=128$, $256$ and $400$ regions changes the median error by
$\nnjkxlo$, $0$ and $\nnjkxhi$ per cent for $\sigma(\xin)$ and $\nnjkdlo$,
$0$ and $\nnjkdhi$ per cent for $\sigma(\dxi)$ (relative to
$N_{\rm JK}=256$), a convergence at the few-per-cent level, well below the
statistical precision of the parameter constraints.

The cosmic-variance contribution, which the shuffle test cannot probe, is
checked by comparing the jackknife covariance of $\xin$ with an analytic
Gaussian covariance,
\begin{equation}
\label{eq:gcov}
C^{\rm G}_{ij} = \frac{2}{V}\int\frac{k^2{\rm d}k}{2\pi^2}\,
\bar\jmath_0(ks_i)\,\bar\jmath_0(ks_j)
\left[\left(P_0+\bar n^{-1}\right)^2+\frac{P_2^2}{5}+\frac{P_4^2}{9}\right],
\end{equation}
with $\bar\jmath_0$ the shell-averaged spherical Bessel function, $P_\ell$ the
Kaiser multipoles of the best-fitting model, and
$V=7.9\,(h^{-1}{\rm Gpc})^3$ the survey volume over $5740\,{\rm deg}^2$. The
$P_2$ and $P_4$ terms arise from integrating $[P(k,\mu)+\bar n^{-1}]^2$ over
$\mu$ against $L_0$; retaining only $P_0$ would understate the floor by a few
per cent wherever $P$ dominates the shot noise, which is where the comparison
is made.

The density entering equation~(\ref{eq:gcov}) is the effective density of
the FKP-weighted field. Its shot noise is $V\sum_iw_i^2/(\sum_iw_i)^2$, so
$\bar n_{\rm eff}=(\sum_iw_i)^2/(V\sum_iw_i^2)=\nnbareff\,h^3{\rm Mpc}^{-3}$,
not the mean number density $N/V=2.7\times10^{-4}$; the two differ by a factor
$1.5$ because FKP weighting down-weights precisely where the density is
highest. Using $N/V$ would understate the shot noise, and hence the Gaussian
floor, by an amount that grows with the shot-noise share of the variance.

With $\bar n_{\rm eff}$, the jackknife uncertainties on $\xin$ exceed the
Gaussian floor by $\ngratin$ per cent for $s<100\hMpc$ and $\ngratout$ per
cent for $s>150\hMpc$, above it at both ends, the opposite sign to the
underestimate expected of an internal estimator that misses super-survey
modes. The bin-to-bin correlation coefficients run $\ncorrjk$ at separation
offsets of $5,10,15,25\hMpc$, against Gaussian values of $\ncorrg$. The
jackknife is the less correlated of the two, by $\simeq0.08$, the expected
behaviour of an internal estimator: with a finite number of regions, noise
decorrelates neighbouring bins. It overstates the diagonal and understates
the off-diagonal, and the two act in opposite directions on a fitted
amplitude, so neither is corrected for.

The same calculation for $\dxi$ requires the cross spectrum
$P_{{\rm n}\times{\rm L}}$ and therefore probes the mark--density cross term
directly:
\begin{equation}
{\rm Cov}[\dxi_i,\dxi_j] = \frac{2}{V}\int\frac{k^2{\rm d}k}{2\pi^2}\,
\bar\jmath_0\bar\jmath_0\left[P_{\rm LL}^2-2P_{{\rm n}\times{\rm L}}^2+P_{\rm nn}^2\right],
\end{equation}
whose sample-variance piece carries the factor $(b_{\rm L}^2-b_{\rm n}^2)^2$,
the two-point statement of the variance cancellation, while its shot-noise
piece, $[(1+\sigma_\ell^2)^2-1]/\bar n_{\rm eff}^2$, does not cancel and
dominates. The jackknife exceeds this floor by $\ngdpc$ per cent, comparable
to the $\xin$ result. This is a Gaussian statement: it validates the
disconnected part of the cross-term covariance, not the connected four-point
contribution, and it is sensitive to $\bar n_{\rm eff}$ through a
shot-noise-dominated variance, so the agreement is established at the
$\sim$10 per cent level and no tighter.

An external check completes these internal ones. The full
$\nnbinmp$-element multipole data vector is measured in all $\ncalnmock$
realisations of the \desi\ DR1 \textsc{EZmock} suite, processed identically
to the data (same estimator, binning, redshift range,
$w\times w_{\rm FKP}$ weighting and fiducial cosmology). Each mock galaxy
carries a painted mark $\ell=(1+\alpha\,\delta_R)\,m$, with $m$ drawn from
the observed W1 mark distribution, $\delta_R$ the mock density smoothed on
$20\hMpc$ and $\alpha$ chosen to reproduce the measured ratio $\dxi/\xin$,
so that both fields and their difference have mock counterparts. The mocks
are cut from a box larger than the survey and so carry the super-survey
modes and the connected four-point function that an internal estimator may
miss. For $\ncalnjkmock$ of them the $400$-region jackknife is repeated on
the mock itself, so the estimator can be compared directly with the
covariance it is meant to estimate.

On the mocks the jackknife is close to unbiased. Averaged over the
per-mock jackknifes its variance is $\ncaljkvarn$ of the mock-to-mock
variance for $\xin$, with similar values for the other multipoles, and
$\ncaljkvardxi$ for $\dxi$; its bin-to-bin correlations are slightly weaker
than the mocks', as found against the Gaussian covariance above.

The data's own jackknife is larger than the mock covariance, by a factor
$\ncaldatavarn$ in the variance of $\xin$ and $\ncaldatavardxizero$
($\ncaldatavardxitwo$) in that of the $\dxi$ monopole (quadrupole), roughly
constant in separation. Since the estimator is unbiased on the mocks, the
excess lies in the data, and its independence of scale identifies it as
shot noise. The painted mocks under-represent it for two reasons. The data
weights are more dispersed, with $N_{\rm eff}/N=(\sum w)^2/(N\sum w^2)=
\ncalneffdata$ against $\ncalneffmock$ for the mocks, and pair shot noise
scales as $N_{\rm eff}^{-2}$. The data marks are also mildly correlated with
the weights, which raises the weighted mark variance by $\ncalmarkwvar$ per
cent, whereas the painting draws marks independently of weight. Together
these predict a factor $\ncalshotpred$, against $\ncaldatavardxizero$
measured. The data indicate that the jackknife, not the mock covariance,
describes them: at the posterior median of the fiducial fit,
$\chi^2=\ncaldatachijk$ for $\ncaldof$ degrees of freedom with the
jackknife, against $\ncaldatachimock$ with the mock covariance. The
jackknife is therefore retained as the covariance, and the mocks are used
to calibrate its inversion, below.

\begin{figure*}
\centering
\includegraphics[width=\textwidth]{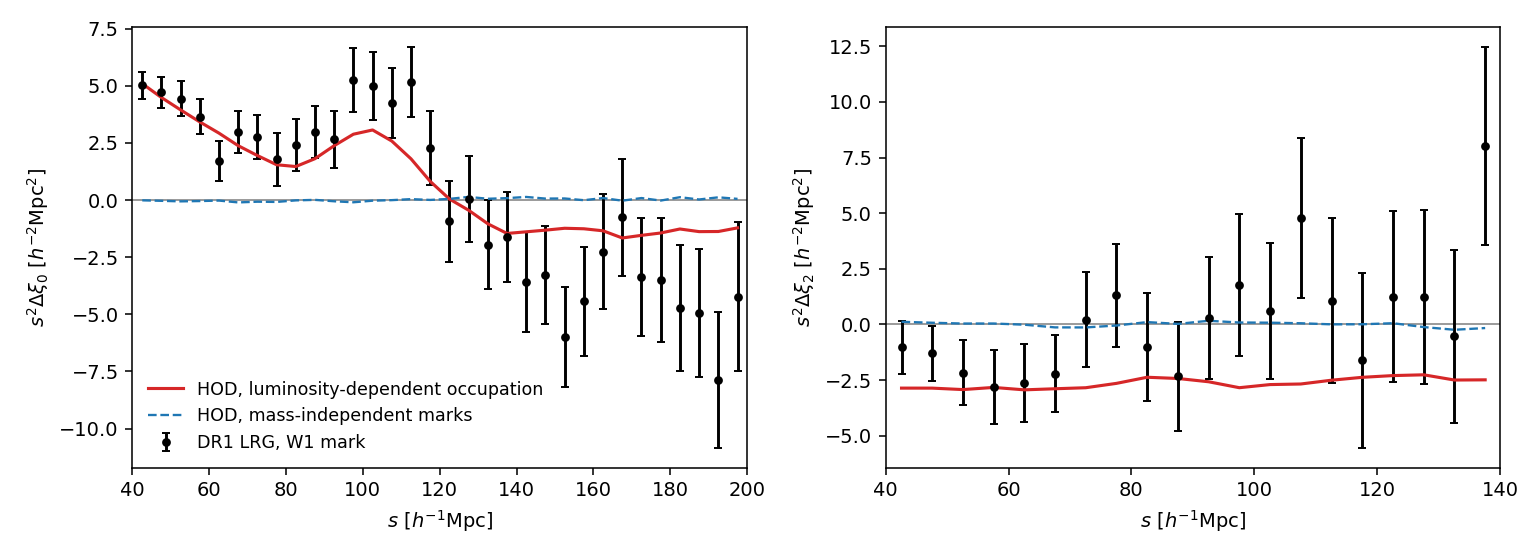}
\caption{$\dxi$ monopole (left) and quadrupole (right) of the DR1 LRGs
with the W1 mark (points, jackknife errors) and the mean of $\nhodnbox$
AbacusSummit halo-occupation boxes in which the luminosity depends on host
halo mass (solid) or does not (dashed). The mocks have
$\bnd=\BLDelta=0$ by construction.}
\label{fig:hodnull}
\end{figure*}

The shuffle removes the luminosity dependence of the bias along with its
noise. A null test that keeps a realistic luminosity-dependent bias, with
its non-linear scale dependence, while $\bnd=\BLDelta=0$ by construction is
provided by halo-occupation mocks on gravity-only simulations, which contain
no baryon--CDM relative density. We use the $z=0.8$ CompaSO halo catalogues
\citep{Hadzhiyska2022} of $\nhodnbox$ AbacusSummit base boxes
\citep{Maksimova2021}, each of volume $8\,(h^{-1}{\rm Gpc})^3$, comparable
to DR1. They are populated with the DESI LRG occupation of
\citet{Yuan2024} for $0.6<z<0.8$, a \citet{Zheng2007} form with velocity
bias, without its incompleteness factor. This gives $\nhodngal$ million
galaxies per box ($\nhodnbar\times10^{-4}\,h^3{\rm Mpc}^{-3}$) with a
satellite fraction of $\nhodfsat$. Each galaxy is given a luminosity
$\log_{10}L=\nhodgamma\,\log_{10}M_{\rm h}+{\rm const}$, with $M_{\rm h}$
its host halo mass, $\nhodsigl$\,dex of lognormal scatter and satellites
$\nhoddsat$\,dex fainter, so that the luminosity-weighted field is more
biased through the halo-mass dependence alone. The slope and scatter
reproduce the W1 mark variance ($\nhodmarkvar$) and the ratio
$\dxi_0/\xi_{{\rm n},0}=\nhoddxirat$ over $40<s<90\hMpc$ ($\ndatadxirat$ in
the data). The multipoles are measured in redshift space along each axis of
the box with the binning of the data, averaging $\xiL$ over ten luminosity
draws. Fig.~\ref{fig:hodnull} compares the mean $\dxi$ with the data.

Fitted with the baseline model and the DR1 jackknife covariance divided by
the number of boxes, the mean of the boxes gives $\BLDelta=\nhodBLmean$ and
$\BLDelta-\bnd=\nhodDmean$, consistent with zero. The luminosity dependence
is absorbed by the linear biases, with
$B_{{\rm L},t}-B_{{\rm n},t}=\nhoddBt$ against $\ndatadBt$ in the data.
The precision of this comparison is set by the cosmic variance of each box,
which a paired control removes. Each box is measured again on the same
galaxies, with the same random draws and marks of the same variance that
are independent of halo mass and satellite status, so that the two
measurements share the density field and most of the mark shot noise and
differ only in the luminosity-dependent bias. Their difference, fitted with
the model linearised about the baseline posterior, gives the leakage into
the scale-dependent amplitudes: $\BLDelta$ shifts by $\nhodleakBL$ and
$\BLDelta-\bnd$ by $\nhodleakD$ (mean and error over the boxes). A
realistic luminosity-dependent bias therefore moves $\BLDelta$ and
$\BLDelta-\bnd$ by less than $\nhodleakBLfrac$ and $\nhodleakDfrac$ of their
DR1 errors (the mean plus twice its error). The halo catalogues are not cleaned of
merger-tree artefacts, which matters little for a null test.

The Hartlap factor and the parameter-level correction of
\citet{Percival2014}, which inflates parameter errors by $\sqrt{m_1}$ with
\begin{equation}
m_1 = \frac{1+B(N_{\rm b}-N_{\rm p})}{1+A+B(N_{\rm p}+1)},
\end{equation}
$A=2/[(N_{\rm s}-N_{\rm b}-1)(N_{\rm s}-N_{\rm b}-4)]$ and
$B=(N_{\rm s}-N_{\rm b}-2)/[(N_{\rm s}-N_{\rm b}-1)(N_{\rm s}-N_{\rm b}-4)]$
for $N_{\rm s}$ realisations, $N_{\rm b}$ data points and $N_{\rm p}$
parameters, are derived for a Wishart-distributed sample covariance. A
delete-one jackknife is not one, so whether they apply is measured here
with the per-mock jackknifes. For a Wishart matrix with
$\nu=N_{\rm s}-1$ degrees of freedom the inverse is biased high by
$\nu/(\nu-N_{\rm b}-1)=\ncalhw$ for the multipole fits. The per-mock
jackknifes give $\langle{\rm tr}(\hat{C}_i^{-1}\bar{C})\rangle/N_{\rm b}
=\ncalh\pm\ncalherr$, with $\bar{C}$ the mean of the other jackknifes: the
noise of a 400-region jackknife is that of a Wishart matrix with
$\ncalnu$, not $399$, degrees of freedom. The Hartlap factor is therefore
necessary and slightly too small.

The consequence for the parameters is measured by fitting every mock with
the fiducial model, linearised about the posterior median, using each
per-mock jackknife in turn as the covariance, and comparing the scatter of
the fitted parameters with their quoted errors. For $\BLDelta$ the realised
scatter is $\ncalrawBL$, $\ncalhartBL$ and $\ncalhpBL$ times the quoted error
with the uncorrected jackknife, with the Hartlap factor and with Hartlap
plus Percival (an inflation of $\npcmp$ per cent for $N_{\rm s}=\nnrealmp$,
$N_{\rm b}=\nnbinmp$, $N_{\rm p}=\nnparmp$). For $\BLDelta-\bnd$ the ratios
are $\ncalrawdiff$, $\ncalhartdiff$ and $\ncalhpdiff$, so that a nominal
68 per cent interval covers $\ncalcovraw$ of the mocks without corrections
and $\ncalcovhp$ with both. The test is itself unbiased: applied to a mock
covariance built from half of the mocks, with Hartlap and Percival factors
for that $N_{\rm s}$, and evaluated on the other half, it returns
$\ncalsplitpar$ for the parameter ratio and $\ncalsplitchi$ for
$\langle\chi^2\rangle/N_{\rm b}$. Both corrections are thus required, and
together they still leave the errors under-quoted, by $\ncalres$ per cent
for $\BLDelta$. Every interval from the LRG multipole fits, including those
in Table~\ref{tab:fits}, is therefore inflated by the
measured factor $\ncalr$ relative to the Hartlap-corrected posterior
(Percival's $\sqrt{m_1}$ times the measured residual). The two Bayes
factors quoted in the text for the baseline, for $\BLDelta$ and for the
fingers-of-god term, are recomputed with the Hartlap-corrected inverse
covariance scaled by $\ncalr^{-2}$, so that the likelihood width matches the
measured scatter. With the Hartlap factor alone they are $\nlnBdetectH$
and $\nlnBfogH$. The monopole ($N_{\rm s}=\nnrealmono$) and BGS fits use
jackknives with other region counts, which the per-mock test does not
cover; they retain the Percival inflation ($\npcmono$ and $\npcbgs$ per
cent) and are secondary to the multipole result.

\section{Robustness tests in detail}\label{app:robust}

\subsection{Imaging systematics}\label{app:robust:imaging}

\begin{figure*}
\includegraphics[width=0.85\textwidth]{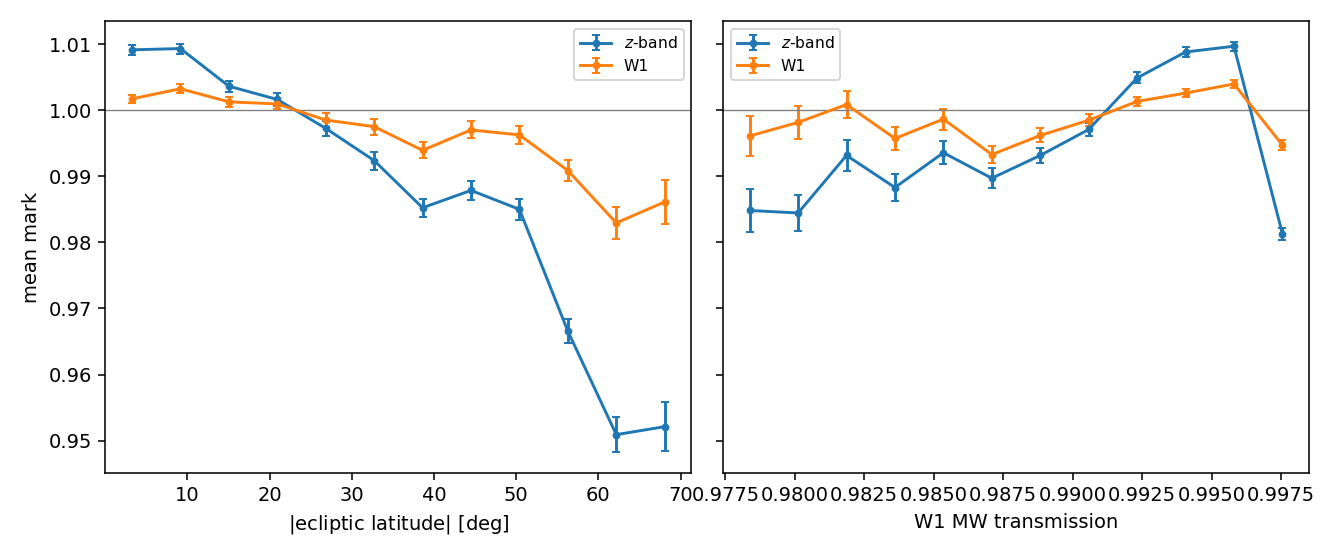}
\caption{Mean mark against WISE-specific quantities: absolute ecliptic
latitude, which sets the unWISE coverage depth (left), and W1 Milky Way
transmission (right), with the $z$-band mark shown for comparison. The
near-infrared mark is the less sensitive in both cases.}
\label{fig:w1sys}
\end{figure*}

\begin{figure*}
\includegraphics[width=\textwidth]{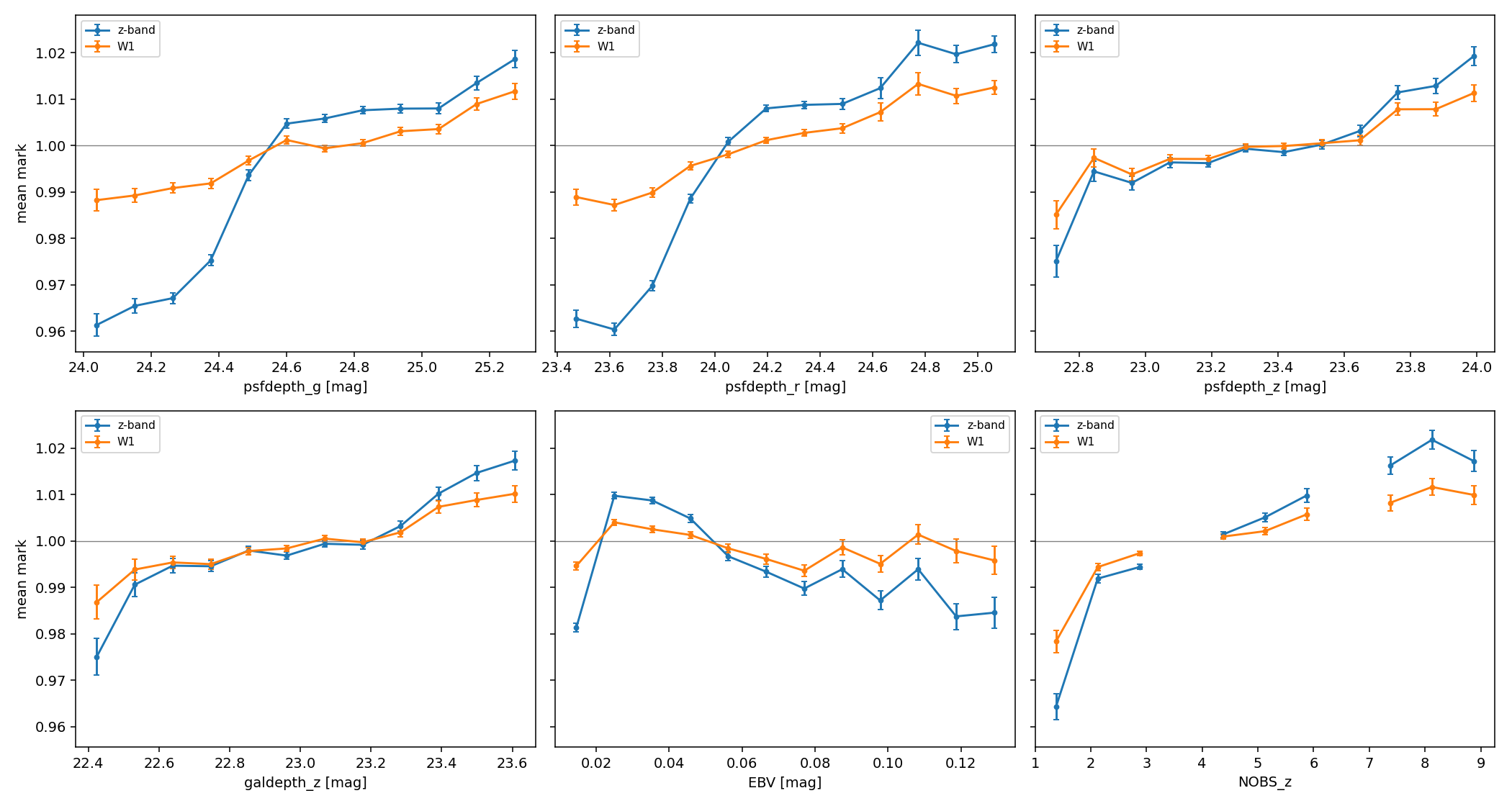}
\caption{Mean luminosity mark as a function of six imaging systematics for
the DR1 LRG sample: point-source depth in $g$, $r$ and $z$, galaxy depth in
$z$, Galactic extinction, and the number of $z$-band exposures. Depths are
converted to $5\sigma$ limiting magnitudes and each panel spans the central
98 per cent of its systematic's range. The W1 mark (orange) is systematically
less sensitive than the $z$-band mark (blue) for every map.}
\label{fig:marksys}
\end{figure*}

Table~\ref{tab:sys} and Fig.~\ref{fig:marksys} give the trends of the
mean mark with the optical imaging maps of Section~\ref{sec:sys:imaging}, and
Fig.~\ref{fig:w1sys} its trends with WISE-specific quantities.

Those maps characterise the optical imaging only. unWISE is an
independent all-sky survey whose depth pattern is uncorrelated with the
Legacy Surveys tiling, so the exercise is repeated against WISE-specific
quantities (Fig.~\ref{fig:w1sys}). The cleanest of these is the absolute
ecliptic latitude, which sets the unWISE coverage depth, is purely
geometric, and is entirely independent of any flux measurement. The mean
W1 mark varies by $1.5$ per cent across its range, against $5.1$ per
cent for the $z$-band mark; the pattern of Milky Way transmission in W1
is similar ($0.6$ against $1.6$ per cent). Objects carrying a
\texttt{wisemask} flag comprise $0.38$ per cent of the sample and have a
mean mark lower by $1.2$ per cent, an entirely negligible contribution.
The near-infrared mark is thus less sensitive than the optical one to
the systematics of its own survey, by a similar factor to that found against
optical depth, and this is the basis for adopting it as the baseline.
Including $|b_{\rm ecl}|$ in the de-trending regression below changes
$\dxi$ by at most $0.02\sigma$ (W1) and $0.04\sigma$ ($z$-band) in any bin,
and it is retained.

\begin{table}
\caption{Change in the mean luminosity mark across the central 98 per
cent of the range of each imaging systematic, for the DR1 LRG sample.
Depths are $5\sigma$ limiting magnitudes. The W1 mark is consistently
the less sensitive of the two.}
\label{tab:sys}
\begin{tabular}{lrr}
\toprule
Systematic & $\Delta\langle\ell\rangle$ ($z$-band) & $\Delta\langle\ell\rangle$ (W1) \\
\midrule
PSF depth $g$   & $+0.065$ & $+0.024$ \\
PSF depth $r$   & $+0.075$ & $+0.031$ \\
PSF depth $z$   & $+0.028$ & $+0.018$ \\
Galaxy depth $z$& $+0.029$ & $+0.020$ \\
$E(B-V)$        & $-0.016$ & $-0.006$ \\
$N_{\rm obs}(z)$& $+0.044$ & $+0.026$ \\
\bottomrule
\end{tabular}
\end{table}

\subsection{Band consistency}\label{sec:sys:bands}

The $z$-band and W1 marks are built from the same galaxies and share the
same cosmological signal, but respond differently to the imaging. They are
not expected to yield identical $\dxi$: the two marks weight galaxies
differently, so the scale-independent luminosity-bias term differs between
them. Differencing the two per jackknife realisation, across which they
are correlated at a median $r=0.80$, the residual is inconsistent with zero
($\chi^2=\nbandchione$ for 32 bins), and de-trending changes this only
marginally (from $\nbandchioneraw$).

A difference in the luminosity-bias term alone makes the $z$-band $\dxi$ a
rescaled copy of the W1 one, $\dxi_z=\alpha\,\dxi_{\rm W1}$, in both
multipoles, whereas an imaging systematic in one band adds a term of a
different shape. Testing $\dxi_z-\alpha\,\dxi_{\rm W1}$ against zero with
its own jackknife covariance and $\alpha$ free, the two bands agree over
$40<s<140\hMpc$, the separations of the Kaiser test of
Section~\ref{sec:sys:kaiser}:
$\alpha=\nbandalphaq$ gives $\chi^2=\nbandchiq$ for $\nbanddofq$ degrees of
freedom ($p=\nbandpq$) in the monopole and quadrupole together, against
$\nbandchiqone$ for $\alpha=1$. The fitted $\alpha$ is close to the ratio,
$\nbandbtratio$, of the luminosity-bias offsets $B_{{\rm L},t}-B_{{\rm n},t}$
fitted in the two bands. Over the full monopole range a residual remains
($\chi^2=\nbandchimin$ for $\nbanddof$ degrees of freedom, $p=\nbandpmono$):
the $z$-band carries a positive excess that grows with separation beyond
the zero crossing of $\xi$ near $120\hMpc$, where a larger bias would lower
$\dxi$ rather than raise it. The band difference is therefore a
luminosity-bias rescaling at the separations that carry the BAO feature,
plus an additive term at large separations in the $z$-band monopole,
absent in W1, which is the signature of a residual angular systematic.

\subsection{Scale cuts and modelling variants}\label{app:robust:model}

Restricting the fit to $s<120\hMpc$ removes much of the $\xi_{\rm add}$
lever arm, and the posterior moves accordingly, to
$\BLDelta=\nBLsmax$ against $\nBLbase$ for the full range. Raising
$s_{\rm min}$ from 40 to $60\hMpc$ instead gives $\nBLsmin$, a shift well
inside the posterior width. Neither cut changes the conclusion. All three
intervals are several units wide, so at DR1 precision the measurement cannot
distinguish between scale ranges any more than it can distinguish
$\BLDelta=0$ from the BL11 value.

The quadrupole cut is tested by extending $\xi_2$ to $200\hMpc$, a
$\nnbinfull$-element data vector with the covariance calibration of
Appendix~\ref{app:jk} carried over from the fiducial one. This gives
$\BLDelta=\nBLfull$, a shift of $\nBLfullshift$, and
$\BLDelta-\bnd=\ndifffull$ against $\nBLdiff$, with an error
$\ndifffullgain$ per cent smaller. The cut neither drives the result nor
costs appreciable precision.

The constant offsets $B_{\rm sys}$ describe only a constant additive
systematic, and $\hat\xi_{\rm CIP}$ is itself nearly scale-free. To test
whether the constraint comes from the shape of $\xi_{\rm add}$ rather than
from its amplitude, the constant monopole offsets are replaced with a
three-term polynomial broadband per field,
$\sum_{k=0}^{2}a_k(s_0/s)^k$ with $s_0=40\hMpc$, added to $\xi_0$ with
independent coefficients for $\xin$ and $\xiL$. Each $a_k$ has a uniform
prior on $[-0.01,0.01]$, much wider than the jackknife error on $\xi_0$ at
$s_{\rm min}$. This gives $\BLDelta=\nBLbb$, a shift well inside the
posterior width and no broadening of the interval. The difference becomes
$\BLDelta-\bnd=\ndiffbb$, with an interval $\nbbdiffwiden$ per cent wider
than the fiducial $\nBLdiff$: a smooth difference between the two fields
absorbs part of the shape of $\xi_{\rm add}$, and the BAO-scale feature
carries the rest of the constraint. These results hold for this prior, which
partly bounds $a_1$ and $a_2$; wider priors widen the intervals further.

The damping model is tested in four further fits. Fixing $A_{\rm MC}=0$,
where its posterior peaks, gives $\BLDelta=\nBLnoamc$ and
$\BLDelta-\bnd=\ndiffnoamc$. A template following the DESI DR1 BAO fits
\citep{DESI2024_BAO} damps only the wiggle component of $P(k)$, by
$\exp\{-k^2[\mu^2\Sigma_\parallel^2+(1-\mu^2)\Sigma_\perp^2]/2\}$ with
$\Sigma_\parallel=(1+f)\Sigma_\perp$. It has $A_{\rm MC}=0$, and
$[r(k)-r_{\rm lss}]P(k)$ is damped in full by the same kernel. This
template gives $\nBLdesish$ and $\ndiffdesish$. Fitting the damping
separately for $\xin$ and $\xiL$ gives $\nBLsepf$ and $\ndiffsepf$ with
$k_\ast$ and $A_{\rm MC}$ per field, and $\nBLdesi$ and $\ndiffdesi$ with
$\Sigma_\perp$ per field in the DESI-like template. $\BLDelta$ moves by at
most $\nmodshiftBL$ times its statistical error. The difference moves by
at most $\nshiftdiffcommon$ times its error with a common damping, but
by $\nshiftdiffsepf$ and $\nshiftdiffdesi$ with a per-field
damping, because a difference in damping between the fields is itself a
BAO-scale feature in $\dxi$. The per-field fits give
$k_{\ast,{\rm L}}-k_{\ast,{\rm n}}=\ndkstarsepf\hMpc$ and
$\Sigma_{\perp,{\rm L}}-\Sigma_{\perp,{\rm n}}=\ndSperpdesi\hMpc$. We
retain a common damping, because it arises from the large-scale
displacements, which are the same for both weightings of the same
galaxies.

Refitting the BGS monopole with the $\ell=0$ fingers-of-god templates and
$\sigv$ free shifts $\BLDelta$ by $\nbgsfogshift$ ($\nbgsfogfrac$ per cent of
its statistical error) relative to the same model with $\sigv=0$, leaves the
evidence unchanged ($|\Delta\ln Z|=\nbgsfoglnz$), and returns the $\sigv$
prior unmodified, with $k_\ast$ absorbing the damping: a $\mu$-dependent
damping is not separable from the isotropic $k_\ast$ in a monopole-only fit.

The gain in statistical precision from adding the
quadrupole is slight at DR1 precision, for three reasons. First, the
quadrupole carries little information on the constrained combination beyond
$140\hMpc$: extending it to $200\hMpc$ reduces the error on $\BLDelta-\bnd$
by only $\ndifffullgain$ per cent (above).
Second, the linear Kaiser coefficients do not describe the measured
anisotropy, and marginalising over a fingers-of-god dispersion (mildly
preferred by the evidence, $\ln B=\nlnBfog$) shifts $\BLDelta$ by
about $\nfogshiftsig$ of its statistical error
(Section~\ref{sec:sys:cuts}). Third, the injection test of
Appendix~\ref{app:robust:inject} shows that the multipole fit and the
monopole-only fit respond similarly to a real signal
($\nrecdiff$ and $\nrecdiffmono$ per cent respectively in the constrained
direction, under a common prior treatment), so the quadrupole adds little
sensitivity.

\subsection{The Kaiser-consistency test}\label{app:robust:kaiser}

Linear Kaiser coefficients over-predict
$\dxi_2$ and would overstate the tension, giving $\chi^2=\nkaiserchilinz$
for the $z$-band at the same $(B_{{\rm n},t},k_\ast)$ in place of
$\nkaiserchiz$. The
test scales the \emph{total} $\dxi_0$, which is dominated by the constant
luminosity-bias offset rather than by the scale-dependent term.

\subsection{Injection construction and single-field injections}\label{app:robust:inject}

To verify that the measurement and fit respond correctly to a signal that is present, a known $\BLDelta$ is imprinted on
the data themselves. Multiplying each mark by $1+A\,\delta_r(\mathbf{x}_i)$,
where $\delta_r(\mathbf{k})=[r(k)-r_{\rm lss}]\delta_{\rm m}(\mathbf{k})$ is
the filtered matter field reconstructed on a $768^3$ grid, adds $A$ to
$\BLDelta$ by construction, with no free normalisation. Three elements of
the construction are essential: the mark is modulated by the \emph{filtered}
field rather than by the density itself, whose scale-independent coupling
leaves $\xi_{\rm add}$ untouched; the gridded field is in redshift space, so
the Kaiser operator is inverted with the local line of sight rather than
divided out as a scalar bias; and the overdensity is referenced to the
randoms rather than to a global mean, so that the $n(z)$ gradient is not
imprinted as signal. The construction is verified in real space, where the
model quadrupole is identically zero and the injected difference
has a quadrupole whose rms over the fitted range is $\ninjreal$ of
that of its monopole.

The injection described above modulates the finished marks, after the redshift normalisation,
de-trending and clipping of Sections~\ref{sec:data:marks}
and~\ref{sec:sys:imaging}. To include those steps, the extinction-corrected
W1 flux of each galaxy is instead multiplied by $1+A\,\delta_r(\mathbf{x}_i)$
and the marks are rebuilt through all of them. At $A=\ninjA$ the injected
change in $\xiL$ then has $\ninjprepall$ per cent of the amplitude obtained
by modulating the finished marks, and the two differ by at most
$\ninjprepmaxsig\sigma$ of $\dxi$ in any fitted bin, so the preparation does
not attenuate the injected signal.

Injecting $A=\ninjA$ and refitting, the \emph{marginalised} $\BLDelta$
recovers $\nrecmarg$ per cent of the injected amplitude, while the
combination $\BLDelta-\bnd$ recovers $\nrecdiff$ per cent. The truth for
this fit, baseline plus injection, lies at $\simeq+10.6$, outside the
fiducial $\mathcal{U}[-10,10]$ prior on $\BLDelta$, so the $A\ge10$
injection fits use $\mathcal{U}[-30,30]$ on both scale-dependent amplitudes,
together with an equally widened baseline, which shifts by only
$\nbasewideshift$.\footnote{Under the fiducial prior the $A=10$ injection
returns $\nrectennarrow$ per cent, the boundary clipping the recovered
amplitude, and an $A=30$ injection places $\ninjedgemass$ per cent of its
posterior mass within $0.1$ of the boundary. $A=30$ is excluded from the
scan because its truth of $\simeq+30.6$ would press the widened prior in
turn. The $A=3$ and $5$ fits use the fiducial prior, their posteriors
carrying under $0.5$ per cent of their mass near the boundary; $A=10$ and
$20$ use the widened one.}

The shortfall arises from a degeneracy visible in the posterior. $\BLDelta$
and $\bnd$ are correlated at $\ncorrdeg$, so that
$\sigma(\BLDelta-\bnd)=\nsigdiff$ against $\sigma(\BLDelta)=\nsigBLD$
(posterior standard deviations; the 68 per cent intervals quoted elsewhere
are slightly wider). Only
the difference is constrained by the data, and when a signal is injected
into $\xiL$ alone the sampler moves along the degeneracy: $\bnd$ shifts by
$\nbndshift$ even though $\xin$ is unchanged between the two fits. A
$k_\ast$--amplitude trade contributes as well, the fit absorbing part of the
injection by reducing the damping scale rather than raising the amplitude;
comparison with the fixed-$(k_\ast,\sigv)$ linearised recovery below
attributes roughly a fifth of the constrained-direction shortfall to it.

Repeating the injection at $A=\ninjamps$ spans amplitudes from near the BL11
prediction of $2.6$ to eight times it, the regime relevant to interpreting
the measurement. The constrained combination responds nearly linearly,
recovering $\nrecdifflo$--$\nrecdiffhi$ per cent across the scan, while the
marginalised recovery falls monotonically from $\nrecmarghi$ to
$\nrecmarglo$ per cent. The loss is not a fixed response factor that could
be divided out; it grows with the signal as the posterior moves further
along the degeneracy.

The shortfall is significant, but the appropriate error is not
$\sigma(\BLDelta)=\nsigBLD$: the recovery is a difference between two fits to
the same galaxies, whose noise is common and cancels, as it does between
$\xiL$ and $\xin$. Repeating both fits on each jackknife realisation, with
the fit linearised at fixed $(b_{\rm t},k_\ast,\sigma_v)$, gives an
uncertainty of $\ninjerrdiff$ on the recovered difference, $\ninjerrratio$
times smaller than $\sigma(\BLDelta)$, placing the linearised recovery of
$\ninjlinrecdiff$ per cent some $\ninjshortsig\sigma$ from full recovery.
The same linearised fit at fixed nuisances recovers $\ninjlinrec$ per cent of
the marginalised amplitude, against $\nrecmarg$ per cent for the full nested
fit, so the loss arises in the marginalisation over the degeneracy rather
than in the estimator's linear response.

\subsection{The number--luminosity cross-correlation}\label{sec:sys:cross}

The two statistics measured so far are auto-correlations of the unweighted
and luminosity-weighted fields. Their cross-correlation is a third,
independent measurement from the same catalogue, and it provides a
consistency test of the model structure.

Write the luminosity-weighted overdensity as
$\delta_{\rm L}=\delta_{\rm n}+\delta_\ell$, so that $\delta_\ell$ carries the
fluctuation in the mark itself, uncorrelated with number density only in the
absence of a luminosity-dependent bias. The three two-point functions then
decompose as
\begin{align}
\xin      &= \xi_{\rm nn}, \nonumber\\
\xi_{{\rm n}\times{\rm L}} &= \xi_{\rm nn}+\xi_{{\rm n}\ell}, \label{eq:crossdecomp}\\
\xiL      &= \xi_{\rm nn}+2\xi_{{\rm n}\ell}+\xi_{\ell\ell}, \nonumber
\end{align}
so that $\dxi=2\xi_{{\rm n}\ell}+\xi_{\ell\ell}$ while the cross-correlation
isolates the mixed term exactly,
$\xi_{{\rm n}\times{\rm L}}-\xin=\xi_{{\rm n}\ell}$. Here
$\xi_{{\rm n}\times{\rm L}}=
\langle\delta_{\rm n}\delta_{\rm L}\rangle$ is \emph{measured}, with the same
estimator, binning and random catalogue as the autos, so that the pair counts
share their sample variance and the jackknife of
Section~\ref{sec:measure:cov} applies unchanged;
$\xi_{{\rm n}\ell}=\langle\delta_{\rm n}\delta_\ell\rangle$ and
$\xi_{\ell\ell}$ are \emph{derived} from it by subtracting $\xin$.

As a route to a tighter measurement the cross-correlation gains little.
Replacing $\dxi/2$ by $\xi_{{\rm n}\ell}$ reduces the jackknife errors on both the
monopole and the quadrupole by \nxnlgain\ per cent, equivalent to a factor
$\nxnlvol$ in volume. Two effects work against a larger improvement. The
mark enters $\xiL$ quadratically and the cross-correlation only linearly, so
the cross avoids the $(1+\sigma_\ell^2)=\nxnlshot$ shot-noise penalty of the
auto; but the dominant sample variance is common to all three estimators and
cancels in the difference just as effectively as it does in the cross.
$\dxi$ is therefore retained as the primary statistic and the
cross-correlation used as a check.

The check is on $\xi_{\ell\ell}=\dxi-2\xi_{{\rm n}\ell}$, the auto-correlation
of the mark fluctuation alone. This is a combination the fit never sees, and
once $b_{\rm n},b_{\rm L},\bnd$ and $\BLDelta$ are fixed at their posterior
medians its prediction has no free amplitude: it is
$(\Delta b)^2$ times the smooth template plus $2\,\Delta b\,\Delta B$ times
the relative one, with $\Delta b=b_{\rm L}-b_{\rm n}$ and
$\Delta B=\BLDelta-\bnd$. Comparing that prediction to the measurement over
the \nxllnbin\ separation bins used in the fit gives
$\chi^2=\nxllchi$ for \nxlldof\ degrees of freedom, so the model reproduces a
statistic it was not fitted to. An additive constant is the one freedom
allowed: $\xiL$ and $\xin$ each carry a nuisance offset
$B_{\rm sys}$ (Section~\ref{sec:measure:fit}), and $\xi_{\ell\ell}$ inherits
the combination $B_{{\rm sys},{\rm L}}+B_{{\rm sys},{\rm n}}-2B_{{\rm
sys},{\rm nL}}$, for which no cross-correlation counterpart is defined in the
fit.\footnote{Holding the offset at zero instead gives
$\chi^2=\nxllchinoc$, which tests a constraint the fitted model does not
impose.} The pure mark
term is small, contributing \nxllfrac\ per cent of $\dxi$ at
$s\simeq100\hMpc$, consistent with $\dxi$ being dominated by the mixed term.

The cross-correlation does not, however, break the degeneracy of
Section~\ref{sec:sys:inject}. The scale-dependent part of the three
statistics in equation~(\ref{eq:crossdecomp}) enters with coefficients
proportional to $b_{\rm n}\bnd$, $b_{\rm n}\BLDelta+b_{\rm L}\bnd$ and
$b_{\rm L}\BLDelta$: three linear functions of the same two parameters. The
data vector is extended but the parameter space is not, and the common mode
of $\bnd$ and $\BLDelta$ remains poorly constrained. This is the two-point
counterpart of the three-point forecast of Section~\ref{sec:results:3pcf},
and has the same origin.

\section{Window effects on the higher multipoles}\label{app:leak}

The multipoles are Legendre integrals of the Landy--Szalay estimate of
$\xi(s,\mu)$, which divides by the random pairs in each $(s,\mu)$ cell, so
for an isotropic field the survey window cancels in the mean up to the
integral constraints. Whether anything survives the DR1 window, $n(z)$ and
weights is tested with $\nleaknln$ log-normal mocks in real space, where the
true $\xi_2$ and $\xi_4$ vanish identically. Each mock is drawn from the DR1
random catalogue with acceptance proportional to $1+\delta_{\rm g}$, which
reproduces the footprint, $n(z)$ and weights. Its radial selection is then
matched to that of the randoms in $50\hMpc$ shells, as the data's is by
randoms that take their redshifts from the data, so that the mocks carry the
same radial integral constraint, and the weights in each cap are scaled so
that the data-to-random normalisation equals that of the data. The mocks are
measured exactly as the data are (Section~\ref{sec:measure:est}). They are
compared with the statistical error of the measurement, $\sigma_{\rm EZ}$,
the scatter of the $\ncalnmock$ \textsc{EZmock}s of Appendix~\ref{app:jk}
through the same window and estimator.

\begin{figure*}
\centering
\includegraphics[width=\textwidth]{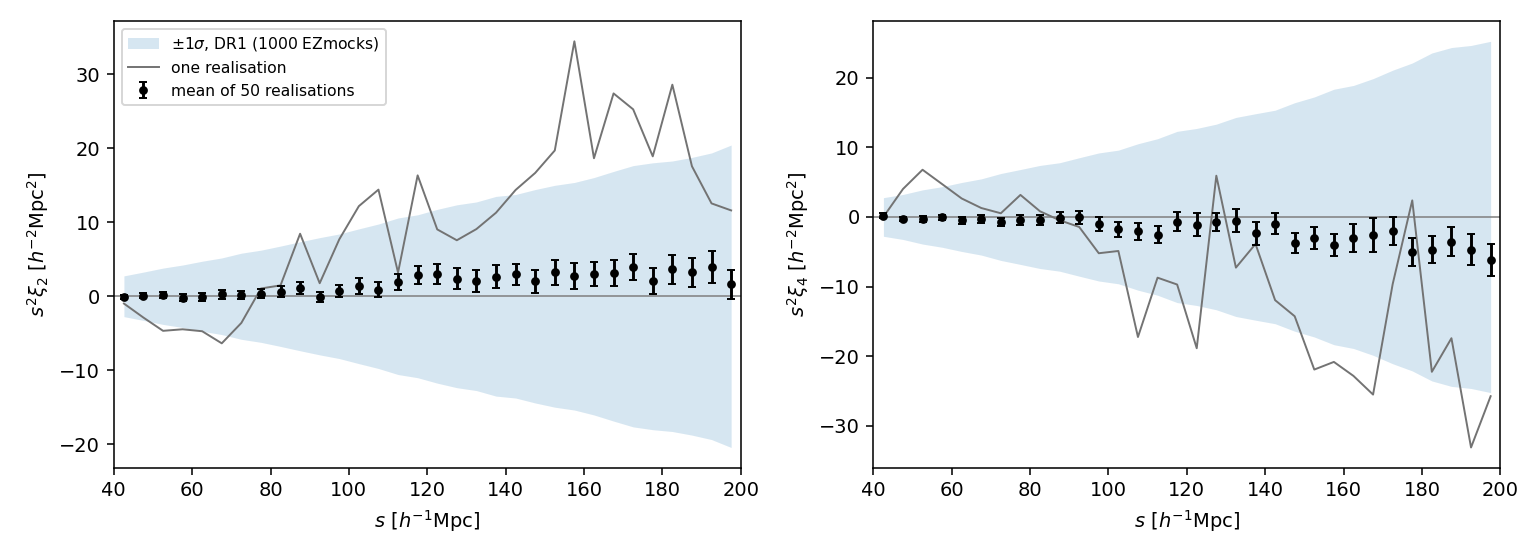}
\caption{Window and estimator effects on the quadrupole (left) and
hexadecapole (right), from real-space log-normal mocks with the DR1
footprint, $n(z)$ and weights, in which the true $\xi_2$ and $\xi_4$ are
zero. Points are the mean of $\nleaknln$ realisations with the error of the
mean, the grey line is one realisation, and the shaded band is $\pm1\sigma$
of the $\ncalnmock$ \textsc{EZmock}s, the statistical error of the
measurement.}
\label{fig:leak}
\end{figure*}

The ensemble mean, which is the leakage, is shown in Fig.~\ref{fig:leak}.
In no bin between $40$ and $200\hMpc$ does it exceed
$\nleakmeanQ\,\sigma_{\rm EZ}$ for $\xi_2$ or $\nleakmeanH\,\sigma_{\rm EZ}$
for $\xi_4$. A single realisation scatters about zero by
$\nleakscatQ\,\sigma_{\rm EZ}$ in $\xi_2$ and $\nleakscatH\,\sigma_{\rm EZ}$
in $\xi_4$ (rms over bins), somewhat below the statistical error, as
expected for a field without redshift-space distortions. The estimator therefore introduces no leakage of consequence. The hexadecapole
is not used because its expected signal-to-noise ratio over $40<s<200\hMpc$
is only $\nleakSNH$.

\section{Full posterior distributions}\label{app:posteriors}

\begin{figure*}
\includegraphics[width=\textwidth]{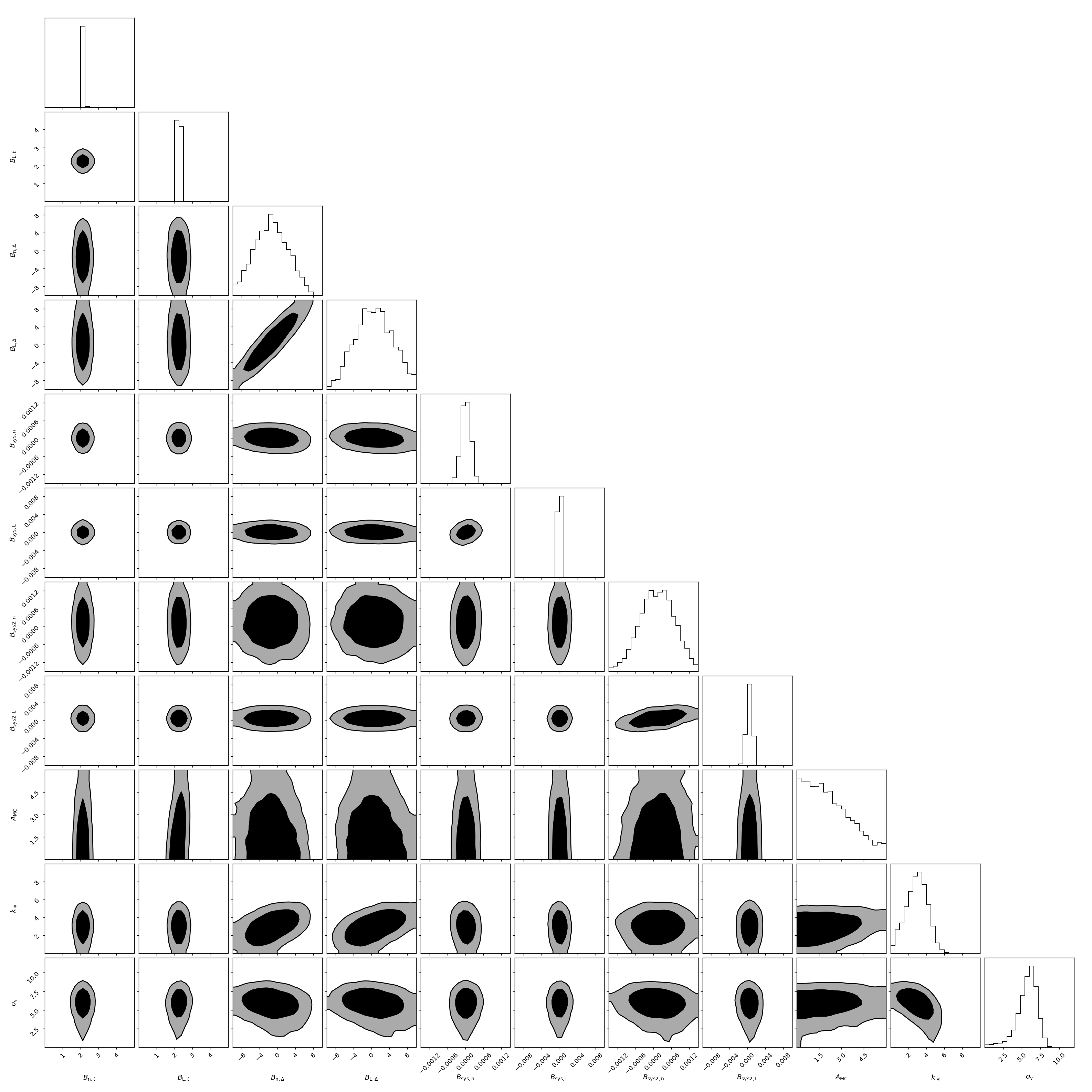}
\caption{Posterior distribution for the baseline analysis, from nested
sampling. Contours enclose 68 and 95 per cent of the probability.}
\label{fig:corner}
\end{figure*}

Fig.~\ref{fig:corner} shows the full posterior for the baseline analysis
(joint monopole and quadrupole, de-trended W1 mark, $\bcip=0$). The linear
bias parameters $B_{{\rm n},t}$ and $B_{{\rm L},t}$ are tightly and almost
independently determined, and the additive offsets $B_{\rm sys}$ are
consistent with zero. The scale-dependent amplitudes $\bnd$ and $\BLDelta$
are strongly correlated with one another: the data constrain their
difference, which is what $\dxi$ measures, far better than their common mode.
This is the degeneracy that the constrained model of
Appendix~\ref{app:marks} cannot help with, since fixing their ratio selects
precisely the poorly determined direction: the one-parameter fit of
Section~\ref{sec:results:bld} has $\sigma(\BLDelta)=\nsigratio$.

The chains of the CIP-marginalised and BGSF fits are included in the
reproducibility package, with a script that draws their posteriors.

\bsp	
\label{lastpage}

\begin{thebibliography}{}
\makeatletter
\relax
\def\mn@urlcharsother{\let\do\@makeother \do\$\do\&\do\#\do\^\do\_\do\%\do\~}
\def\mn@doi{\begingroup\mn@urlcharsother \@ifnextchar [ {\mn@doi@}
  {\mn@doi@[]}}
\def\mn@doi@[#1]#2{\def\@tempa{#1}\ifx\@tempa\@empty \href
  {http://dx.doi.org/#2} {doi:#2}\else \href {http://dx.doi.org/#2} {#1}\fi
  \endgroup}
\def\mn@eprint#1#2{\mn@eprint@#1:#2::\@nil}
\def\mn@eprint@arXiv#1{\href {http://arxiv.org/abs/#1} {{\tt arXiv:#1}}}
\def\mn@eprint@dblp#1{\href {http://dblp.uni-trier.de/rec/bibtex/#1.xml}
  {dblp:#1}}
\def\mn@eprint@#1:#2:#3:#4\@nil{\def\@tempa {#1}\def\@tempb {#2}\def\@tempc
  {#3}\ifx \@tempc \@empty \let \@tempc \@tempb \let \@tempb \@tempa \fi \ifx
  \@tempb \@empty \def\@tempb {arXiv}\fi \@ifundefined
  {mn@eprint@\@tempb}{\@tempb:\@tempc}{\expandafter \expandafter \csname
  mn@eprint@\@tempb\endcsname \expandafter{\@tempc}}}

\bibitem[\protect\citeauthoryear{{Barkana} \& {Loeb}}{{Barkana} \&
  {Loeb}}{2011}]{BarkanaLoeb2011}
{Barkana} R.,  {Loeb} A.,  2011, \mn@doi [\mnras]
  {10.1111/j.1365-2966.2011.18922.x}, \href
  {https://ui.adsabs.harvard.edu/abs/2011MNRAS.415.3113B} {415, 3113}

\bibitem[\protect\citeauthoryear{{Barreira}}{{Barreira}}{2023}]{BOSSCIP2023}
{Barreira} A.,  2023, \mn@doi [\jcap] {10.1088/1475-7516/2023/08/051}, \href
  {https://ui.adsabs.harvard.edu/abs/2023JCAP...08..051B} {2023, 051}

\bibitem[\protect\citeauthoryear{{Barreira}, {Cabass}, {Nelson}  \&
  {Schmidt}}{{Barreira} et~al.}{2020a}]{Barreira2020TNG}
{Barreira} A.,  {Cabass} G.,  {Nelson} D.,   {Schmidt} F.,  2020a, \mn@doi
  [\jcap] {10.1088/1475-7516/2020/02/005}, \href
  {https://ui.adsabs.harvard.edu/abs/2020JCAP...02..005B} {2020, 005}

\bibitem[\protect\citeauthoryear{{Barreira}, {Cabass}, {Lozanov}  \&
  {Schmidt}}{{Barreira} et~al.}{2020b}]{Barreira2020}
{Barreira} A.,  {Cabass} G.,  {Lozanov} K.~D.,   {Schmidt} F.,  2020b, \mn@doi
  [\jcap] {10.1088/1475-7516/2020/07/049}, \href
  {https://ui.adsabs.harvard.edu/abs/2020JCAP...07..049B} {2020, 049}

\bibitem[\protect\citeauthoryear{{Beutler}, {Seljak}  \& {Vlah}}{{Beutler}
  et~al.}{2017}]{Beutler2017rv}
{Beutler} F.,  {Seljak} U.,   {Vlah} Z.,  2017, \mn@doi [\mnras]
  {10.1093/mnras/stx1196}, \href
  {https://ui.adsabs.harvard.edu/abs/2017MNRAS.470.2723B} {470, 2723}

\bibitem[\protect\citeauthoryear{{Blanton} et~al.,}{{Blanton}
  et~al.}{2003}]{Blanton2003}
{Blanton} M.~R.,  et~al., 2003, \mn@doi [\apj] {10.1086/375776}, \href
  {https://ui.adsabs.harvard.edu/abs/2003ApJ...592..819B} {592, 819}

\bibitem[\protect\citeauthoryear{{Crocce} \& {Scoccimarro}}{{Crocce} \&
  {Scoccimarro}}{2008}]{CrocceScoccimarro2008}
{Crocce} M.,  {Scoccimarro} R.,  2008, \mn@doi [\prd]
  {10.1103/PhysRevD.77.023533}, \href
  {https://ui.adsabs.harvard.edu/abs/2008PhRvD..77b3533C} {77, 023533}

\bibitem[\protect\citeauthoryear{{DESI Collaboration} et~al.,}{{DESI
  Collaboration} et~al.}{2025}]{DESI2024_BAO}
{DESI Collaboration} et~al., 2025, \mn@doi [\jcap]
  {10.1088/1475-7516/2025/04/012}, 2025, 012

\bibitem[\protect\citeauthoryear{{DESI Collaboration} et~al.,}{{DESI
  Collaboration} et~al.}{2026}]{DESI_DR1}
{DESI Collaboration} et~al., 2026, \mn@doi [\aj] {10.3847/1538-3881/ae4c43},
  \href {https://ui.adsabs.harvard.edu/abs/2026AJ....171..285D} {171, 285}

\bibitem[\protect\citeauthoryear{{Dalal}, {Pen}  \& {Seljak}}{{Dalal}
  et~al.}{2010}]{Dalal2010}
{Dalal} N.,  {Pen} U.-L.,   {Seljak} U.,  2010, \mn@doi [\jcap]
  {10.1088/1475-7516/2010/11/007}, \href
  {https://ui.adsabs.harvard.edu/abs/2010JCAP...11..007D} {2010, 007}

\bibitem[\protect\citeauthoryear{{Dey} et~al.,}{{Dey} et~al.}{2019}]{Dey2019}
{Dey} A.,  et~al., 2019, \mn@doi [\aj] {10.3847/1538-3881/ab089d}, \href
  {https://ui.adsabs.harvard.edu/abs/2019AJ....157..168D} {157, 168}

\bibitem[\protect\citeauthoryear{{Feldman}, {Kaiser}  \& {Peacock}}{{Feldman}
  et~al.}{1994}]{FKP1994}
{Feldman} H.~A.,  {Kaiser} N.,   {Peacock} J.~A.,  1994, \mn@doi [\apj]
  {10.1086/174036}, \href
  {https://ui.adsabs.harvard.edu/abs/1994ApJ...426...23F} {426, 23}

\bibitem[\protect\citeauthoryear{{Grin}, {Dor{\'e}}  \& {Kamionkowski}}{{Grin}
  et~al.}{2011}]{GrinDore2011}
{Grin} D.,  {Dor{\'e}} O.,   {Kamionkowski} M.,  2011, \mn@doi [\prd]
  {10.1103/PhysRevD.84.123003}, \href
  {https://ui.adsabs.harvard.edu/abs/2011PhRvD..84l3003G} {84, 123003}

\bibitem[\protect\citeauthoryear{{Grin}, {Hanson}, {Holder}, {Dor{\'e}}  \&
  {Kamionkowski}}{{Grin} et~al.}{2014}]{Grin2014}
{Grin} D.,  {Hanson} D.,  {Holder} G.~P.,  {Dor{\'e}} O.,   {Kamionkowski} M.,
  2014, \mn@doi [\prd] {10.1103/PhysRevD.89.023006}, \href
  {https://ui.adsabs.harvard.edu/abs/2014PhRvD..89b3006G} {89, 023006}

\bibitem[\protect\citeauthoryear{{Hadzhiyska}, {Eisenstein}, {Bose}, {Garrison}
   \& {Maksimova}}{{Hadzhiyska} et~al.}{2022}]{Hadzhiyska2022}
{Hadzhiyska} B.,  {Eisenstein} D.,  {Bose} S.,  {Garrison} L.~H.,   {Maksimova}
  N.,  2022, \mn@doi [\mnras] {10.1093/mnras/stab2980}, 509, 501

\bibitem[\protect\citeauthoryear{{Hartlap}, {Simon}  \& {Schneider}}{{Hartlap}
  et~al.}{2007}]{Hartlap2007}
{Hartlap} J.,  {Simon} P.,   {Schneider} P.,  2007, \mn@doi [\aap]
  {10.1051/0004-6361:20066170}, \href
  {https://ui.adsabs.harvard.edu/abs/2007A&A...464..399H} {464, 399}

\bibitem[\protect\citeauthoryear{{He}, {Grin}  \& {Hu}}{{He}
  et~al.}{2015}]{HeGrinScott2015}
{He} C.,  {Grin} D.,   {Hu} W.,  2015, \mn@doi [\prd]
  {10.1103/PhysRevD.92.063018}, \href
  {https://ui.adsabs.harvard.edu/abs/2015PhRvD..92f3018H} {92, 063018}

\bibitem[\protect\citeauthoryear{{Holder}, {Nollett}  \& {van
  Engelen}}{{Holder} et~al.}{2010}]{Holder2010}
{Holder} G.~P.,  {Nollett} K.~M.,   {van Engelen} A.,  2010, \mn@doi [\apj]
  {10.1088/0004-637X/716/2/907}, \href
  {https://ui.adsabs.harvard.edu/abs/2010ApJ...716..907H} {716, 907}

\bibitem[\protect\citeauthoryear{{Kaiser}}{{Kaiser}}{1987}]{Kaiser1987}
{Kaiser} N.,  1987, \mn@doi [\mnras] {10.1093/mnras/227.1.1}, \href
  {https://ui.adsabs.harvard.edu/abs/1987MNRAS.227....1K} {227, 1}

\bibitem[\protect\citeauthoryear{{Landy} \& {Szalay}}{{Landy} \&
  {Szalay}}{1993}]{LandySzalay1993}
{Landy} S.~D.,  {Szalay} A.~S.,  1993, \mn@doi [\apj] {10.1086/172900}, \href
  {https://ui.adsabs.harvard.edu/abs/1993ApJ...412...64L} {412, 64}

\bibitem[\protect\citeauthoryear{{Lewis} \& {Challinor}}{{Lewis} \&
  {Challinor}}{2011}]{CAMB}
{Lewis} A.,  {Challinor} A.,  2011, {CAMB: Code for Anisotropies in the
  Microwave Background}, Astrophysics Source Code Library, record ascl:1102.026
  (\mn@eprint {ascl} {1102.026})

\bibitem[\protect\citeauthoryear{{Maksimova}, {Garrison}, {Eisenstein},
  {Hadzhiyska}, {Bose}  \& {Satterthwaite}}{{Maksimova}
  et~al.}{2021}]{Maksimova2021}
{Maksimova} N.~A.,  {Garrison} L.~H.,  {Eisenstein} D.~J.,  {Hadzhiyska} B.,
  {Bose} S.,   {Satterthwaite} T.~P.,  2021, \mn@doi [\mnras]
  {10.1093/mnras/stab2484}, 508, 4017

\bibitem[\protect\citeauthoryear{{Moustakas}, {Buhler}, {Scholte}, {Dey}  \&
  {Khederlarian}}{{Moustakas} et~al.}{2023}]{fastspecfit}
{Moustakas} J.,  {Buhler} J.,  {Scholte} D.,  {Dey} B.,   {Khederlarian} A.,
  2023, {FastSpecFit: Fast spectral synthesis and emission-line fitting of DESI
  spectra}, Astrophysics Source Code Library, record ascl:2308.005 (\mn@eprint
  {ascl} {2308.005})

\bibitem[\protect\citeauthoryear{{Mu{\~n}oz}, {Grin}, {Dai}, {Kamionkowski}  \&
  {Kovetz}}{{Mu{\~n}oz} et~al.}{2016}]{Munoz2016}
{Mu{\~n}oz} J.~B.,  {Grin} D.,  {Dai} L.,  {Kamionkowski} M.,   {Kovetz} E.~D.,
   2016, \mn@doi [\prd] {10.1103/PhysRevD.93.043008}, \href
  {https://ui.adsabs.harvard.edu/abs/2016PhRvD..93d3008M} {93, 043008}

\bibitem[\protect\citeauthoryear{{Percival} et~al.,}{{Percival}
  et~al.}{2014}]{Percival2014}
{Percival} W.~J.,  et~al., 2014, \mn@doi [\mnras] {10.1093/mnras/stu112}, \href
  {https://ui.adsabs.harvard.edu/abs/2014MNRAS.439.2531P} {439, 2531}

\bibitem[\protect\citeauthoryear{{Planck Collaboration} et~al.,}{{Planck
  Collaboration} et~al.}{2020}]{Planck2018X}
{Planck Collaboration} et~al., 2020, \mn@doi [\aap]
  {10.1051/0004-6361/201833887}, \href
  {https://ui.adsabs.harvard.edu/abs/2020A&A...641A..10P} {641, A10}

\bibitem[\protect\citeauthoryear{{Ross} et~al.,}{{Ross}
  et~al.}{2025}]{DESI2024_LSScat}
{Ross} A.~J.,  et~al., 2025, \mn@doi [\jcap] {10.1088/1475-7516/2025/01/125},
  \href {https://ui.adsabs.harvard.edu/abs/2025JCAP...01..125R} {2025, 125}

\bibitem[\protect\citeauthoryear{{Sabiu}}{{Sabiu}}{2026a}]{gramscicode}
{Sabiu} C.~G.,  2026a, GRAMSCI: GRAph Made Statistics for Cosmological
  Information, v2.5.0, Zenodo, \mn@doi{10.5281/zenodo.22091542}

\bibitem[\protect\citeauthoryear{{Sabiu}}{{Sabiu}}{2026b}]{gramscitwo}
{Sabiu} C.~G.,  2026b, \mn@doi [arXiv e-prints] {10.48550/arXiv.2607.06604},
  \href {https://ui.adsabs.harvard.edu/abs/2026arXiv260706604S} {p.
  arXiv:2607.06604}

\bibitem[\protect\citeauthoryear{{Sabiu}, {Hoyle}, {Kim}  \& {Li}}{{Sabiu}
  et~al.}{2019}]{gramsci}
{Sabiu} C.~G.,  {Hoyle} B.,  {Kim} J.,   {Li} X.-D.,  2019, \mn@doi [\apjs]
  {10.3847/1538-4365/ab22b5}, \href
  {https://ui.adsabs.harvard.edu/abs/2019ApJS..242...29S} {242, 29}

\bibitem[\protect\citeauthoryear{{Schmidt}}{{Schmidt}}{2016}]{Schmidt2016}
{Schmidt} F.,  2016, \mn@doi [\prd] {10.1103/PhysRevD.94.063508}, \href
  {https://ui.adsabs.harvard.edu/abs/2016PhRvD..94f3508S} {94, 063508}

\bibitem[\protect\citeauthoryear{{Siudek} et~al.,}{{Siudek}
  et~al.}{2024}]{Siudek2024}
{Siudek} M.,  et~al., 2024, \mn@doi [\aap] {10.1051/0004-6361/202451761}, \href
  {https://ui.adsabs.harvard.edu/abs/2024A&A...691A.308S} {691, A308}

\bibitem[\protect\citeauthoryear{{Skibba}, {Sheth}, {Connolly}  \&
  {Scranton}}{{Skibba} et~al.}{2006}]{Skibba2006}
{Skibba} R.,  {Sheth} R.~K.,  {Connolly} A.~J.,   {Scranton} R.,  2006, \mn@doi
  [\mnras] {10.1111/j.1365-2966.2006.10196.x}, \href
  {https://ui.adsabs.harvard.edu/abs/2006MNRAS.369...68S} {369, 68}

\bibitem[\protect\citeauthoryear{{Smith}, {Mu{\~n}oz}, {Smith}, {Yee}  \&
  {Grin}}{{Smith} et~al.}{2017}]{Smith2017}
{Smith} T.~L.,  {Mu{\~n}oz} J.~B.,  {Smith} R.,  {Yee} K.,   {Grin} D.,  2017,
  \mn@doi [\prd] {10.1103/PhysRevD.96.083508}, \href
  {https://ui.adsabs.harvard.edu/abs/2017PhRvD..96h3508S} {96, 083508}

\bibitem[\protect\citeauthoryear{{Soumagnac}, {Barkana}, {Sabiu}, {Loeb},
  {Ross}, {Abdalla}, {Balan}  \& {Lahav}}{{Soumagnac}
  et~al.}{2016}]{Soumagnac2016}
{Soumagnac} M.~T.,  {Barkana} R.,  {Sabiu} C.~G.,  {Loeb} A.,  {Ross} A.~J.,
  {Abdalla} F.~B.,  {Balan} S.~T.,   {Lahav} O.,  2016, \mn@doi [\prl]
  {10.1103/PhysRevLett.116.201302}, \href
  {https://ui.adsabs.harvard.edu/abs/2016PhRvL.116t1302S} {116, 201302}

\bibitem[\protect\citeauthoryear{{Soumagnac}, {Sabiu}, {Barkana}  \&
  {Yoo}}{{Soumagnac} et~al.}{2019}]{Soumagnac2019}
{Soumagnac} M.~T.,  {Sabiu} C.~G.,  {Barkana} R.,   {Yoo} J.,  2019, \mn@doi
  [\mnras] {10.1093/mnras/stz240}, \href
  {https://ui.adsabs.harvard.edu/abs/2019MNRAS.485.1248S} {485, 1248}

\bibitem[\protect\citeauthoryear{{Speagle}}{{Speagle}}{2020}]{dynesty}
{Speagle} J.~S.,  2020, \mn@doi [\mnras] {10.1093/mnras/staa278}, \href
  {https://ui.adsabs.harvard.edu/abs/2020MNRAS.493.3132S} {493, 3132}

\bibitem[\protect\citeauthoryear{{Tseliakhovich} \& {Hirata}}{{Tseliakhovich}
  \& {Hirata}}{2010}]{TseliakhovichHirata2010}
{Tseliakhovich} D.,  {Hirata} C.,  2010, \mn@doi [\prd]
  {10.1103/PhysRevD.82.083520}, \href
  {https://ui.adsabs.harvard.edu/abs/2010PhRvD..82h3520T} {82, 083520}

\bibitem[\protect\citeauthoryear{{V{\"a}liviita}}{{V{\"a}liviita}}{2017}]{Valiviita2017}
{V{\"a}liviita} J.,  2017, \mn@doi [\jcap] {10.1088/1475-7516/2017/04/014},
  \href {https://ui.adsabs.harvard.edu/abs/2017JCAP...04..014V} {2017, 014}

\bibitem[\protect\citeauthoryear{{White}}{{White}}{2016}]{White2016}
{White} M.,  2016, \mn@doi [\jcap] {10.1088/1475-7516/2016/11/057}, \href
  {https://ui.adsabs.harvard.edu/abs/2016JCAP...11..057W} {2016, 057}

\bibitem[\protect\citeauthoryear{{Yoo}, {Dalal}  \& {Seljak}}{{Yoo}
  et~al.}{2011}]{YooDalalSeljak2011}
{Yoo} J.,  {Dalal} N.,   {Seljak} U.,  2011, \mn@doi [\jcap]
  {10.1088/1475-7516/2011/07/018}, \href
  {https://ui.adsabs.harvard.edu/abs/2011JCAP...07..018Y} {2011, 018}

\bibitem[\protect\citeauthoryear{{Yuan}, {Zhang}, {Ross}, {Donald-McCann}
  et~al.}{{Yuan} et~al.}{2024}]{Yuan2024}
{Yuan} S.,  {Zhang} H.,  {Ross} A.~J.,  {Donald-McCann} J.,   et~al., 2024,
  \mn@doi [\mnras] {10.1093/mnras/stae359}, 530, 947

\bibitem[\protect\citeauthoryear{{Zheng}, {Coil}  \& {Zehavi}}{{Zheng}
  et~al.}{2007}]{Zheng2007}
{Zheng} Z.,  {Coil} A.~L.,   {Zehavi} I.,  2007, \mn@doi [\apj]
  {10.1086/521074}, 667, 760

\bibitem[\protect\citeauthoryear{{Zhou} et~al.,}{{Zhou}
  et~al.}{2023}]{Zhou2023_LRG}
{Zhou} R.,  et~al., 2023, \mn@doi [\aj] {10.3847/1538-3881/aca5fb}, \href
  {https://ui.adsabs.harvard.edu/abs/2023AJ....165...58Z} {165, 58}

\makeatother
\end{thebibliography}
\end{document}